\documentclass[12pt]{article}
\IfFileExists{preamble.tex}{
\usepackage[T1]{fontenc}
\usepackage{lmodern}
\usepackage[letterpaper,margin=1in]{geometry}
\usepackage{amsmath,amssymb,amsthm}
\usepackage{booktabs,array,longtable,graphicx,pdflscape,tabularx}
\usepackage{enumitem}
\usepackage[authoryear,round]{natbib}
\usepackage{xurl}
\usepackage[hidelinks]{hyperref}
\usepackage{microtype}
\usepackage{setspace}
\setlength{\emergencystretch}{2em}
\urlstyle{same}

\DeclareMathOperator*{\argmin}{arg\,min}
\newtheorem{theorem}{Theorem}
\newtheorem{proposition}{Proposition}
\newtheorem{corollary}{Corollary}
\newtheorem{lemma}{Lemma}
\theoremstyle{definition}
\newtheorem{assumption}{Assumption}

\usepackage{caption}
\captionsetup{font=small,skip=8pt}
\setcounter{topnumber}{3}
\setcounter{bottomnumber}{2}

}{%
\usepackage[T1]{fontenc}
\usepackage{booktabs,tabularx}
\usepackage{lmodern}
\usepackage[letterpaper,margin=1in]{geometry}
\usepackage{amsmath,amssymb,amsthm}
\usepackage{booktabs,array,longtable,graphicx,pdflscape}
\usepackage{enumitem}
\usepackage[authoryear,round]{natbib}
\usepackage{xurl}
\usepackage[hidelinks]{hyperref}
\usepackage{microtype}
\usepackage{setspace}
\doublespacing
\setlength{\emergencystretch}{ 2em}
\urlstyle{same}

\DeclareMathOperator*{\argmin}{arg\,min}
\newtheorem{theorem}{Theorem}
\newtheorem{proposition}{Proposition}
\newtheorem{corollary}{Corollary}
\newtheorem{lemma}{Lemma}
\theoremstyle{definition}
\newtheorem{assumption}{Assumption}
}

\hypersetup{hypertexnames=false}
\title{Estimating Product-Specific Information in Online Reviews: Inference and Application to Digital Games}
\author{
Jiaqi Fan$^{1}$,
Paromita Dubey$^{1}$,
Gourab Mukherjee$^{1}$,
Qiujie Qiu$^{2}$\\[0.5em]
\small $^{1}$Marshall School of Business, University of Southern California\\
\small $^{2}$Department of Business Management, CUNEF Universidad
}

\date{\today}
\usepackage{xcolor}
\newcommand{\rev}[1]{\textcolor{black}{#1}}\newcommand{\revs}[1]{\textcolor{black}{#1}}
\begin{document}
\maketitle

\begin{abstract}\setstretch{1.0}
Online reviews play a significant role in the marketplace for goods and services, but audience reactions do not always reflect how much information a review contains about a product. We shift the focus from audience reactions to how much a review reveals the identity of the product it describes. We analyze $1.5$ million English-language digital game reviews posted on Steam between $2015$ and $2024$. The reviews cover ten focal games and five genre groups comprising 90 additional games. We measure product specificity using an entropy-loss-based predictive information criterion. Using cross-fitting, we estimate aggregate predictive information and group averages, and use regression analysis to examine how review characteristics relate to specificity scores. A multinomial logistic classifier shows that review text increases product specificity by an average of $0.833$ bits per review, a $21.3$\% reduction in entropy loss. Product-specific information increases substantially with review length. For the focal games, average review length declined over time, lowering unadjusted specificity across years; however, after controlling for review length, specificity increased over time. We also find that reviews with more helpful or funny votes tend to have higher specificity scores. Finally, within a two-stage inference framework, we derive standard errors for these estimates. We show that uncertainty from fitting the multinomial logistic classifier has a negligible effect on the large-sample standard error of the overall mean score but can contribute to the standard errors of subgroup means and regression coefficients.
\end{abstract}

\clearpage

\section{Introduction}\label{sec:introduction}

Online reviews play a significant role in the marketplace for goods and services. They provide consumers with firsthand accounts of other customers' experiences
and help firms understand which features customers value
\citep{archak2011}. Researchers in decision sciences, natural language
processing, marketing, and consumer psychology have studied how
reviewers describe products and how readers interpret those descriptions
\citep{hu2004,sen2007}. A common measure of a review's
value is whether readers find it helpful \citep{lu2018}.

In this paper, we shift the focus from audience reactions to ask how much a review's language reveals about the identity of the product it describes. We study collections of reviews covering many related products and measure how much each review's text improves a classifier's ability to identify the correct product or product family. This approach quantifies the product-specific information in individual reviews and compares it across review groups.

The market for user-generated text gives firms a practical reason to consider how much information their review collections contain.
 In 2024, Google reportedly agreed to pay about \$60 million per year to license
Reddit content for training its models \citep{reuters2024}. OpenAI
announced a separate agreement to access Reddit content
\citep{openai2024,schwartz2025}. For a collection of product
reviews, volume alone tells us little about how much information each
review contributes. Generic comments can add many words while offering
few clues about the products they describe. Helpfulness votes reflect
readers' judgments, but they also depend on when a review appears.
Early reviews can attract more attention and accumulate more votes
\citep{lu2018}. Our measure captures what a review's wording reveals
{that distinguishes the product from competing products}.

We consider video game reviews on Steam. Video games generated an estimated \$201.6 billion in global revenue in 2025 \citep{buijsman2026} and serve as a popular medium for entertainment, social interaction, and learning \citep{banerjee2020,karmakar2022,banerjee2023}. Steam is a digital platform where players can buy games, manage their game libraries, and connect with other players. It also hosts a large collection of reviews in which players describe their experiences. These reviews help prospective players understand how a game works, what players enjoy or find frustrating, and whether it suits their interests. Each review identifies a game, includes a recommendation, and can receive helpful and funny votes \citep{valvereviews,wang2021}. Many games continue to attract reviews after release as new players arrive, communities evolve, and products receive updates. These histories enable longitudinal comparisons of review data. We analyze {1.5 million sampled English-language reviews} from 2015--2024, organized into ten individually labeled focal games and five background genre pools, {containing 90 additional games in total}.

We measure {a review's product specificity using a pointwise predictive information score} \citep{xu2020,ethayarajh2022} to assess {how much its text helps identify the correct class}.   
 We use multinomial logistic regression to predict {the observed class from the review's text embedding}. For review $i$, let {$X_i$ be its embedding and $Y_i$ its class label.} 
We {estimate the conditional probability} $p(Y_i \mid X_i)$ using a 
cross-fitted plug-in estimator $\widehat{p}^{\,(-k(i))}$ obtained from 
the multinomial logistic regression model. The model coefficients are 
estimated using data outside review $i$'s evaluation fold $k(i)$. 
The marginal {distribution of class labels}, $p_0(Y_i)$, is known by design.
 {We define the review's predictive score relative to the marginal baseline as} 
$\hat s_i=\log_2 \widehat p^{(-k(i))}(Y_i\mid X_i) - \log_2 {p_0(Y_i)}$.
{A one-bit score means the classifier assigns the observed label twice its marginal probability, whereas a negative score means it assigns less than the marginal probability.}
Each review's score estimates its pointwise product specificity
\citep{ethayarajh2022}. However, individual review scores can be noisy. Averaging across reviews 
provides a more stable estimate of the mean product specificity. We use the overall mean, subgroup means, and regression coefficients to indicate product specificity in the
review corpus. Each measure answers a different question. The overall
mean indicates how much review text helps identify the correct game. Subgroup means show which groups of reviews, on average, contain more product-specific information. Regression coefficients help
us interpret these differences. For example, they allow us to study
whether an apparent decline in specificity over time persists when we
compare reviews of the same game and length.

We derive standard errors for these estimates using a two-stage inference framework \citep{murphy1985}. First, we fit a multinomial logistic regression with cross-fitting. For each review, we estimate the conditional probability of its observed label using a classifier trained on the other folds. Then, we use the resulting scores to estimate means and regression coefficients. Because refitting the classifier can change many scores at once, uncertainty from the first stage can carry over to the second. Drawing on work on orthogonal estimation and inference for predictive performance \citep{chernozhukov2018,williamson2023}, we characterize when classifier estimation contributes to asymptotic variance. {We show that estimating the classifier has no first-order effect on the overall mean under the stated conditions. For subgroup means and regression coefficients, however, classifier estimation contributes to the asymptotic variance.}

{In our Steam application, we select} $10$ focal games that differ in their main
gameplay features and attracted large numbers of reviews during the
$2015$--$2024$ study period. We group $90$ additional games into five pools
based on similarities in genre. Each focal game and each pool forms a
separate class, giving 15 classes in total. Within each pool, games vary
widely in both the number of reviews they received and the period those
reviews cover.

For each focal game, we hold out individual reviews for testing and train the classifier on the remaining reviews for that title, together with reviews from other games. For the pooled genre classes, we use a stricter out-of-sample split: all reviews from a test game are held out, requiring the classifier {to learn to recognize each genre pool from other titles in that category}. We then assess whether it can correctly assign reviews from a previously unseen game to the appropriate genre pool.
This dual evaluation design distinguishes two levels of textual information. Performance on the focal games measures product-level specificity: how much a review reveals about the particular title it describes. Performance on the pooled classes, by contrast, addresses a broader question: whether players use shared vocabulary and recurring tropes to describe related games within the same genre family. Together, these comparisons show how review archives capture both unique product attributes and shared category-level experiences across related titles.

{Our empirical findings are as follows.}

\begin{enumerate}
\item [(a)] We quantify the product specificity of each review using a predictive score measured in bits. This score complements measures of sentiment and audience reactions used in the literature. Across the $15$ focal and pooled classes, the multinomial logistic regression model achieves an average predictive gain of $0.833$ bits per review. This corresponds to a $21.3$\% reduction in log loss relative to the marginal model, which uses no review text. The mean gains for focal and pooled reviews are $1.121$ and $0.257$ bits, respectively (Section~\ref{subsec:aggregate-results} and Table~\ref{tab:information-summary}, Panel~A).

\item [(b)] We find that product-specific information increases substantially with review length (Section~\ref{subsec:aggregate-results}, Table~\ref{tab:information-length}, and Figure~\ref{fig:information-length}). {In the reference year}, a doubling of word count is associated with an estimated increase of $0.3732$ bits for focal reviews and $0.2375$ bits for pooled reviews (Table~\ref{tab:longitudinal}). For the focal games, reviews became shorter on average from 2015 to 2024. Using the review lengths observed in each year, we estimate that mean specificity fell by $0.09$ bits over this period. When we compare reviews at a common length, the estimated trend reverses: mean specificity rose by $0.30$ bits (Section~\ref{subsec:longitudinal-results}, Table~\ref{tab:standardization}, and Figure~\ref{fig:time-standardization}). Thus, at a common review length, the classifier obtained more information about {the identity of the focal games in 2024} than in 2015. The focal-only sensitivity analysis supports these findings
(see Supplement~\ref{sec:focal-robustness-standardization})

\item [(c)] We compare predictive specificity scores with readers' helpfulness ratings and funny votes. Within focal game and year, reviews with above-median helpfulness ratings tend to have higher median specificity than unrated reviews, and reviews with at least four funny votes tend to have higher median specificity than reviews with none (Section~\ref{subsec:audience-results}, Table~\ref{tab:audience-summary}, and Figures~\ref{fig:audience-helpfulness} and~\ref{fig:audience-funny}).
\end{enumerate}

{Our statistical contributions are as follows.}

\begin{enumerate}
\item [(a)] We build on the predictive $\mathcal{V}$-information of \citet{xu2020}
and the pointwise scores of \citet{ethayarajh2022}. Using orthogonal
estimation and cross-fitting \citep{chernozhukov2018}, we show that estimating
the classifier has no first-order effect on the overall predictive
information estimate. We derive a design-based asymptotic standard error
for this estimate, which measures the reduction in expected log loss
relative to the marginal predictor ({Theorem~\ref{thm:information}}).

\item [(b)]  For subgroup means and regression coefficients based on review-level
information scores, estimating the classifier generally contributes to
first-order uncertainty. We derive standard errors that account for this
contribution ({Theorem~\ref{thm:functional}}) and show how to account for
variation across games when evaluation holds out entire games
({Supplementary Theorem~\ref{thm:clusters}}).

\item [(c)] \citet{williamson2023} measure the importance of a set of predictors
by comparing the best predictive performance attainable with and without
those predictors. We apply this idea to multinomial logistic models to
quantify the additional predictive information in review text beyond
review length and timing. We measure it as the reduction in optimal
expected log loss when text is added to a metadata-only model and derive its standard error using
paired loss differences ({Corollary~\ref{cor:joint}}). In the focal-only analysis, the
estimated incremental gain is $0.995$ bits per review
({Table~\ref{tab:focal-only-overall}}).
\end{enumerate}

The paper is organized as follows. Section~\ref{sec:data} describes the data and our sampling design. Section~\ref{sec:methodology} presents the prediction procedure, and Section~\ref{sec:theory} develops its inferential foundations. Section~\ref{sec:results} reports recognition, length, temporal, and audience comparisons. Supplement~\ref{sec:supplement} {contains proofs and extensions.} Supplement~\ref{sec:robustness} {presents focal-only sensitivity analyses.} Supplement~\ref{sec:data-details} {provides additional data descriptions, and} Supplement~\ref{sec:add.sampling} provides additional details on our sampling design.

\section{Data and study design}\label{sec:data}

\subsection{Steam Review Corpus}

We study English-language Steam reviews of 100 digital games created during 2015--2024. The observation window extends from January 1, 2015, inclusive, to January 1, 2025, exclusive, using UTC creation timestamps. The games are long-lived products whose review histories can reflect new players, updates, changing multiplayer communities, and renewed interest in older releases. Calendar-year comparisons therefore describe changes in the observed review population, rather than repeated evaluations of an unchanged product. The selected games are not a probability sample of the Steam catalogue.

The source collection contains 20,702,579 records. We apply the eligibility rules sequentially: retain distinct review identifiers, require an English-language tag, require at least one word, restrict the creation date to the observation window, and exclude explicit mentions of any of the 100 study games. The final rule uses prespecified patterns covering game titles, franchise names, and common abbreviations. After deduplication, 20,702,578 records remain; 9,397,337 are tagged English, 9,365,195 contain at least one word, and 9,114,490 lie within the date window. Removing 1,021,637 records with game-name matches leaves 8,092,853 eligible reviews. Supplementary Table~\ref{tab:eligibility} reports the complete flow. This restriction reduces direct label cues and defines the population of interest as eligible text without a matched study-game name. It does not imply that all remaining identification cues have been removed, nor that these reviews represent all Steam reviews.

Each observation is represented by $(R_i,X_i,Y_i,T_i,W_i,A_i)$, where $R_i$ is the review text, $A_i$ its source game, $Y_i$ its response class, $T_i$ its creation year, and $W_i$ its word count. The frozen sentence encoder \texttt{bge-small-en-v1.5} maps the text to $X_i\in\mathbb R^{384}$. The focal and background reviews use the same encoder and settings. Only $X_i$ enters the primary classifier; game identifiers, timestamps, word counts, language tags, and Steam recommendation and voting fields support the design or subsequent descriptive analyses. The representation is held fixed throughout the analysis.

\subsection{Focal games and background families}

The response has 15 mutually exclusive labels: ten focal games, $F_1,\ldots,F_{10}$, and five background pools, $G_1,\ldots,G_5$, containing the other 90 games. For source game $A_i$, define
\begin{equation}\label{eq:class-map}
Y_i=\begin{cases}
F_j,& A_i\text{ is focal game }j,\\
G_m,& A_i\text{ belongs to background pool }m,
\end{cases}
\qquad
\mathcal C=\{F_1,\ldots,F_{10},G_1,\ldots,G_5\}.
\end{equation}
The ten focal games span several gameplay experiences (Table~\ref{tab:focal}). Their genres overlap: for example, 7 Days to Die and Unturned both involve survival, crafting, and exploration. The labels remain distinct because they refer to individual games. Detailed gameplay descriptions are provided in Supplementary Table~\ref{tab:focal-descriptions}.

\begin{table}[htbp]
\centering\small
\caption{Focal classes and eligible review counts, 2015--2024. Each class contributes 100,000 sampled reviews.}
\label{tab:focal}
\begin{tabular}{lllr}
\toprule
Class & Game & Principal gameplay & Eligible \\
\midrule
$F_1$ & 7 Days to Die & Survival and crafting & 103,033 \\
$F_2$ & BeamNG.drive & Vehicle simulation & 151,542 \\
$F_3$ & Dead by Daylight & Asymmetric survival horror & 282,071 \\
$F_4$ & Fallout 4 & Action role-playing & 170,371 \\
$F_5$ & PAYDAY 2 & Cooperative shooting & 207,466 \\
$F_6$ & Paladins & Hero shooting & 102,164 \\
$F_7$ & Stardew Valley & Farming and life simulation & 354,979 \\
$F_8$ & Unturned & Survival sandbox & 155,600 \\
$F_9$ & VRChat & Social virtual world & 140,359 \\
$F_{10}$ & War Thunder & Military-vehicle combat & 211,165 \\
\bottomrule
\end{tabular}
\end{table}

Each background game receives one primary family assignment before model fitting, including games that combine features of several genres. These five operational families are mutually exclusive by construction and contain no focal games (Table~\ref{tab:pools}). Their unequal numbers of games reflect the available collection and the breadth of the families. A correct focal prediction identifies a particular game; a correct background prediction identifies its assigned family. Thus a background label does not recover the source game's identity. The complete assignment appears in Supplementary Table~\ref{tab:membership}.

\begin{table}[htbp]
\centering\small
\caption{Background classes, eligible review counts, and realized sample sizes.}
\label{tab:pools}
\begin{tabular}{lp{8cm}rrr}
\toprule
Class & Family & Games & Eligible & Sample \\
\midrule
$G_1$ & Shooters and combat/action & 40 & 2,633,626 & 100,000 \\
$G_2$ & Role-playing and narrative/action adventure & 25 & 1,725,429 & 100,000 \\
$G_3$ & Survival, crafting, and exploration & 6 & 556,455 & 100,000 \\
$G_4$ & Simulation, creative play, and physics/puzzles & 8 & 543,857 & 100,000 \\
$G_5$ & Strategy, management, and tactical planning & 11 & 754,736 & 100,000 \\
\bottomrule
\end{tabular}
\end{table}

The eligible corpus is temporally uneven. Games enter the collection in different years, and both review volume and pool composition vary over time. In particular, the available export for 7 Days to Die ends in 2023: its 2024 observations are missing, and no reviews are imputed for that year. Supplementary Tables~\ref{tab:focal-years}, \ref{tab:pool-years}, and \ref{tab:all-years} document the annual eligible counts. An unavailable game-year describes the supplied corpus and need not imply that no reviews existed on Steam.

\subsection{Sampling Design}\label{sec:sampling}

The realized analytic sample contains 1,500,000 distinct reviews, with 100,000 in each of the 15 response classes. This equal allocation defines the global reference prior $\Pr(Y=c)=1/15$ for the sampled analysis population. It does not impose class balance within individual years or review-length groups.

For focal game $F_j$, let $N_j$ denote its eligible corpus size. We draw $n_j=100{,}000$ 
reviews uniformly without replacement from its available history in the observation window. Every focal game exceeds this threshold, including Paladins, the smallest eligible corpus with 102,164 reviews. Each eligible focal review has inclusion probability $n_j/N_j$. There are no focal year quotas, so each game's temporal composition is preserved in expectation. Supplementary Table~\ref{tab:focal-sampled-years} reports the realized annual counts for the 1,000,000 focal reviews.

For the background pools, we impose a common calendar-year distribution that is as even as availability permits. Let $N_{amy}$ be the eligible count for game $a\in G_m$ in year $y$, $N_{my}=\sum_{a\in G_m}N_{amy}$, and $C_y=\min_m N_{my}$. The common annual quotas satisfy
$0\leq q_y\leq C_y$ and $\sum_{y=2015}^{2024}q_y=100{,}000$.
We obtain them by capped equal allocation: take the largest integer $\lambda$ such that $\sum_y\min(C_y,\lambda)\leq100{,}000$, then distribute the remaining units among unsaturated years in chronological order. The realized quota per pool is 9,115 in 2015, 10,099 in each of 2016--2018, and 10,098 in each of 2019--2024 (Supplementary Table~\ref{tab:quotas}). The binding capacity is the 9,115 eligible strategy-pool reviews in 2015; the remaining annual allocation is redistributed over the other nine years.

Within each pool-year, the same capped allocation spreads $q_y$ across the constituent games. Write $a_{amy}$ for the resulting integer quota. Using $0\leq a_{amy}\leq N_{a}$ and
$\sum_{a\in G_m}a_{amy}=q_y$,
we sample $a_{amy}$ reviews uniformly without replacement from that cell. Scarce cells contribute all available reviews when their capacities bind, while sufficiently large cells contribute approximately equal numbers. This limits domination by high-volume games without imposing equal total sample sizes per game. The five pools contribute 500,000 reviews in total. Although their annual review totals are identical, their constituent-game mixtures cannot be held constant because game coverage changes over time. Further details on the sampling design is provided in Supplement~\ref{sec:add.sampling}.

\section{Methodology}\label{sec:methodology}

\subsection{A probabilistic linear probe}\label{subsec:probe}

We measure the extent to which the fixed text representation described in Section~\ref{sec:data} predicts the review's observed class. Let $X_i\in\mathbb R^{384}$ denote the embedding and let $Y_i$ be one of the ten focal-game or five pool labels. We fit a single multinomial logistic regression,
\begin{equation}\label{eq:method-probe}
 p_{\beta,\alpha}(Y_i=c\mid X_i)
 =\frac{\exp(\alpha_c+\beta_c^\top X_i)}
 {\sum_{h=1}^{15}\exp(\alpha_h+\beta_h^\top X_i)},
 \qquad c=1,\ldots,15.
\end{equation}
Joint estimation produces a probability vector whose entries sum to one and the coefficient of only $14$ classes are identifiable.  

The probe is fitted with ridge-penalized logarithmic loss, with each response class assigned the same total training weight. Embedding coordinates are standardized using only the training observations. The penalty is selected on an inner validation split that preserves the outer design described below, including whole-game exclusion for pool reviews. Across the five outer fits, the selected inverse penalty parameters were $C=0.1,0.1,0.1,10,0.1$. Over the candidate range $0.1\le C\le100$, the inner validation losses differed by at most 0.0002 bits within a fold. Thus, the reported fit is numerically insensitive to the examined penalty range. This sensitivity check does not, by itself, establish the asymptotic rate conditions for penalized estimation in Section~\ref{sec:theory}.

\subsection{Cross-Fitting for Focal and Pooled Classes}\label{subsec:crossfit}

Five-fold cross-fitting assigns each sampled review a probability vector from a model fitted without its evaluation fold. The splitting unit depends on the response class. For a focal class, reviews are distributed across folds within each game--year cell. Each evaluation fold contains approximately 20,000 reviews per focal game, with deviations of at most three reviews, while preserving that game's sampled year distribution. The remaining approximately 80,000 reviews are used to train the probe to recognize new reviews for a known game.

For each pooled class, we assign all sampled reviews of a given game to the same fold. We therefore evaluate each pooled review using a probe that received no supervised training reviews from that game. Each pooled label remains represented in the training data. This design evaluates transfer to held-out games within known genre families. We construct the five folds using a nested procedure. First, we balance the number of games across folds within each pool, allowing a difference of at most one game. We then balance review counts and calendar-year coverage.

Because games contribute different numbers of reviews, the pooled classes have between 69,902 and 84,386 training reviews across folds. Equal total class weights prevent these differences from altering the intended class balance of the training objective. The inner validation set is selected from the outer training folds, preserving the same review-level and game-level exclusions. Standardization and penalty selection therefore use only the relevant training data. This procedure yields exactly one out-of-fold probability vector for each of the 1.5 million sampled reviews. The sampling allocations defining that evaluation population are given in Section~\ref{sec:data}; the fold construction determines which prediction task is evaluated within it.

\subsection{Interpreting the predictive distributions}\label{subsec:probability-reading}

\begin{figure}[p]
\centering
\includegraphics[width=\linewidth,height=0.74\textheight,keepaspectratio]{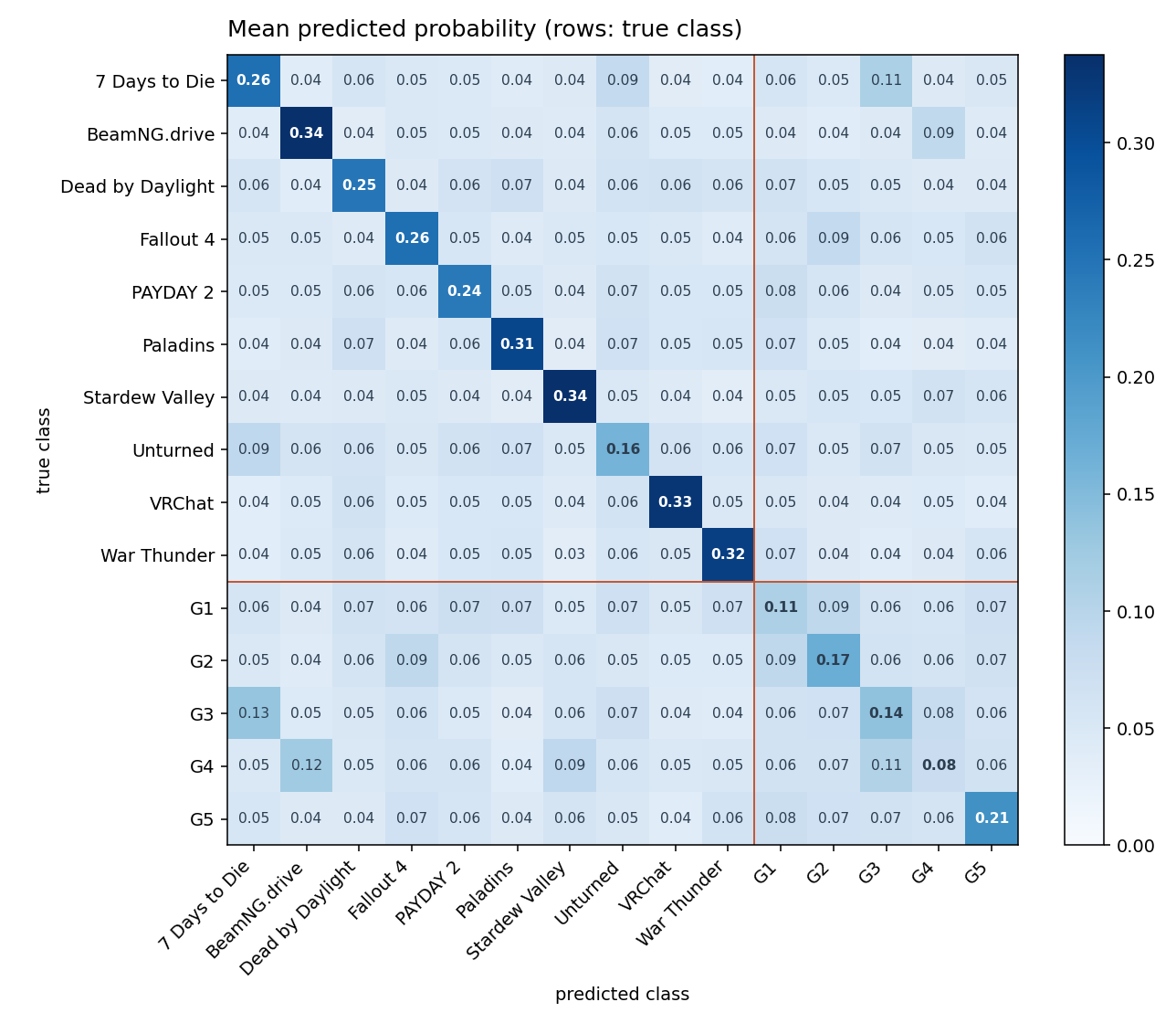}
\caption{Mean out-of-fold predicted probabilities by observed class. Rows sum to one before rounding. The diagonal measures average probability assigned to the observed label; off-diagonal entries reveal competing labels supported by the review language.}
\label{fig:probability-matrix}
\end{figure}

The full probability vector is the basis of the information measure. A useful diagnostic is the class-averaged probability matrix $M_{ab}={n_a}^{-1}\sum_{i:Y_i=a} \widehat p^{(-k(i))}(Y=b\mid X_i)$,
where, $n_a$ is the cardinality of the set $\{i:Y_i=a\}$.
Each row sums to one; its diagonal entry is the mean probability assigned to the observed class, while its off-diagonal entries describe alternative classes supported by the same language. Figure~\ref{fig:probability-matrix} displays this matrix. Mean diagonal probabilities range from 0.16 to 0.34 for focal games and from 0.08 to 0.21 for pools, compared with the uniform reference probability $1/15\simeq0.067$. The matrix also records shared language across classes. For example, survival-pool reviews assign mean probability 0.13 to 7 Days to Die, while reviews of that focal game assign mean probability 0.11 to the survival pool.

These averages differ from a confusion matrix, which assigns each review to the class with the largest predicted probability. A review may receive a comparatively high probability for its true class without that class having the largest probability. Conversely, an argmax prediction can be correct despite considerable uncertainty among alternatives. We therefore use logarithmic scores for the primary measurement and retain classification accuracy and confusion matrices as complementary diagnostics. Averaging probabilities also differs from averaging their logarithms: the heatmap cannot recover the information score because logarithmic loss gives greater weight to predictions assigning very small probabilities to the observed class.

The focal-only analysis in Supplement~\ref{sec:robustness} provides a comparison without pool alternatives. Its errors are distributed across several other focal games, but are not uniform: \rev{BeamNG.drive and Unturned attract} errors from multiple classes, and confusion among Unturned, 7 Days to Die, and BeamNG.drive remains visible. In the expanded analysis, the pool alternatives make the alignment of these errors with broader gameplay families directly observable. The Supplement comparison is a sensitivity analysis to the response set and analysis design, rather than a comparison of classifiers on identical evaluation samples.

For subsequent analyses, the probability of the observed class is expressed relative to the fixed reference $p_0(Y_i)=1/15$ through the score $s_i=\log_2\{15\widehat p^{(-k(i))}(Y_i\mid X_i)\}$. Its overall mean is the improvement in held-out logarithmic loss over the uniform baseline. Means within years, length groups, or selected games describe the performance of this globally fitted probe on those reviews; they do not automatically estimate conditional mutual information or information optimized separately within each subgroup. Section~\ref{sec:theory} formalizes these targets and explains why classifier estimation affects their uncertainty differently. In particular, optimality can remove the first-order estimation effect from the overall mean, whereas subgroup means and regressions generally require an additional influence-function term. The same section distinguishes independent-review inference from the game-level assumptions required for pool transfer performance. These distinctions govern the interpretation of the empirical comparisons and uncertainty summaries reported in Section~\ref{sec:results}.

\subsection{Implementation}\label{subsec:implementation}

We used Python~3.12 for all computations. We encoded the reviews using the \texttt{sentence-transformers} implementation of \texttt{bge-small-en-v1.5}. We fit the multinomial logistic regressions using \texttt{scikit-learn}. We fit the score regressions using \texttt{statsmodels}. We ran the fifteen-class probes on a computing cluster, with one job per outer fold. We ran all other steps on a laptop. The code sets the random seeds. The repository contains one folder per analysis step and provides instructions to reproduce every table and figure. The code and instructions are available at \url{https://github.com/jiaqifan230/Information-in-Online-Reviews}.

\section{Inference for predictive information}\label{sec:theory}

The cross-fitted probabilities in Section~\ref{sec:methodology} produce both an overall information summary and comparisons among subsets of reviews. These summaries involve variation among reviews and estimation of the probe used to score them. We first study a common population-optimal probe under independent-review sampling and then state the additional conditions needed for game-level inference. Under these conditions, the overall information mean is locally insensitive to estimation of an optimal probe, whereas a length-group mean or a regression coefficient generally is not. The results identify the uncertainty terms needed by the empirical analyses without treating every standard error computed from fitted scores as automatically valid.

The estimand is predictive $\mathcal V$-information in the sense of \citet{xu2020}; the individual scores are instances of pointwise $\mathcal V$-information \citep{ethayarajh2022}. Our inferential argument uses the optimal-value principle underlying orthogonal estimation \citep{chernozhukov2018}. Closely related cross-fitted inference for optimal predictiveness and its contrasts already appears in \citet{williamson2023}. Thus the general optimal-value central limit theorem is a foundation for this analysis, rather than a claim to a new general inference principle. Our development specializes that foundation to misspecified multinomial probes, distinguishes sampling-design effects on variance and excess-risk bias, and derives the additional influence term required for subgroup and regression analyses of pointwise scores. The latter is a two-stage estimation problem related to \citet{murphy1985}.

\subsection{The estimand and the sampling distribution}

Let $Z=(X,Y,U)$, where $X\in\mathbb R^d$ is a fixed text representation, $Y\in\{1,\ldots,K\}$ is the response class, and $U$ contains review characteristics, including year $T$ and word count $W$. The target distribution $P$ is the distribution induced by the stated eligibility and sampling rules. In particular, equal sampling across classes defines a uniform class prior, rather than the prevalence of games on Steam. The target is conditional on the chosen representation; the following results do not incorporate uncertainty from training the encoder.

With class $K$ as the reference, write
\begin{equation}\label{eq:softmax}
 f_\theta(y\mid x)=\frac{\exp(\theta_y^\top\widetilde x)}
 {1+\sum_{h<K}\exp(\theta_h^\top\widetilde x)},\quad y<K,
 \qquad \widetilde x=(x^\top,1)^\top,
\end{equation}
and let $f_\theta(K\mid x)$ be the reciprocal of the denominator. There are $p=(K-1)(d+1)$ identifiable coefficients. Define the loss in bits, its population risk, and the population-optimal parameter by
\begin{equation}\label{eq:target}
 \ell_\theta(z)=-\log_2 f_\theta(y\mid x),\qquad
 R(\theta)=P\ell_\theta,\qquad
 \theta^*=\argmin_\theta R(\theta),\qquad
 I_{\mathcal V}=H(Y)-R(\theta^*).
\end{equation}
The intercept-only subfamily represents every class prior, so this is precisely the log-loss improvement over the optimal predictor without text. Correct specification is not assumed. If $p_0(\cdot\mid X)$ is the true conditional distribution, then
\begin{equation}\label{eq:projection-gap}
 I_{\mathcal V}=I(X;Y)-D_{\mathcal V},\qquad
 D_{\mathcal V}=\inf_{f\in\mathcal V}P\!\left[
 \operatorname{KL}_2\{p_0(\cdot\mid X),f(\cdot\mid X)\}\right]\ge0.
\end{equation}
Consequently $0\le I_{\mathcal V}\le I(X;Y)$. Held-out log loss estimates a predictive risk; it equals conditional entropy only when the approximation gap vanishes. This qualification matters when interpreting the text-information numbers in the results section.

We first consider either independent observations from a distribution with $P(Y=y)=1/K$, or balanced stratified sampling with exactly $n_y=n/K$ independent observations from each $P(\cdot\mid Y=y)$. Observations are independent within and across strata in the latter formulation. A game label alone does not create stochastic dependence under this model. Dependence among reviews within games requires the separate cluster formulation below.

Let $L\ge2$ be a fixed number of folds. In the independent design, folds are assigned independently of the observations. In the stratified design, each fold contains the same fraction of every class. Fit $\widehat\theta^{(-k)}$ outside fold $k$, and set
\begin{equation}\label{eq:estimator}
 s_\theta(z)=\log_2K-\ell_\theta(z),\qquad
 s_i=s_{\widehat\theta^{(-k(i))}}(Z_i),\qquad
 \widehat I_{\mathcal V}=\frac1n\sum_{i=1}^n s_i.
\end{equation}
All preprocessing learned from this sample belongs inside the training folds. The score compares the probability of the observed class with the uniform reference probability. It is bounded above by $\log_2K$, may be negative, and is not a measure of sentiment or review helpfulness. A one-bit score means twice the reference \emph{probability}, not twice the odds.

\subsection{First-order inference for the overall information}

For a random vector $h(Z)$, define the covariance operator appropriate to the sampling design:
\begin{equation}\label{eq:design-cov}
 \mathbb V_D(h)=
 \begin{cases}
 \operatorname{Var}_P\{h(Z)\},&\text{independent mixture sampling},\\
 K^{-1}\sum_{y=1}^K\operatorname{Var}_P\{h(Z)\mid Y=y\},&\text{balanced stratified sampling}.
 \end{cases}
\end{equation}
Its empirical version uses the sample covariance overall or the average of the within-class sample covariance matrices, respectively.

\begin{assumption}[Population regularity]\label{ass:regular}
The dimensions $K$ and $d$ are fixed. The embedding is bounded, $\|X\|\le B$ almost surely, and $P(\widetilde X\widetilde X^\top)$ is positive definite. The population logistic risk attains its minimum at a finite parameter. The folds have limiting fractions bounded away from zero and one.
\end{assumption}

These conditions imply a unique minimizer and positive definite local curvature. Unit-normalized embeddings satisfy boundedness, but neither existence of a finite optimum nor adequate conditioning follows from normalization alone. Supplementary Lemmas~\ref{lem:geometry}--\ref{lem:rate} derive the relevant estimator rates, including a conservative finite-sample existence bound. A very small sample Gram eigenvalue is a reason to inspect stability, not evidence that a large-sample approximation is accurate.

\begin{theorem}[Orthogonality and information inference]\label{thm:information}
Under Assumption~\ref{ass:regular}, suppose
\begin{equation}\label{eq:quarter-rate}
 \max_{k\le L}\|\widehat\theta^{(-k)}-\theta^*\|=o_p(n^{-1/4}).
\end{equation}
Then
\begin{equation}\label{eq:information-if}
 \widehat I_{\mathcal V}-I_{\mathcal V}
 =\frac1n\sum_{i=1}^n\psi(Z_i)+o_p(n^{-1/2}),\qquad
 \psi(z)=s_{\theta^*}(z)-I_{\mathcal V}.
\end{equation}
If $v_D=\mathbb V_D(\psi)>0$, then
\[
 \sqrt n(\widehat I_{\mathcal V}-I_{\mathcal V})\rightsquigarrow N(0,v_D),
 \qquad \widehat v_D=\widehat{\mathbb V}_D(s_i)\xrightarrow{p}v_D.
\]
Thus $\widehat I_{\mathcal V}\pm z_{1-\alpha/2}\sqrt{\widehat v_D/n}$ has asymptotic coverage $1-\alpha$.
\end{theorem}

The orthogonality is the identity $\nabla R(\theta^*)=0$: a small change in the fitted parameter changes the population-optimal risk only to second order. Cross-fitting controls the remaining evaluation error without requiring independence among the fitted fold models. An unpenalized empirical minimizer satisfies the stronger $O_p(n^{-1/2})$ parameter rate under Assumption~\ref{ass:regular}. A ridge fit minimizing mean natural-log loss plus $\lambda_m\theta^\top D\theta/2$, with fixed $D\succeq0$ and $\lambda_m=o(m^{-1/2})$, has the same first-order parameter expansion. A fixed nonvanishing penalty generally changes the target and invalidates this argument for the unpenalized optimum.

The result explains when a variance computed from review scores is valid despite cross-validation. It is not a general assertion that cross-validation standard errors are valid: other targets and learning procedures require their own conditions \citep{bayle2020,austern2025,bates2024}. Supplementary Section~\ref{sec:general-loss} gives the loss-level conditions that extend the argument beyond logistic regression. The $o_p(n^{-1/4})$ rate alone is insufficient without appropriate curvature, moment, and loss-continuity conditions.

\subsection{The leading downward bias}

Use natural logarithms for derivatives: $\widetilde\ell_\theta=(\ln2)\ell_\theta$. Define
\begin{equation}\label{eq:sandwich}
 u(z)=\nabla\widetilde\ell_{\theta^*}(z),\qquad
 J=P\nabla^2\widetilde\ell_{\theta^*},\qquad
 \mathcal K_D=\mathbb V_D(u),\qquad
 \overline p_D=\operatorname{tr}(J^{-1}\mathcal K_D).
\end{equation}
The quantity $\overline p_D$ measures score variation relative to population curvature and depends on both model misspecification and the sampling design.

\begin{proposition}[Excess-risk bias]\label{prop:bias}
Under Assumption~\ref{ass:regular}, let $\widehat\theta_m$ be an empirical risk minimizer based on $m$ observations from the stated design, or a vanishing-ridge fit with the same first-order expansion. Suppose $\{m\|\widehat\theta_m-\theta^*\|^2\}$ is uniformly integrable. Then
\begin{equation}\label{eq:bias}
 E\{R(\widehat\theta_m)-R(\theta^*)\}
 =\frac{\overline p_D}{2m\ln2}+o(m^{-1}).
\end{equation}
For equal folds with $m=n(1-1/L)$,
\[
 E\widehat I_{\mathcal V}=I_{\mathcal V}-\frac{\overline p_D}{2m\ln2}+o(n^{-1}).
\]
More generally the leading correction is
$\{\overline p_D/(2\ln2)\}\sum_k(n_k/n)/m_k$, where $m_k=n-n_k$ and each training fold preserves the target class proportions.
\end{proposition}

This is a design-specific version of the familiar curvature--score trace appearing in misspecified likelihood theory \citep{takeuchi1976}. Under correct specification and independent mixture sampling, $\mathcal K_D=J$ and $\overline p_D=p$. Under fixed class counts, however,
\begin{equation}\label{eq:strat-trace}
 \mathcal K_W=\mathcal K_{\rm iid}-\operatorname{Var}\{E(u\mid Y)\};
\end{equation}
therefore correct specification does not generally justify substituting the nominal dimension for $\overline p_W$. Both the information variance and the bias calculation must respect the design.

The result motivates adding $\widehat{\overline p}_D/(2m\ln2)$ to the cross-fitted estimate. A consistent trace estimate uses the held-out Hessians and the corresponding design covariance of held-out natural-log scores. For fixed dimension this correction is $O_p(n^{-1})$, so it does not alter the first-order standard error. Its finite-sample accuracy, and its own uncertainty when practically large, require assessment. Expected excess risk is nonnegative; a realized cross-fitted information estimate need not lie below its target, nor need estimates rise monotonically with training size. Training-size comparisons can assess the proposed $1/m$ approximation without treating overlapping fold comparisons as independent replicates.

\subsection{Contrasts, conditional gains, and normalized indices}

Fit the text, metadata, and full probes using common evaluation folds. Write their optimal risks as $R_X^*$, $R_U^*$, and $R_{XU}^*$, where $U=(T,W)$ denotes the prespecified metadata features. Each predictor family and transformation of the metadata is fixed in advance or handled within training-only selection.

\begin{corollary}[Joint inference]\label{cor:joint}
If Theorem~\ref{thm:information} holds for a fixed collection of probes, their information estimates are jointly asymptotically linear with influence vector $(\psi_1,\ldots,\psi_A)^\top$ and design covariance $\mathbb V_D\{(\psi_1,\ldots,\psi_A)^\top\}$. A contrast $I_a-I_b$ has influence function $\psi_a-\psi_b$, estimated using the paired loss differences $\ell_{b,i}-\ell_{a,i}$. Any continuously differentiable function of the information vector satisfies the corresponding multivariate delta method, provided its denominators are nonzero.
\end{corollary}

For example, the influence function for $I_X/\log_2K$ is $\psi_X/\log_2K$. The additional predictive information in text beyond metadata and its normalized version are
\begin{equation}\label{eq:conditional}
 C_{X\mid U}=R_U^*-R_{XU}^*=I_{XU}-I_U,
 \qquad N_{X\mid U}=\frac{C_{X\mid U}}{R_U^*},
\end{equation}
with influence functions
\begin{equation}\label{eq:conditional-if}
 \psi_C=\psi_{XU}-\psi_U,\qquad
 \psi_N=\frac{\psi_C}{R_U^*}+\frac{C_{X\mid U}}{(R_U^*)^2}\psi_U.
\end{equation}
These formulas retain the covariance generated by scoring the same reviews. Separate standard errors for the two probes cannot simply be added.

\begin{proposition}[Incremental information and approximation gaps]\label{prop:conditional}
If the full family contains every metadata-only predictor, $C_{X\mid U}\ge0$. Let $D_U$ and $D_{XU}$ denote their optimal conditional KL approximation gaps, measured in bits. Then
\begin{equation}\label{eq:conditional-gap}
 C_{X\mid U}=I(Y;X\mid U)+D_U-D_{XU}.
\end{equation}
In particular, equality with Shannon conditional mutual information holds if and only if $D_U=D_{XU}$, and holds when both conditional distributions are represented correctly. Irrespective of these gaps,
\begin{equation}\label{eq:telescoping}
 I_{XU}=I_U+C_{X\mid U}.
\end{equation}
If all estimates use the same reviews and weights, the estimated version of~\eqref{eq:telescoping} also holds exactly before rounding.
\end{proposition}

Thus the decomposition in the results section is an accounting identity for the chosen risk differences, not an empirical test of a chain rule for restricted predictor families. Its deviation from Shannon conditional information is the approximation-gap difference in~\eqref{eq:conditional-gap}, which is not identified by the three fitted risks alone. Likewise $I_X-C_{X\mid U}$ need not be nonnegative and is not, without further assumptions, a causal or unique measure of redundant information.

Nested families provide a useful capacity comparison: if $\mathcal V_1\subseteq\mathcal V_2$, then $I_{\mathcal V_1}\le I_{\mathcal V_2}\le I(X;Y)$. A richer probe can reveal predictive structure inaccessible to the linear probe, conditional on satisfactory estimation of both optima. There is a qualification for testing exact equality. If the two optimal predictive distributions coincide, their paired first-order influence difference is zero, so an ordinary paired Wald test is not valid at that null. Supplementary Proposition~\ref{prop:null} gives the second-order law at zero information for a regular logistic probe, and Section~\ref{sec:capacity-null} gives an independent-evaluation construction for nondegenerate capacity tests. Failure to reject equality does not establish that a linear probe recovers all Shannon information.

\subsection{Subgroup means and regressions of review scores}

Length curves, year curves, and regressions of information scores concern the performance of the \emph{globally fitted} probe on selected reviews. They are not automatically optimal information measures for the selected subpopulation. To formalize these analyses, let $a(Z)\in\mathbb R^q$ be a fixed covariate vector, with fixed $q$, $P\|a\|^4<\infty$, and $Q=P(aa^\top)\succ0$. For example, $a$ can contain length-bin indicators, year, log word count, interactions, and class indicators. Define
\begin{equation}\label{eq:regression-target}
 \beta_a=Q^{-1}P\{a s_{\theta^*}\},\qquad
 \widehat\beta_a=\widehat Q^{-1}\frac1n\sum_i a(Z_i)s_i,
 \qquad \widehat Q=\frac1n\sum_i a(Z_i)a(Z_i)^\top,
\end{equation}
and the sensitivity matrix
\begin{equation}\label{eq:sensitivity}
 G_a=P\{a(\nabla\ell_{\theta^*})^\top\}.
\end{equation}

\begin{theorem}[Inference for functionals of fitted review scores]\label{thm:functional}
Suppose Assumption~\ref{ass:regular} holds, the folds have equal sizes, and, in the stratified design, equal counts from each class in every fold. Let each probe be an empirical risk minimizer or a ridge fit with $\lambda_m=o(m^{-1/2})$. Then
\begin{equation}\label{eq:functional-if}
 \widehat\beta_a-\beta_a=\frac1n\sum_i\varphi_a(Z_i)+o_p(n^{-1/2}),
 \quad
 \varphi_a(z)=Q^{-1}\left[
 a(z)\{s_{\theta^*}(z)-a(z)^\top\beta_a\}
 +G_aJ^{-1}u(z)\right].
\end{equation}
Consequently $\sqrt n(\widehat\beta_a-\beta_a)$ converges to a mean-zero normal vector with covariance $V_{a,D}=\mathbb V_D(\varphi_a)$. A contrast has an ordinary normal limit when its limiting variance is positive.

Let $\widehat u_i=\nabla\widetilde\ell_{\widehat\theta^{(-k(i))}}(Z_i)$,
$\widehat J=n^{-1}\sum_i\nabla^2\widetilde\ell_{\widehat\theta^{(-k(i))}}(Z_i)$, and
$\widehat G_a=n^{-1}\sum_i a(Z_i)\widehat u_i^\top/\ln2$. Define
\begin{equation}\label{eq:functional-plugin}
 \widehat\varphi_{a,i}=\widehat Q^{-1}\left[
 a(Z_i)\{s_i-a(Z_i)^\top\widehat\beta_a\}
 +\widehat G_a\widehat J^{-1}\widehat u_i\right].
\end{equation}
Then $\widehat{\mathbb V}_D(\widehat\varphi_{a,i})\xrightarrow{p}V_{a,D}$. In particular, this covariance must be centered within class for the stratified design.

For a fixed measurable subgroup $g$ with $p_g=P(Z\in g)>0$, let
$R_g(\theta)=P(\ell_\theta\mid g)$ and $I_g=\log_2K-R_g(\theta^*)$. The subgroup score average has influence function
\begin{equation}\label{eq:subgroup-if}
 \varphi_g(z)=-\frac{\mathbf1_g(z)}{p_g}\{\ell_{\theta^*}(z)-R_g(\theta^*)\}
 +\nabla R_g(\theta^*)^\top J^{-1}u(z).
\end{equation}
Joint subgroup comparisons use the covariance of their influence functions, including when subgroups overlap.
\end{theorem}

The second term in~\eqref{eq:functional-if} is the first-order contribution of fitting the probe. It vanishes for the overall mean because $P\nabla\ell_{\theta^*}=0$. It need not vanish after weighting by a length indicator, year, or another review characteristic. Thus cross-fitting alone does not justify treating $s_i$ as an observed, error-free outcome in a subsequent regression. Theorem~\ref{thm:functional} supplies the correction for the longitudinal regressions and subgroup comparisons in the results section. Its proof, including the reuse of observations across overlapping training folds, is given in Supplementary Section~\ref{sec:proof-functional}.

The subgroup reference remains the global uniform prior. Equal total class counts do not imply equal class counts within a year or length bucket. Accordingly $I_g$ need not equal $H(Y\mid g)-\inf_fP(-\log_2 f\mid g)$ and may be negative. Estimated centering constants, data-chosen cutpoints, or averages of fitted counterfactual covariate vectors require their own delta-method terms. Supplementary Section~\ref{sec:standardization} provides the term for standardized predictions. Comparing predicted curves at observed and fixed review lengths is a descriptive composition adjustment. It does not establish causal mediation by review length.

\subsection{Scope for the expanded game-held-out design}

The independent-review results directly address a separately fitted focal-only probe when reviews are independent conditional on class. They do not automatically apply to the focal subset of the 15-class analysis, because its scores also depend on fits trained with the pool games. In the expanded design, background games are held out as whole units. This evaluates recognition of an unseen game within a known genre group. It is not rejection of an unknown genre, and therefore is not classical open-set classification.

For a superpopulation interpretation across games, independent units are games and every pool must have a growing number of such units. Supplementary Theorem~\ref{thm:clusters} gives the corresponding optimal-risk limit using independent cluster averages and a covariance based on games, with no within-game independence requirement. Its application requires the sampling weights to define the same target in training and evaluation. Equal-game and review-weighted targets differ. The present pools contain 40, 25, 6, 8, and 11 games; increasing reviews per game does not supply the growing-game asymptotics required by that theorem. In particular, a conventional normal interval cannot be certified by the 100,000 reviews in a pool with only six games. The primary game-held-out results should therefore report per-game performance and sensitivity across admissible splits, with any cluster-based uncertainty explicitly tied to its assumptions.

There is a further distinction if the finite collection of games is held fixed. Removing whole games can change the population mixture and its optimal probe, even as the number of reviews grows. Such fold-specific transfer performance is a valid evaluation target, but it need not estimate the single-mixture optimum in~\eqref{eq:target}. Keeping that distinction explicit prevents an independent-review theorem from being used to justify unseen-game inference it does not cover.

\section{Results}\label{sec:results}

\subsection{Review-level scores and variation across games}\label{subsec:score-results}

We begin with the distributions underlying the subsequent aggregate comparisons. For each review, $s_i$ measures the logarithmic improvement in the probability assigned to its observed class relative to the uniform baseline. A score of one bit corresponds to doubling that probability; a negative score indicates that the fitted probe assigns less probability to the observed class than the baseline does. It does not establish that the review is factually misleading or unhelpful. For a group $g$ containing $n_g$ reviews, our basic summary is
$\overline s_g=\frac{1}{n_g}\sum_{i\in g}s_i$.
Taking $g$ to be the full balanced sample gives the estimated predictive-information gain, $\widehat I_{\mathcal V}=\overline s$. Restricting $g$ gives a subgroup summary against the same global reference. For pool comparisons reported with equal game weights, we first average within each contributing game and then average those game-specific means. We retain distributions alongside these summaries to reveal heterogeneity that a mean conceals.

\begin{figure}[htbp]
\centering
\includegraphics[width=0.94\linewidth]{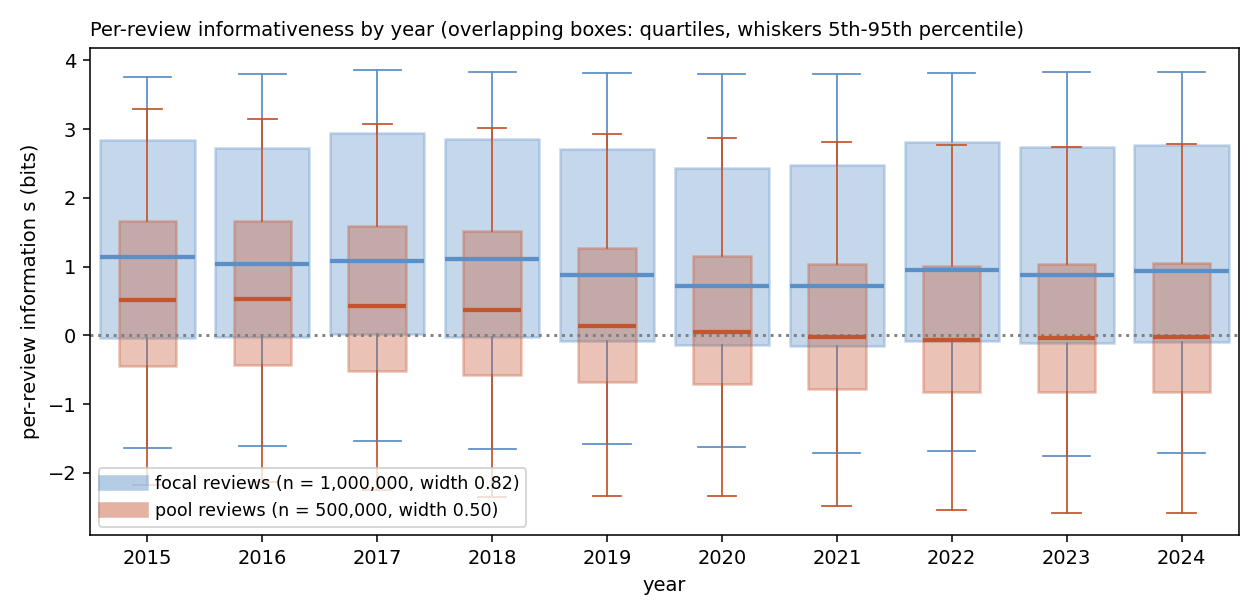}
\caption{Distributions of out-of-fold pointwise scores by calendar year. The wider boxes represent focal reviews and the narrower boxes pool reviews. All scores use the same 15-class reference distribution.}
\label{fig:score-distributions}
\end{figure}

\revs{In} Figure~\ref{fig:score-distributions}\revs{, we plot} the score distributions by year and response type. \revs{We see that focal} reviews have an upper quartile near \rev{2.7} bits and a lower quartile below zero; pool reviews are concentrated closer to zero. Both have a substantial lower tail, reflecting reviews to which the classifier assigns a small probability of the observed label. Across the full sample, 66.6\% of reviews have positive scores. The mean is 1.121 bits for focal reviews and 0.257 bits for pool reviews, a difference of 0.864 bits.

This difference is consistent with the distinct prediction tasks. The focal evaluation recognizes additional reviews of games represented in training. The pool evaluation must transfer to a game excluded from supervised fitting, using a heterogeneous family label shared by several products. Language characteristic of a held-out pool game can also resemble a related focal title, diverting probability away from its observed pool. Accordingly, the lower pool mean is consistent with transfer difficulty, within-pool heterogeneity, and competition among overlapping gameplay vocabularies. It cannot be interpreted as evidence that pool reviews intrinsically contain less useful information for readers.

\begin{landscape}
\begin{figure}[p]
\centering
\includegraphics[width=0.98\linewidth]{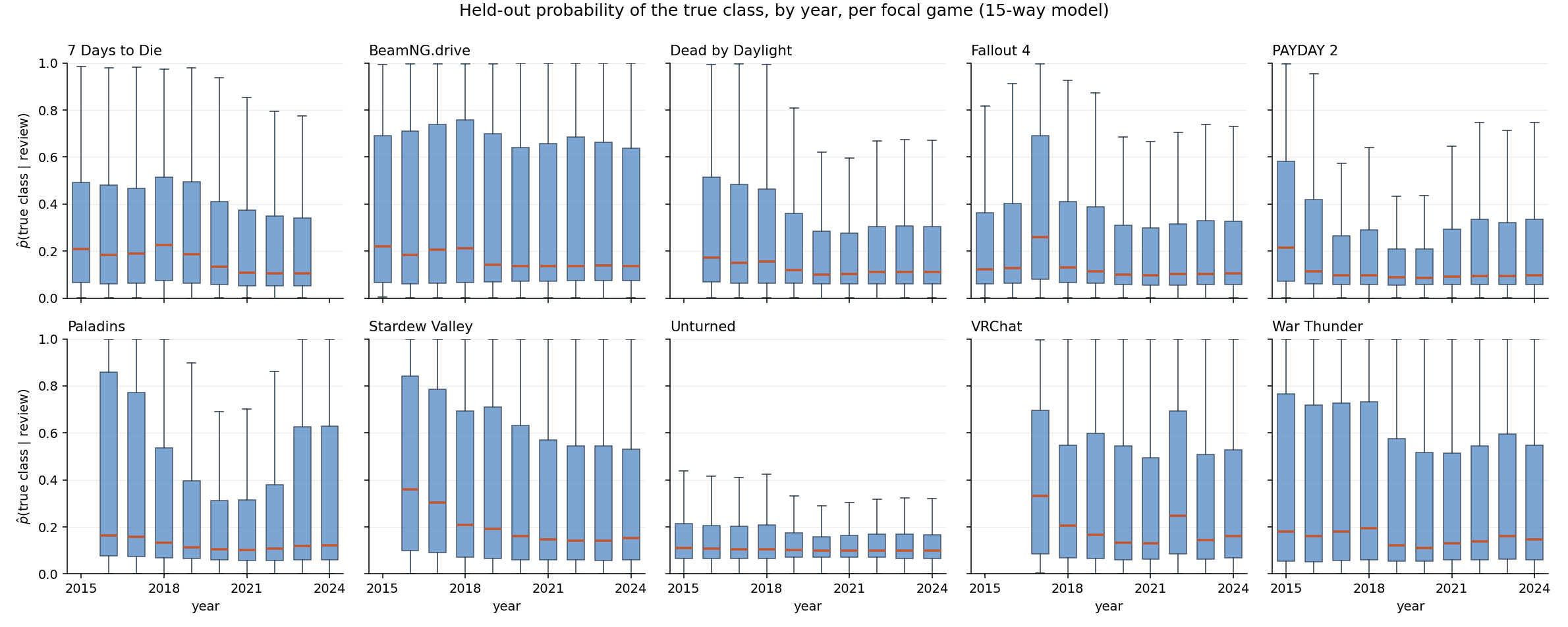}
\caption{Distribution of the probability assigned to the observed focal game, separately by game and calendar year. Each probability is evaluated out of fold in the 15-class model. 
}
\label{fig:game-year-probabilities}
\end{figure}
\end{landscape}

\revs{In} Figure~\ref{fig:game-year-probabilities}\revs{, we plot} the probability assigned to the true label by focal game and year. \revs{We observe} a reduction in the confidently identified upper tail for several titles, rather than a uniform shift across all reviews. From the first to last observed years, the reported median changes from approximately 0.36 to 0.15 for Stardew Valley, 0.18 to 0.15 for War Thunder, 0.12 to 0.11 for Fallout 4, and 0.11 to 0.10 for Unturned. The relatively stable, low probabilities for Unturned and the later flattening for BeamNG.drive and VRChat show that a common monotone temporal trajectory would be inadequate. These are descriptive changes within the available game histories; in particular, 7 Days to Die has no 2024 observations.

\begin{figure}[htbp]
\centering
\includegraphics[width=0.87\linewidth]{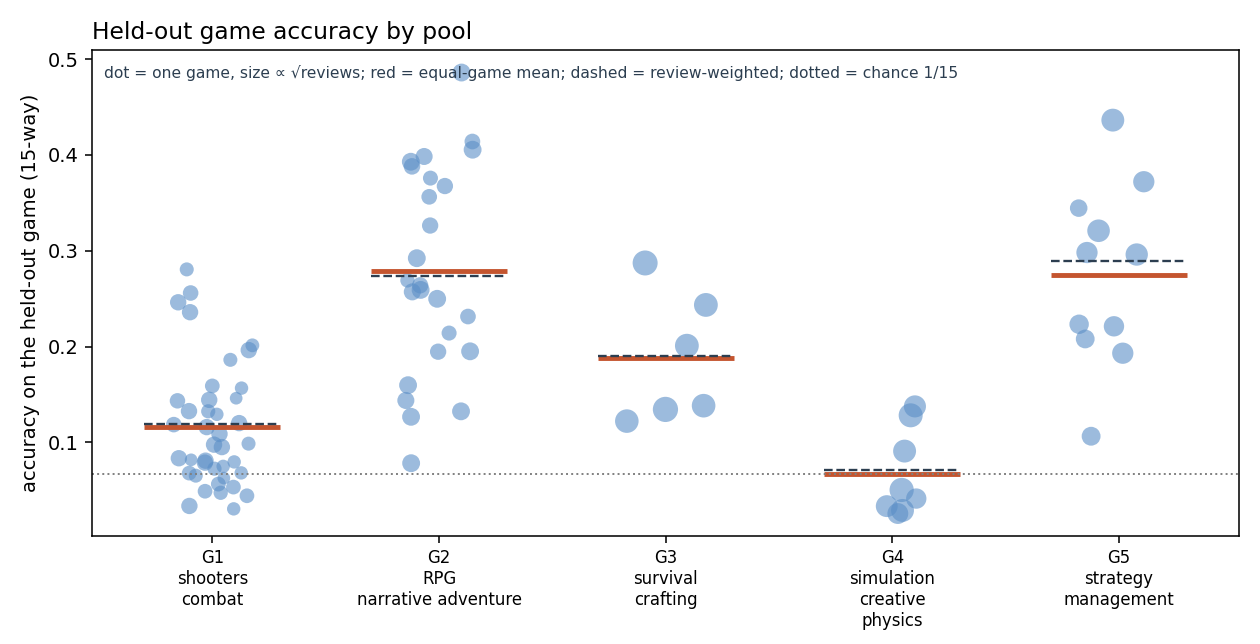}
\caption{Accuracy for the 90 held-out pool games. Games, rather than individual reviews, are the units used to describe transfer heterogeneity. The reference accuracy is $1/15$.}
\label{fig:pool-game-performance}
\end{figure}

\revs{Next, we study the pools. Here} the excluded unit is a game, so we additionally summarize performance with equal weight per game. If $\widehat A_a$ and $\widehat R_a$ denote accuracy and mean logarithmic loss for game $a$, a pool's equal-game summaries average these quantities over its member games. \revs{In} Figure~\ref{fig:pool-game-performance} and Table~\ref{tab:pool-game-performance}\revs{, we see} considerable heterogeneity. Across all 90 games, equal-game accuracy is 0.181, compared with 0.188 when the sampled pool reviews are weighted equally. Seventy-six games exceed the uniform-guessing accuracy of $1/15$, but 21 have negative mean information scores. These statements are compatible because accuracy depends only on the largest predicted probability, whereas logarithmic loss also penalizes confident errors. Accuracy ranges from 0.026 for theHunter: Call of the Wild to 0.486 for Grim Dawn.

\begin{table}[htbp]
\centering\small
\caption{Pool performance with equal weight per game. Intervals are the reported 95\% game-bootstrap intervals for accuracy, resampling games within pools; they are not probe-adjusted information intervals. Logarithmic loss is in bits for the 15-class prediction task.}
\label{tab:pool-game-performance}
\begin{tabular}{lrrrr}
\toprule
Pool & Games & Accuracy & Reported interval & Log loss\\
\midrule
$G_1$ & 40 & 0.116 & 0.097--0.136 & 3.62\\
$G_2$ & 25 & 0.279 & 0.236--0.320 & 3.30\\
$G_3$ & 6 & 0.188 & 0.143--0.240 & 3.66\\
$G_4$ & 8 & 0.067 & 0.041--0.098 & 4.49\\
$G_5$ & 11 & 0.274 & 0.219--0.327 & 3.28\\
All pool games & 90 & 0.181 & 0.166--0.197 & 3.57\\
\bottomrule
\end{tabular}
\end{table}

The focal-only analysis also exhibits substantial score dispersion and declining true-label probabilities for several games (Supplement~\ref{sec:robustness}). It provides no analogue of unseen-game pool performance, because its training and evaluation folds contain reviews of the same ten games.

\subsection{Classification errors and proximity to genre pools}\label{subsec:confusion-results}

\begin{figure}[p]
\centering
\includegraphics[width=\linewidth,height=0.74\textheight,keepaspectratio]{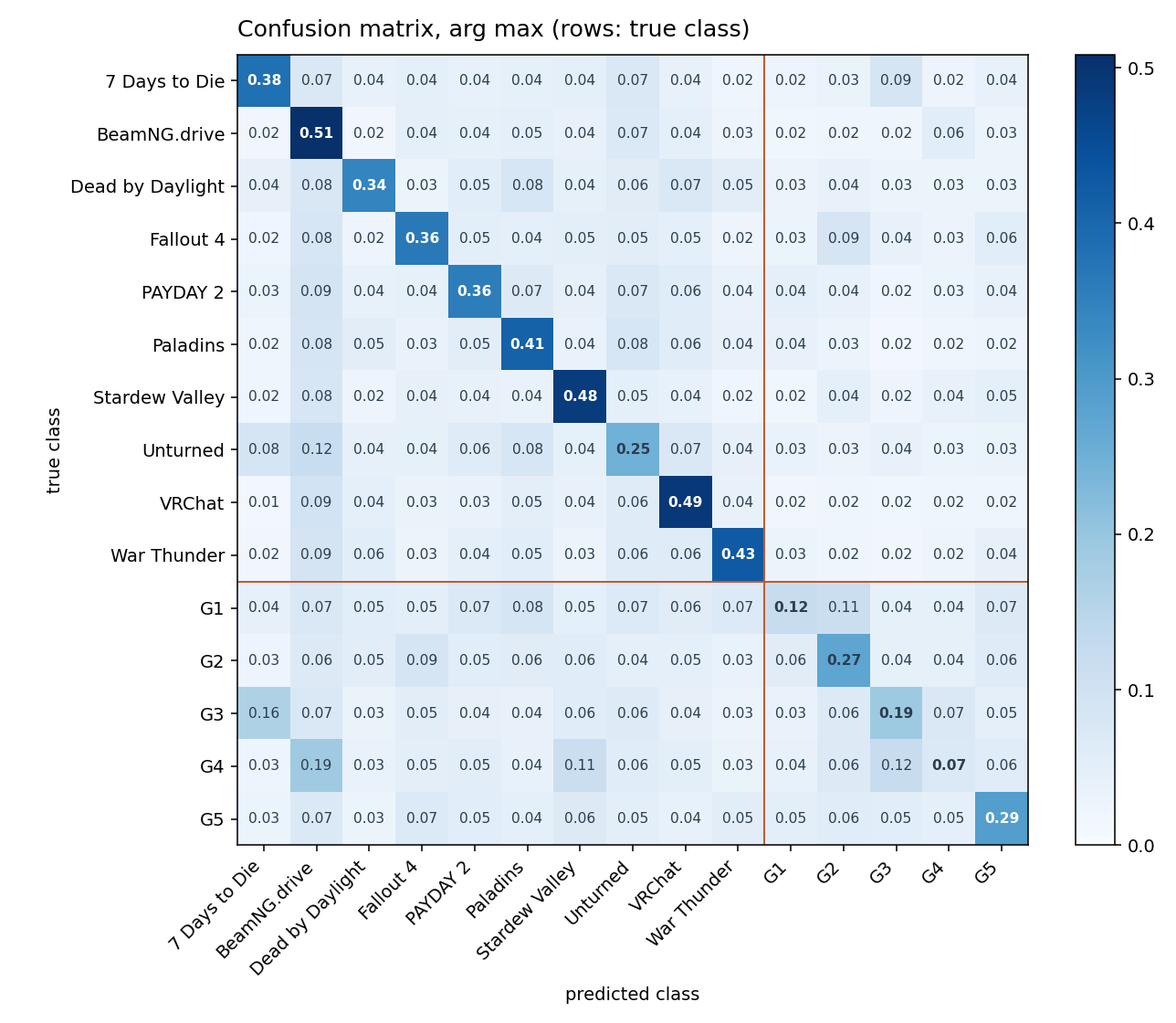}
\caption{Out-of-fold confusion matrix for the 15-class model. Each row gives the fraction of reviews of the indicated class assigned to each class by the largest predicted probability. The separators distinguish focal-game and pool labels.}
\label{fig:confusion-matrix}
\end{figure}

\revs{In Figure~\ref{fig:confusion-matrix}, we plot the confusion matrix, which} converts each out-of-fold probability vector into its largest-probability class. \revs{We see that every} focal game is recognized more often than under uniform guessing: diagonal entries range from approximately 0.25 for Unturned to 0.51 for BeamNG.drive. Recognition varies more sharply among the pool labels. Strategy and role-playing achieve diagonal entries of approximately 0.29 and 0.27, respectively, whereas simulation is near 0.07. These class-level, review-weighted entries differ slightly from the equal-game summaries in Table~\ref{tab:pool-game-performance}.

\revs{We observe that the errors} are interpretable in terms of gameplay. Survival-pool reviews are frequently assigned to 7 Days to Die; simulation-pool reviews are assigned to BeamNG.drive or Stardew Valley; and shooter-pool errors are distributed among the focal games with prominent combat mechanics. \revs{Next, to} assess this interpretation independently of the 15-class argmax, \revs{we compare} two row-normalized proximity measures \revs{in Table~\ref{tab:proximity}}. The first uses Jaccard overlap of prespecified gameplay descriptors. The second averages the predictions of an auxiliary classifier trained only on the five pools and applied to focal reviews with the corresponding fold exclusions. Supplementary Section~\ref{sec:proximity} gives the definitions and descriptor coding.

\begin{table}[p]
\centering\footnotesize
\setlength{\tabcolsep}{3pt}
\caption{Focal-game proximity to the five pools. The left block uses prespecified descriptors and the right block uses an auxiliary five-pool classifier. Entries are rounded row-normalized weights, not probabilities of true genre membership.}
\label{tab:proximity}
\resizebox{0.7\linewidth}{!}{%
\begin{tabular}{lrrrrr@{\hspace{10pt}}rrrrr}
\toprule
&\multicolumn{5}{c}{Descriptor-based}&\multicolumn{5}{c}{Review-based}\\
\cmidrule(lr){2-6}\cmidrule(lr){7-11}
Game&$G_1$&$G_2$&$G_3$&$G_4$&$G_5$&$G_1$&$G_2$&$G_3$&$G_4$&$G_5$\\
\midrule
7 Days to Die&.27&.20&.53&.00&.00&.19&.14&.39&.14&.15\\
BeamNG.drive&.00&.16&.16&.68&.00&.16&.14&.15&.42&.14\\
Dead by Daylight&.45&.27&.27&.00&.00&.30&.19&.20&.16&.15\\
Fallout 4&.23&.46&.30&.00&.00&.19&.26&.19&.17&.20\\
PAYDAY 2&.83&.17&.00&.00&.00&.28&.20&.16&.19&.17\\
Paladins&.83&.17&.00&.00&.00&.39&.18&.14&.14&.15\\
Stardew Valley&.00&.27&.45&.12&.15&.16&.18&.21&.25&.20\\
Unturned&.27&.20&.53&.00&.00&.25&.17&.25&.17&.16\\
VRChat&.00&.33&.33&.33&.00&.24&.20&.19&.21&.16\\
War Thunder&.51&.14&.00&.14&.20&.31&.16&.15&.17&.21\\
\bottomrule
\end{tabular}}
\end{table}

\revs{We see that the} reported nearest-pool assignments agree for seven of the ten focal games. The strongest alignments include 7 Days to Die with survival, BeamNG.drive with simulation, Fallout 4 with role-playing, and the focal shooters with combat/action. The review-based weights are much more diffuse than the descriptor weights, ranging from approximately 0.14 to 0.42. The auxiliary classifier's equal-game accuracy is 0.37 in the five-pool task, against a reference of 0.20, so these weights support a directional comparison rather than a precise taxonomy. VRChat has no close pool counterpart. Rounded weights can create apparent ties, as for Unturned, and should not be used to reconstruct the reported nearest-pool count.

Without the pools, the focal-only confusion matrix shows errors spread approximately diffusely over other focal labels, with meaningful departures from uniformity, including \rev{elevated BeamNG.drive and Unturned columns} (Supplement~\ref{sec:robustness}). Thus broad ambiguity is present in both designs; the expanded label set additionally exposes confusion between a named product and its broader gameplay family.

\subsection{Aggregate information, review length, and calendar time}\label{subsec:aggregate-results}

\revs{In} Table~\ref{tab:information-summary}\revs{, we report} the overall information estimate and its focal and pool components. The uniform 15-class reference has entropy $\log_2 15=3.907$ bits, and mean out-of-fold logarithmic loss is 3.073 bits. Their difference is 0.833 bits, or 21.3\% of the reference entropy. The corresponding accuracy is 0.330. Since ten of the fifteen equally sampled classes are focal games, the overall mean is the weighted combination $(2/3)(1.121)+(1/3)(0.257)=0.833$ to reported precision. The focal and pool columns are subgroup means against the common 15-class baseline; 3.907 is not the entropy of the label restricted to either subgroup.

\begin{table}[htbp]
\centering\small
\caption{Information summaries in bits. Panel A retains all fifteen alternatives and weights sampled reviews equally. Panel B renormalizes the fitted probabilities over the indicated subset of labels; it does not refit the classifier. Small discrepancies reflect rounding.}
\label{tab:information-summary}
\begin{tabular}{lrrr}
\toprule
\multicolumn{4}{l}{A. Common 15-class reference}\\
Quantity & All reviews & Focal reviews & Pool reviews\\
\midrule
Reference log loss &3.907&3.907&3.907\\
Held-out log loss &3.073&2.785&3.650\\
Mean score &0.833&1.121&0.257\\
Mean score/reference &0.213&0.287&0.066\\
Accuracy &0.330&0.401&0.188\\
\midrule
\multicolumn{4}{l}{B. Restricted probability vectors}\\
Task & Accuracy & Log loss & Mean score\\
\midrule
Focal, ten alternatives &0.450&2.296&1.026\\
Pools, five alternatives &0.370&2.198&0.124\\
\bottomrule
\end{tabular}
\end{table}

The restricted comparisons in Panel B answer a different question. For a known subset $B$ of admissible labels, define
\[
 \widehat p_B(c\mid X_i)=
 \frac{\widehat p(c\mid X_i)}{\sum_{h\in B}\widehat p(h\mid X_i)},\qquad c\in B,
 \quad s_{i,B}=\log_2\{|B|\widehat p_B(Y_i\mid X_i)\}.
\]
The reference entropies are then $\log_2 10$ and $\log_2 5$. Removing inadmissible alternatives raises accuracy to 0.450 and 0.370, respectively, but the associated information gains are 1.026 and 0.124 bits because the reference prediction task has also become easier. These values should not be compared as if they used the same baseline as Panel A. The separately fitted focal-only analysis yields \rev{1.050} bits and accuracy \rev{0.457} (Supplement~\ref{sec:robustness})\rev{, close to the renormalized values}; its different \rev{eligibility rule}, study window, and training problem preclude \rev{a controlled comparison}.

\begin{figure}[htbp]
\centering
\includegraphics[width=0.93\linewidth]{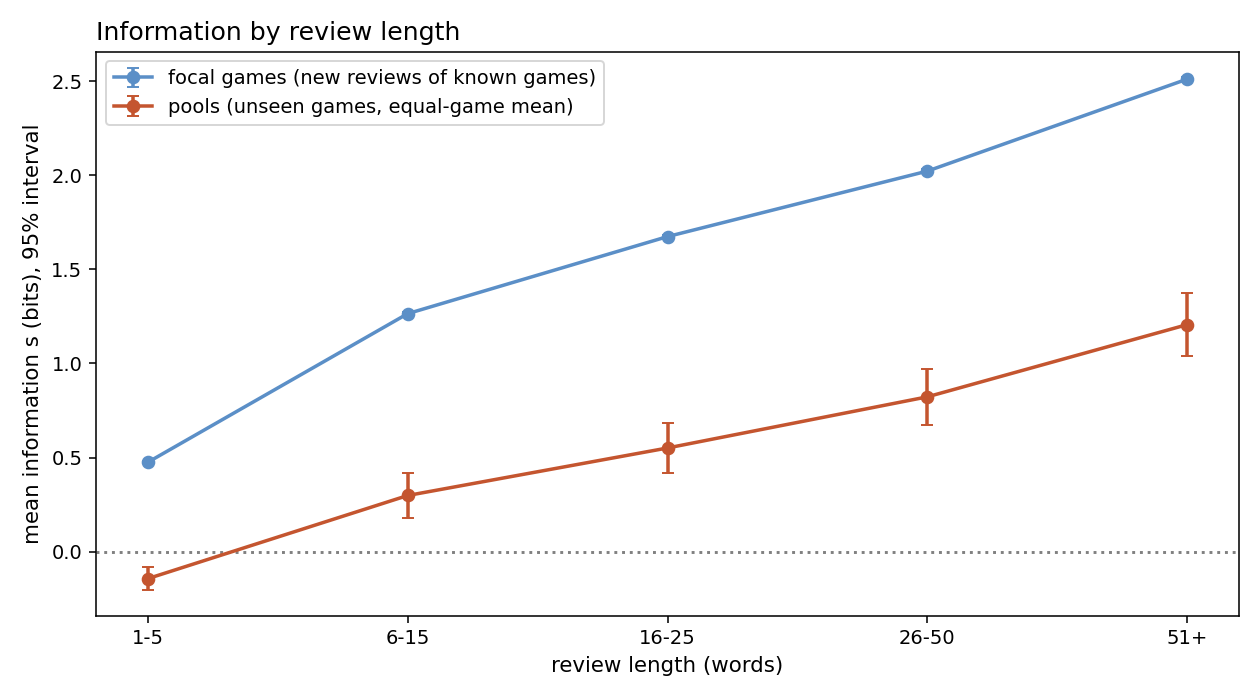}
\caption{Mean pointwise score by word-count group. Focal summaries use review-level design stratification; pool summaries weight contributing games equally. Displayed intervals are subject to the inferential qualifications in Section~\ref{subsec:uncertainty-results}.}
\label{fig:information-length}
\end{figure}

\revs{Next, we study how the score varies with review length. In Figure~\ref{fig:information-length} and Table~\ref{tab:information-length}, we report the mean score by word-count group. We see that length} is strongly associated with information in both components. Mean focal scores increase from 0.48 bits for one to five words to 2.51 bits for at least 51 words. Equal-game pool means increase from $-0.14$ to 1.21 bits across the same bins. The focal--pool difference ranges from 0.62 to 1.30 bits, so the pool summary is lower in every reported length bin, although the difference is not constant and the two summaries use different weights. Nearly half the focal sample consists of reviews of at most five words. Word-count bins therefore summarize both a strong gradient in specificity and substantial variation in the prevalence of different review lengths. These associations do not identify the effect of adding words to a particular review.

\begin{table}[htbp]
\centering\small
\caption{Review counts and mean pointwise scores by length. Counts describe sampled reviews; pool means give equal weight to contributing games.}
\label{tab:information-length}
\begin{tabular}{lrrrr}
\toprule
Words & Focal reviews & Focal mean & Pool reviews & Pool mean\\
\midrule
1--5&461,691&0.48&187,021&$-0.14$\\
6--15&255,131&1.26&127,019&0.30\\
16--25&101,526&1.67&57,714&0.55\\
26--50&95,420&2.02&61,398&0.82\\
51 or more&86,232&2.51&66,848&1.21\\
\bottomrule
\end{tabular}
\end{table}

\begin{figure}[htbp]
\centering
\includegraphics[width=0.93\linewidth]{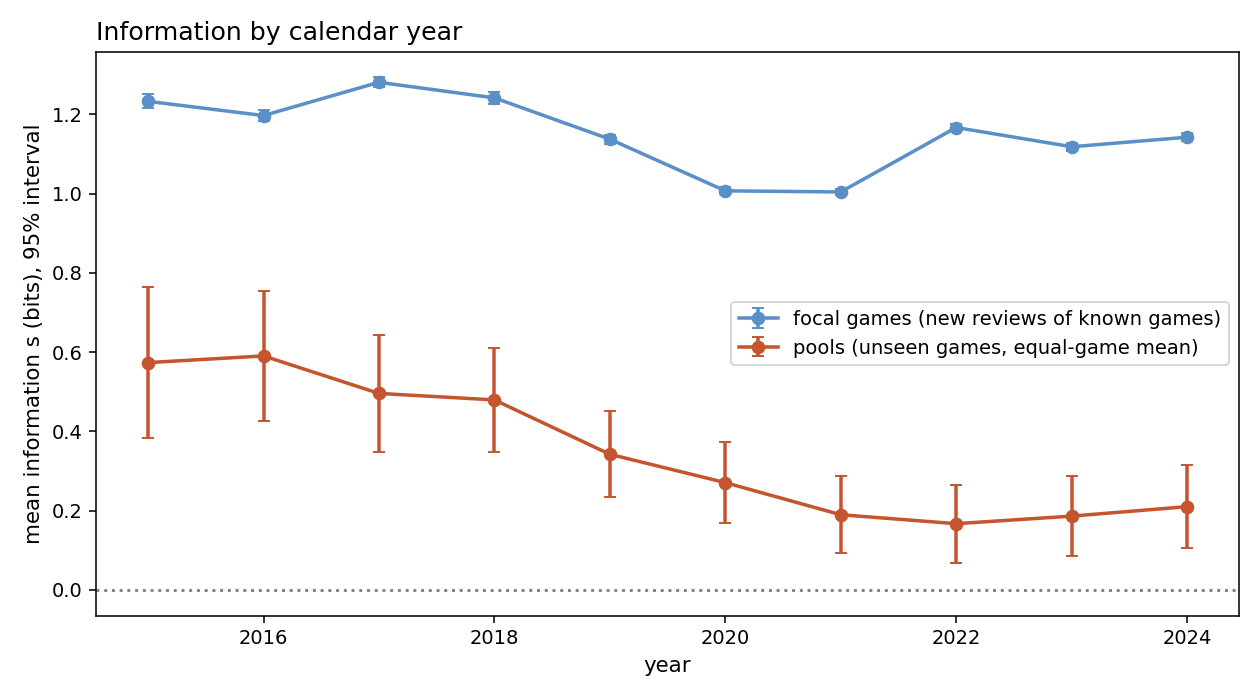}
\caption{Annual mean pointwise information scores for focal and pool reviews. Pool means weight games represented in that year equally. Differences in game coverage and review lengths contribute to the observed trends. Interval interpretation is discussed in Section~\ref{subsec:uncertainty-results}.}
\label{fig:information-year}
\end{figure}

\revs{In} Figure~\ref{fig:information-year}\revs{, we plot the} annual summaries. \revs{We see that focal} information falls from 1.23 bits in 2015 to a minimum of approximately 1.00 in 2021, then increases to 1.14 in 2024. Mean focal review length declines from approximately \rev{33 to 15} words over the endpoints. Pool information decreases from 0.57 bits in 2015 to approximately 0.19 in the years after 2020. The annual pool comparison includes 34 games in 2015\rev{, all 90 in 2019--2023, and 72 in 2024}. Common annual review quotas across pools therefore do not imply a fixed game composition. The distinct weights and coverage of annual and aggregate summaries also mean that an average of the plotted annual values need not equal the review-weighted pool mean in Table~\ref{tab:information-summary}.

The focal-only sensitivity analysis reproduces the strong positive length gradient and a declining raw annual information series. Its different start year and composition change the magnitudes of those trends; Supplement~\ref{sec:robustness} reports the corresponding tables and plots.

\subsection{Uncertainty guarantees and their empirical scope}\label{subsec:uncertainty-results}

Section~\ref{sec:theory} provides asymptotic uncertainty guarantees for specified targets under explicit sampling and estimation assumptions. For an overall optimum-based information estimate with nonzero limiting variance, Theorem~\ref{thm:information} yields a normal interval based on the design covariance of the score. Local optimality removes the leading effect of estimating the probe. Under balanced independent-review sampling, the variance is centered within classes rather than computed as though the class counts were random. The result requires a common target distribution, adequate estimation of its optimal probe, and the stated regularity conditions; cross-fitting alone is insufficient.

For a year or length group, the relevant influence function is instead equation~\eqref{eq:subgroup-if}. It combines variation in the group's scores with the change induced by fitting the classifier. A theoretically justified interval for $\overline s_g$ therefore has the form
\begin{equation}\label{eq:result-subgroup-ci}
 \overline s_g\ \pm\ z_{1-\alpha/2}
 \sqrt{\widehat{\mathbb V}_D(\widehat\varphi_g)/n},
\end{equation}
under the conditions of Theorem~\ref{thm:functional}. Joint covariances of the influence functions give intervals for differences between groups, including overlapping groups. They do not automatically give simultaneous coverage for an entire plotted curve. The same theorem supplies the additional probe-estimation term for fixed-dimensional regressions of the fitted scores.

These guarantees must be distinguished from the numerical intervals \rev{shown} here. \rev{In the length and year figures, the focal intervals are} based on review-level stratification and \rev{the pool intervals on} variation across games; the regression table below uses game-clustered standard errors. \rev{None of these calculations includes} the probe-estimation term. We therefore \rev{present them as descriptive} uncertainty summaries, without claiming nominal coverage under the full two-stage procedure. In particular, the focal observations in the 15-class model are scored by fits that also depend on pool games, so the independent-review result cannot simply be applied to the focal subset in isolation.

For transfer to a superpopulation of games, the cluster extension in Supplementary Theorem~\ref{thm:clusters} uses games as independent units and requires their number to increase, with training and evaluation weights defining a common target. It does not obtain precision from arbitrarily many reviews of six survival games. Furthermore, the optimized finite-game folds and the unequal-game training weights need not satisfy that theorem directly. These distinctions explain why pool intervals are much wider than focal intervals and delimit the guarantees that can accompany the empirical estimates. 

\subsection{Longitudinal adjustment and length standardization}\label{subsec:longitudinal-results}

To separate temporal composition from differences among reviews of comparable length, we fit the following score regression separately to focal and pool reviews:
\begin{equation}\label{eq:empirical-longitudinal}
 s_i=\beta_0+\beta_1 t_i+\beta_2 l_i+\beta_3t_i l_i
       +\gamma_{A_i}+\varepsilon_i,
\end{equation}
where $t_i=T_i-\overline T$, $l_i=\log_2 W_i-\overline{\log_2 W}$, and $\gamma_{A_i}$ is a game fixed effect, with one category omitted. \rev{Both variables are centered at their means in the full sample of 1.5 million reviews, 2020.13 for the year and 2.94 for $\log_2 W$ (a reference length of 7.7 words), so the focal and pool regressions share one reference point.} Thus $\beta_1$ is the annual slope at the reference log length, $\beta_2$ is the association with a doubling of word count at the reference year, and $\beta_3$ describes how that length slope changes over time. These are conditional linear-projection coefficients, not causal effects or literal information per word.

\revs{In} Table~\ref{tab:longitudinal}\revs{, we report the estimates. We see} a strong positive length association: 0.3732 bits per doubling for focal reviews and 0.2375 bits for pool reviews. At the reference length, the focal annual coefficient is 0.0124 bits, with reported standard error 0.0080 and $p=0.120$. The analogous pool coefficient is $-0.0200$ bits per year, with standard error 0.0037. The time-by-length interactions are small relative to their reported standard errors. Accordingly, the fitted model does not show a clear common decline at comparable length among focal reviews, whereas pool scores retain a negative temporal association after adjustment for length and additive game differences. Game effects address persistent differences among games but do not remove time-varying selection or identify a causal within-game mechanism.

\begin{table}[htbp]
\centering\small
\caption{Longitudinal score regressions with game fixed effects and centered year and log word count. Standard errors and $p$-values \rev{are clustered by game} (10 focal clusters and 90 pool clusters). They \rev{do not include} the probe-estimation correction; see Section~\ref{subsec:uncertainty-results}.}
\label{tab:longitudinal}
\begin{tabular}{llrrr}
\toprule
Sample & Term & Coefficient & SE & $p$-value\\
\midrule
Focal & Year &0.0124&0.0080&0.120\\
 & $\log_2$ word count &0.3732&0.0251&$<0.001$\\
 & Year $\times\log_2$ word count &$-0.0009$&0.0033&0.785\\
\midrule
Pool & Year &$-0.0200$&0.0037&$<0.001$\\
 & $\log_2$ word count &0.2375&0.0213&$<0.001$\\
 & Year $\times\log_2$ word count &$-0.0018$&0.0028&0.508\\
\bottomrule
\end{tabular}
\end{table}

The ten focal-game clusters warrant particular caution in interpreting the reported $p$-values. Moreover, the fixed-dimensional regression theorem does not by itself cover asymptotics in which a separate fixed effect is added for each new game. A growing-game analysis would require an appropriate within-game formulation or an additional result permitting that nuisance dimension to increase.

\revs{Next, we} allow a separate intercept and log-length slope for each year,
\begin{equation}\label{eq:empirical-standardization}
 s_i=\alpha_{T_i}+b_{T_i}\log_2 W_i+\delta_{A_i}+\varepsilon_i.
\end{equation}
For each year, we compare fitted means at observed lengths with the reported fixed-length means evaluated at a common sample-based reference length. Holding length fixed does not by itself impose a common game distribution. Let $\Delta_{\rm obs}$ and $\Delta_{\rm fixed}$ be the endpoint changes in these two series. Their difference, $\Delta_{\rm length}=\Delta_{\rm obs}-\Delta_{\rm fixed}$, describes the component associated with changing lengths under the fitted model.

\begin{figure}[htbp]
\centering
\includegraphics[width=0.94\linewidth]{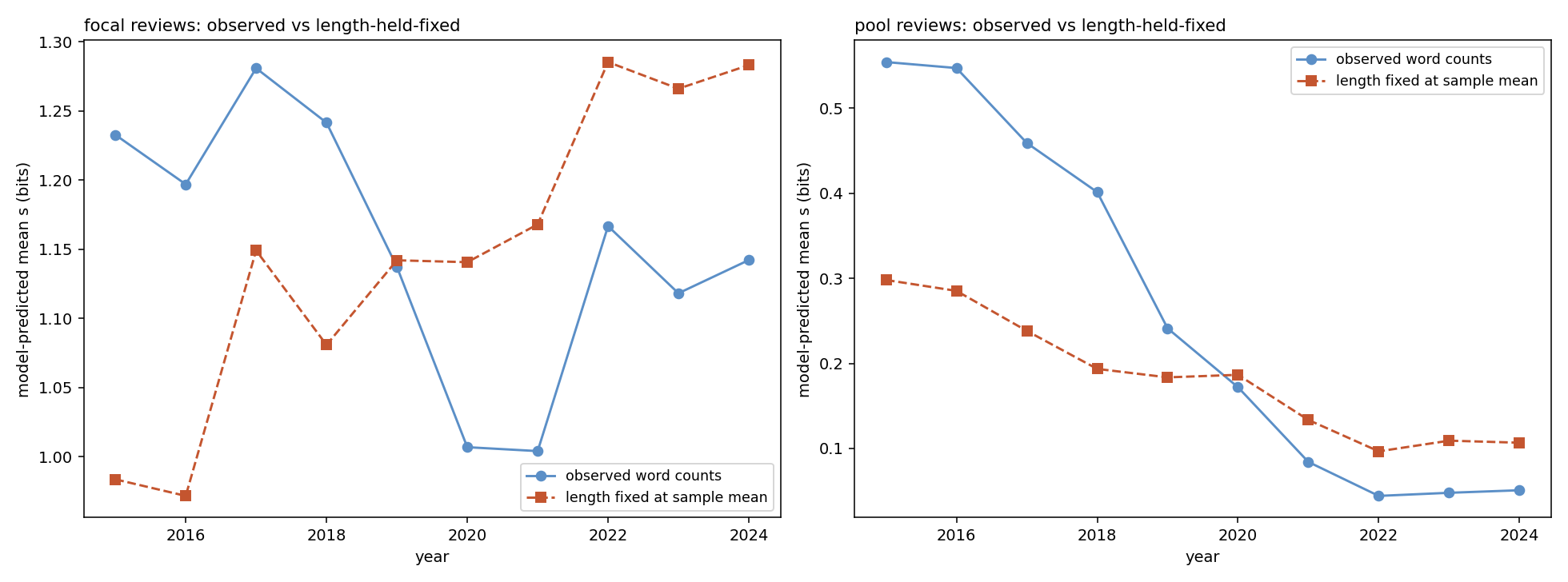}
\caption{Observed-length and fixed-length fitted temporal summaries. The fixed-length series evaluates predictions at a common sample-based reference length. The comparison is a statistical standardization, not a decomposition into causal direct and mediated effects.}
\label{fig:time-standardization}
\end{figure}

\begin{table}[htbp]
\centering\small
\caption{Reported 2015--2024 changes in fitted score summaries (bits). The length-associated component is the observed-length change minus the fixed-length change.}
\label{tab:standardization}
\begin{tabular}{lrrr}
\toprule
Sample & Observed lengths & Fixed length & Length-associated\\
\midrule
Focal &$-0.09$&0.30&$-0.39$\\
Pool &$-0.50$&$-0.19$&$-0.31$\\
\bottomrule
\end{tabular}
\end{table}

\revs{In Figure~\ref{fig:time-standardization} and Table~\ref{tab:standardization}, we report the two fitted series and their endpoint changes.} For focal reviews, the reported change is $-0.09$ bits at observed lengths but $+0.30$ bits at fixed length, leaving a $-0.39$-bit length-associated component. Shortening is therefore sufficient, within this descriptive model, to account for the observed focal decline and to offset a positive fixed-length change. For pools, the corresponding changes are $-0.50$, $-0.19$, and $-0.31$ bits. The length-associated component represents approximately 62\% of the fitted decline; a negative fixed-length change remains. These are model-based summaries and need not coincide with endpoint differences in the equal-game annual curve.

The more flexible year-specific model and the constant-slope regression estimate different summaries; the positive focal fixed-length endpoint change is therefore compatible with an imprecisely estimated small annual coefficient in Table~\ref{tab:longitudinal}. Uncertainty for the standardized changes would combine the regression influence function with the estimated-reference-distribution term in equation~\eqref{eq:standardized-if}. \rev{We have not computed probe-adjusted intervals for this decomposition} and do not infer significance for its components.

The focal-only comparison supports the stable positive length association: its estimated coefficient is \rev{0.3656} bits per doubling, close to 0.3732 in the expanded focal analysis. It also shows that shortening accounts descriptively for its raw decline\rev{: over 2013--2024 the fitted change is $-0.208$ bits at observed lengths and $+0.245$ bits at fixed length. The positive fixed-length change has the same sign as the $+0.30$ bits of the expanded analysis, and neither time-by-length interaction is distinguishable from zero with game-clustered standard errors.} Supplement~\ref{sec:robustness} presents these \rev{comparisons without treating the focal-only analysis} as a controlled removal of pools.

\subsection{Reviewer recommendations and audience reactions}\label{subsec:audience-results}

\revs{Finally, we} compare the review-level score with the reviewer's recommendation and with subsequent audience reactions. The recommendation records whether the author recommends the game; helpfulness ratings and funny votes record responses from other users. The recommendation and voting fields are not supplied to the classifier. Their association with $s_i$ examines whether product specificity corresponds to other dimensions of reviewing behavior.

\begin{landscape}
\begin{figure}[p]
\centering
\includegraphics[width=\linewidth]{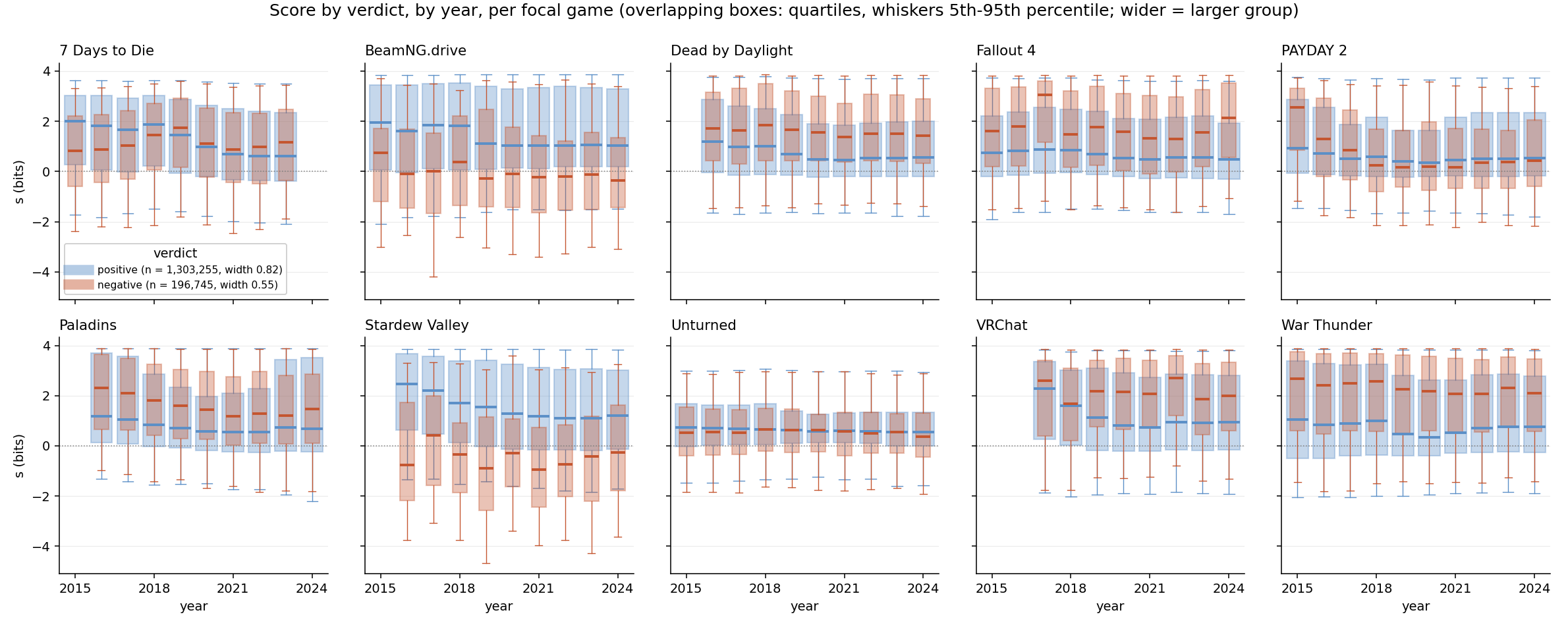}
\caption{Pointwise scores by the reviewer's positive or negative recommendation, focal game, and calendar year. Boxes show quartiles and whiskers the fifth and ninety-fifth percentiles; box widths distinguish the displayed categories and are not measures of precision. The recommendation is the review author's assessment of the game. \rev{The legend counts refer to the full analysis sample; see the text.}}
\label{fig:audience-verdict}
\end{figure}
\end{landscape}

\begin{landscape}
\begin{figure}[p]
\centering
\includegraphics[width=\linewidth]{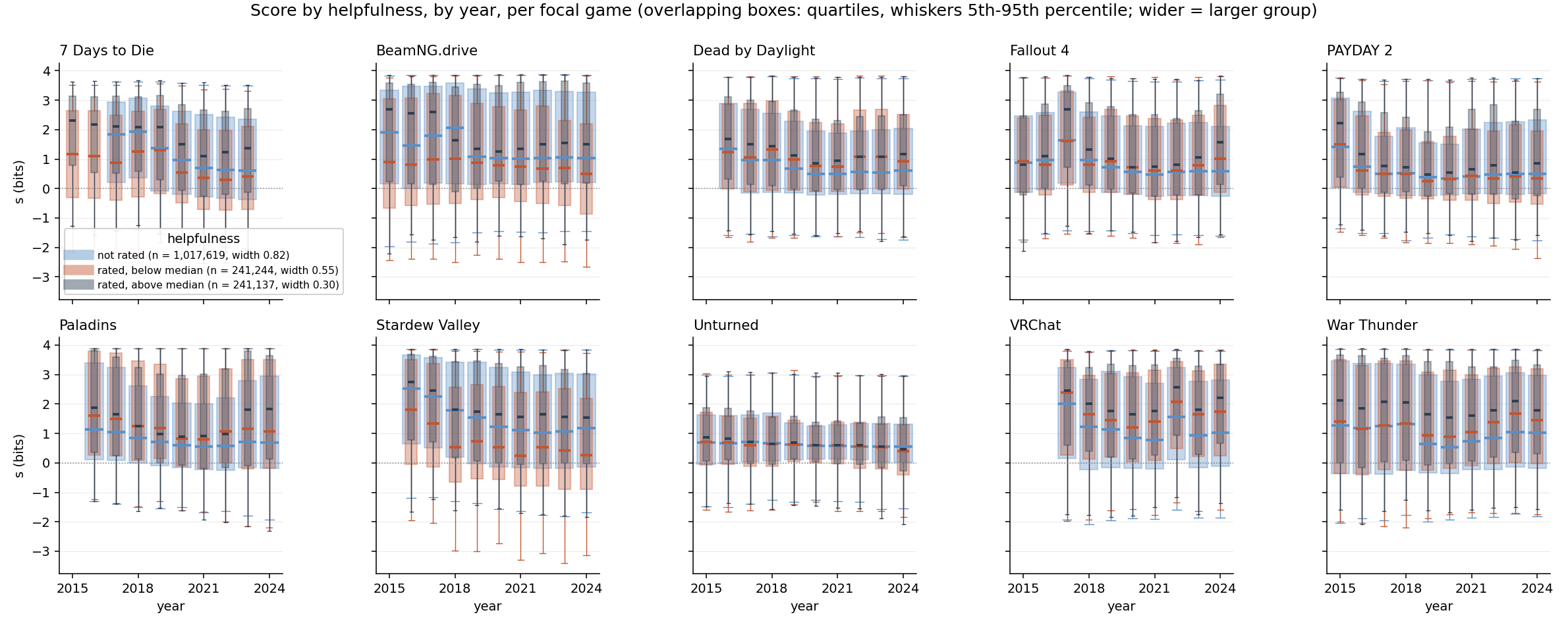}
\caption{Pointwise scores by helpfulness categories, focal game, and calendar year: unrated, rated below the median, and rated above the median. The displayed median contrasts summarized in Table~\ref{tab:audience-summary} compare the above-median and unrated categories. \rev{The median is taken over all rated reviews of the full analysis sample, to which the legend counts also refer;} quartiles and percentile whiskers describe distributions rather than confidence intervals.}
\label{fig:audience-helpfulness}
\end{figure}
\end{landscape}

\begin{landscape}
\begin{figure}[p]
\centering
\includegraphics[width=\linewidth]{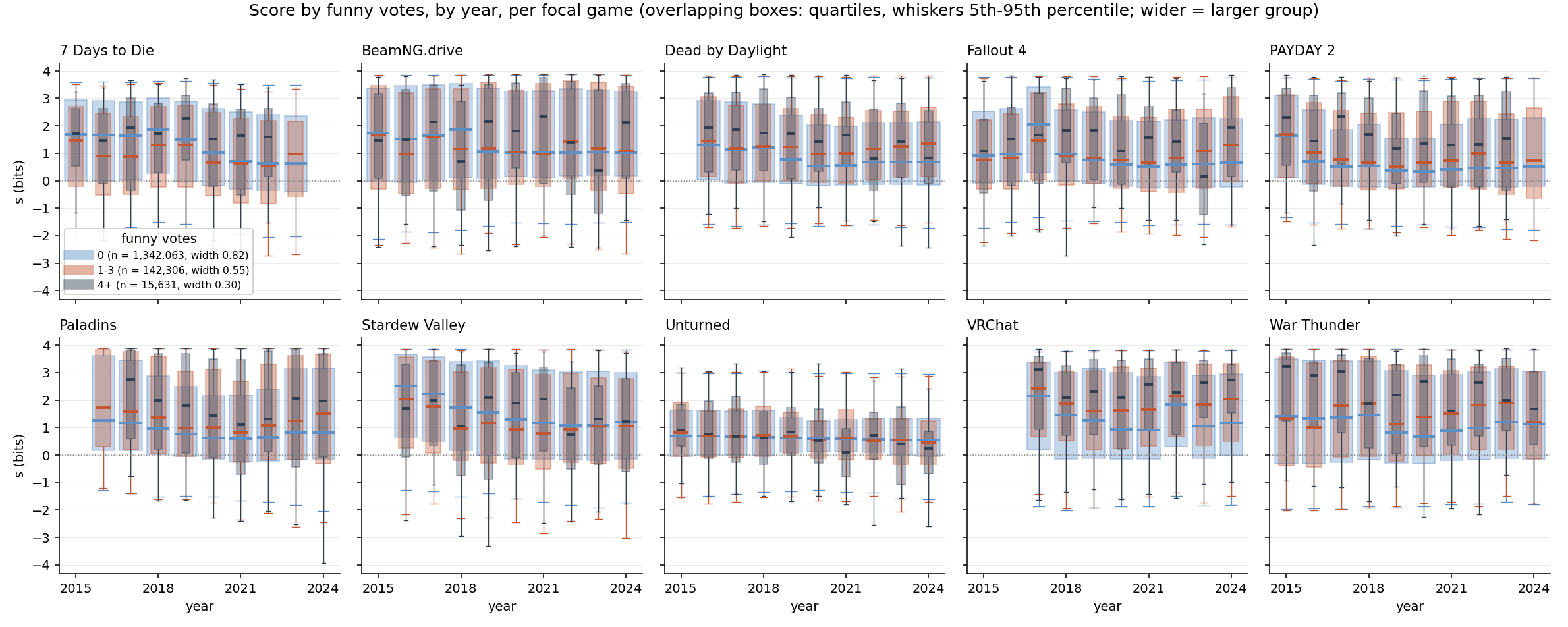}
\caption{Pointwise scores by funny-vote count, focal game, and calendar year: zero, one to three, and at least four votes. Table~\ref{tab:audience-summary} compares the last and first categories. Quartiles and fifth-to-ninety-fifth-percentile whiskers describe within-group variation. \rev{The legend counts refer to the full analysis sample; see the text.}}
\label{fig:audience-funny}
\end{figure}
\end{landscape}

\revs{In} Figures~\ref{fig:audience-verdict}--\ref{fig:audience-funny}\revs{, we plot the} score distributions within focal game and calendar year. The recommendation comparison separates positive and negative recommendations. The helpfulness display distinguishes reviews with no rating from rated reviews in the below-median and above-median categories. The funny-vote display distinguishes zero, one to three, and at least four votes. Boxes overlap to facilitate comparison: they show quartiles, with whiskers at the fifth and ninety-fifth percentiles. Box widths are a display convention and do not measure precision or sample size within a game-year cell. Table~\ref{tab:audience-summary} records the reported median contrasts for the two endpoint categories in each comparison. These are differences between medians, and averages of those differences, rather than differences between mean scores. They should therefore be distinguished from the subgroup mean-score contrasts studied in Section~\ref{sec:theory}.

\begin{table}[htbp]
\centering
\small
\caption{Descriptive contrasts in median review scores. The final column is the reported percentage of game-year comparisons in which the first category has the higher median.}
\label{tab:audience-summary}
\begin{tabularx}{\textwidth}{@{}Xrrr@{}}
\toprule
Contrast & \shortstack{Median-gap\\range (bits)} & \shortstack{Mean gap (bits)} & \shortstack{Positive gap\\(\% of game-years)} \\
\midrule
Negative minus positive recommendation & $-2.00$ to $1.58$ & 0.18 & 60 \\
Above-median helpfulness minus no rating & $0.03$ to $0.87$ & 0.48 & 96 \\
At least four funny votes minus zero & $-0.04$ to $1.26$ & 0.63 & 81 \\
\bottomrule
\end{tabularx}
\par\medskip
\begin{minipage}{.97\textwidth}\footnotesize
\rev{For each game, the gap is averaged over the years in which both categories have at least 30 reviews; the reported mean gap is the unweighted mean of the ten game-level values. The percentages pool game-years: 56 of 94, 88 of 92, and 74 of 91. Helpfulness uses Steam's weighted vote score; a review is rated when the score is positive. The median (0.511) is taken over the 482,381 rated reviews of the full sample, and ties are assigned to the below-median category.}
\end{minipage}
\end{table}

\revs{We see that recommendation} polarity has a heterogeneous relationship with specificity. The reported median gap for negative relative to positive recommendations ranges from $-2.00$ bits for Stardew Valley to $1.58$ bits for War Thunder. The reported mean gap is only 0.18 bits, and the negative-recommendation median is higher in 60\% of the reported game-year comparisons. The plots likewise show that criticism can be either more or less game-specific than endorsement, depending on the game. Product specificity consequently captures a dimension of review content that is not reducible to recommendation polarity.

\revs{We observe that the} helpfulness comparison is more consistent in direction. The reported above-median-versus-unrated gap ranges from 0.03 bits for Unturned to 0.87 bits for War Thunder, with a reported mean of 0.48 bits; its sign is positive in 96\% of the reported game-year comparisons. The third, below-median rated category remains visible in Figure~\ref{fig:audience-helpfulness}, although \rev{Table~\ref{tab:audience-summary} compares} only above-median and unrated reviews. The funny-vote comparison also tends to favor reviews receiving more audience responses: the reported gap for at least four versus zero votes ranges from $-0.04$ bits for Unturned to 1.26 bits for War Thunder, with a reported mean of 0.63 bits and a positive sign in 81\% of game-year comparisons. The intermediate one-to-three-vote category is retained in Figure~\ref{fig:audience-funny}. These patterns are compatible with both informative advice and game-specific humor contributing to distinctiveness.

These comparisons are descriptive. Review length, the game and calendar period, and opportunities to be seen and receive votes can affect both audience responses and measured specificity. Stratification by game and year does not adjust for differences in length or exposure within the displayed groups. Moreover, the comparisons reuse the same review corpus and are not independent replications. No adjusted reaction model or uncertainty intervals for the median contrasts have been estimated; the mean-score guarantees in Section~\ref{sec:theory} do not automatically provide inference for these medians. \rev{The figure legends give counts for the full analysis sample of 1.5 million reviews, whereas the ten focal panels represent the focal sample of one million. In the focal sample there are 858,894 positive and 141,106 negative recommendations; 693,801 unrated, 150,762 below-median, and 155,437 above-median reviews; and 903,771, 89,000, and 7,229 reviews with zero, one to three, and at least four funny votes.}

\clearpage
\hypersetup{hypertexnames=false}
\pagenumbering{arabic}
\setcounter{table}{0}\renewcommand{\thetable}{S.\arabic{table}}
\renewcommand{\theHtable}{S.\arabic{table}}
\setcounter{figure}{0}\renewcommand{\thefigure}{S.\arabic{figure}}
\renewcommand{\theHfigure}{S.\arabic{figure}}
\setcounter{theorem}{0}
\setcounter{proposition}{0}
\setcounter{corollary}{0}
\setcounter{assumption}{0}
\renewcommand{\thetheorem}{S.\arabic{theorem}}
\renewcommand{\theproposition}{S.\arabic{proposition}}
\renewcommand{\thecorollary}{S.\arabic{corollary}}
\renewcommand{\theassumption}{S.\arabic{assumption}}
\begin{center}
{\Large\bfseries Supplementary Materials\par}
\medskip
\end{center}

\section{Proofs and additional inferential results}\label{sec:supplement}
\setcounter{equation}{0}
\renewcommand{\theequation}{S.\arabic{equation}}
\setcounter{lemma}{0}\renewcommand{\thelemma}{S.\arabic{lemma}}

\subsection{Population geometry and local estimation}

All derivatives in this subsection use natural-log loss. Write $\pi_\theta(x)$ for the full softmax probability vector and $e_y$ for a class indicator vector. Let $M(x)$ be the $K\times p$ derivative matrix of the logits: row $y<K$ contains $\widetilde x^\top$ in block $y$ and zeros elsewhere, and row $K$ is zero. Put $\widetilde\Sigma=P\widetilde X\widetilde X^\top$ and $A=I_{K-1}\otimes\widetilde\Sigma$.

\begin{lemma}[Geometry of multinomial loss]\label{lem:geometry}
Under Assumption~\ref{ass:regular}, the population minimizer is unique, $Pu=0$, and $J\succ0$. If
\[
 b_*=\max_{y<K}\|\theta_y^*\|\sqrt{B^2+1},\qquad c=e^{-2b_*}/K,
\]
then $c^2A\preceq J\preceq A$. For $H_\theta(z)=\nabla^2\widetilde\ell_\theta(z)$ and $t=\|M(x)(\theta-\theta^*)\|_\infty$,
\begin{equation}\label{eq:hessian-comparison}
 e^{-4t}H_{\theta^*}(z)\preceq H_\theta(z)\preceq e^{4t}H_{\theta^*}(z).
\end{equation}
Define $\rho^2=\mathop{\rm ess\,sup}_x\max_y m_y(x)^\top J^{-1}m_y(x)$, where $m_y(x)^\top$ is row $y$ of $M(x)$. Then $\rho<\infty$ and
\begin{equation}\label{eq:loss-lipschitz}
 |\widetilde\ell_\theta(z)-\widetilde\ell_{\theta'}(z)|
 \le2\rho\|J^{1/2}(\theta-\theta')\|.
\end{equation}
The oracle loss and its first three parameter derivatives are bounded in a fixed neighborhood of $\theta^*$.
\end{lemma}

\begin{proof}
Differentiating the log-sum-exp function gives
\[
 \nabla\widetilde\ell_\theta=M^\top(\pi_\theta-e_y),\qquad
 H_\theta=M^\top\{\operatorname{diag}(\pi_\theta)-\pi_\theta\pi_\theta^\top\}M.
\]
For any $v\in\mathbb R^p$ let $w=Mv$, so $w_K=0$. The quadratic form of the Hessian is
\[
 v^\top H_\theta v=\frac12\sum_{r,h}\pi_r\pi_h(w_r-w_h)^2
 \le\sum_{r<K}w_r^2.
\]
At $\theta^*$, every probability is at least $c$. Retaining the pairs involving class $K$ gives $v^\top H_{\theta^*}v\ge c^2\sum_{r<K}w_r^2$. Taking expectations proves the curvature bounds. At every finite $\theta$, all probabilities are positive, and positive definiteness of $\widetilde\Sigma$ makes the expected quadratic form strictly positive for $v\ne0$. The risk is therefore strictly convex. Its attained finite minimum is unique and satisfies the first-order condition.

For $\delta=M(x)(\theta-\theta^*)$, the probability ratio is
\[
 \frac{\pi_{\theta,r}}{\pi_{\theta^*,r}}
 =\frac{e^{\delta_r}}{\sum_h\pi_{\theta^*,h}e^{\delta_h}}\in[e^{-2t},e^{2t}].
\]
Apply this to both factors in the pairwise Hessian representation to obtain~\eqref{eq:hessian-comparison}. Furthermore,
\[
 \rho^2\le c^{-2}\mathop{\rm ess\,sup}_x\widetilde x^\top\widetilde\Sigma^{-1}\widetilde x
 \le\frac{B^2+1}{c^2\lambda_{\min}(\widetilde\Sigma)}<\infty.
\]
Log-sum-exp is one-Lipschitz in the maximum norm, so its difference, together with the difference in the observed logit, proves~\eqref{eq:loss-lipschitz}. Bounded $X$ and a finite parameter imply bounded logits locally, bounded loss, and bounded derivatives. The comparison is the generalized self-concordant control useful for logistic loss; see also \citet{supp-bach2010}.
\end{proof}

\begin{lemma}[Existence, rate, and score expansion]\label{lem:rate}
Let $\widehat\theta_m$ minimize mean natural-log loss in either design, with balanced counts in the stratified case. Let $\overline p_D=\operatorname{tr}(J^{-1}\mathcal K_D)$. For $0<\delta<1/2$, set
\[
 m_0(\delta)=\max\left\{
 \frac{2(K-1)\rho^2}{1-\ln2}\ln\frac p\delta,
 \frac{1024\rho^2\overline p_D}{\delta(\ln2)^2}\right\}.
\]
If $m\ge m_0(\delta)$, a unique finite empirical minimizer exists with probability at least $1-2\delta$, and on that event
\[
 \|J^{1/2}(\widehat\theta_m-\theta^*)\|
 \le8\sqrt{\overline p_D/(\delta m)},\qquad
 0\le\widetilde R(\widehat\theta_m)-\widetilde R(\theta^*)
 \le64\overline p_D/(\delta m).
\]
Define any fixed finite fallback estimator when an empirical minimizer does not exist. Then, with fixed dimension,
\begin{equation}\label{eq:parameter-if}
 \widehat\theta_m-\theta^*=-J^{-1}\frac1m\sum_{i=1}^m u(Z_i)+o_p(m^{-1/2}),
 \qquad
 \sqrt m(\widehat\theta_m-\theta^*)\rightsquigarrow
 N(0,J^{-1}\mathcal K_DJ^{-1}).
\end{equation}
The same expansion holds for a consistent local ridge minimizer with $\lambda_m=o(m^{-1/2})$ and fixed positive semidefinite penalty matrix.
\end{lemma}

\begin{proof}
Write $\widehat L_m$ for mean natural-log loss and
$G_m=J^{-1/2}\nabla\widehat L_m(\theta^*)$. In both designs $EG_m=0$ and $E\|G_m\|^2=\overline p_D/m$. Under stratification the observations' score means need not vanish individually, but their balanced sum is zero; the covariance uses centered scores within class. Markov's inequality bounds $\|G_m\|^2$ by $\overline p_D/(\delta m)$ with probability at least $1-\delta$.

The independent positive semidefinite matrices
$W_i=J^{-1/2}H_{\theta^*}(Z_i)J^{-1/2}$ satisfy $\sum_iEW_i=mI_p$ and $\|W_i\|_{\rm op}\le(K-1)\rho^2$. Independence, not identical distribution, suffices for the matrix Chernoff inequality \citep{supp-tropp2012}. It yields
\[
 P\left\{\lambda_{\min}\left(m^{-1}\sum_i W_i\right)\le\frac12\right\}
 \le p\exp\left\{-\frac{m(1-\ln2)}{2(K-1)\rho^2}\right\}\le\delta.
\]
On the intersection of these events, consider the ellipsoid $\|J^{1/2}(\theta-\theta^*)\|\le r=(\ln2)/(4\rho)$. Lemma~\ref{lem:geometry} bounds its empirical normalized Hessian below by $I_p/4$. If $\|J^{1/2}(\theta-\theta^*)\|=s\le r$, the integral Taylor formula gives
\[
 \widehat L_m(\theta)-\widehat L_m(\theta^*)\ge-s\|G_m\|+s^2/8.
\]
The stated sample-size requirement permits $8\|G_m\|<s\le r$ on an event of probability at least $1-2\delta$. The boundary objective is then larger than at the center. A minimum over the compact ellipsoid is interior and, by convexity, global. Local strict convexity and the boundary inequality exclude any other global minimum. Letting $s\downarrow8\|G_m\|$ proves the parameter bound. Integrating the population Hessian, which is at most $2J$ on the same ellipsoid, proves the excess-risk bound. Fixed dimension makes $m_0(\delta)$ finite for every fixed $\delta$, establishing the $O_p(m^{-1/2})$ rate and making the fallback event asymptotically negligible.

For the first-order expansion use the \emph{integrated} Hessian
\[
 \overline H_m=\int_0^1\nabla^2\widehat L_m\{\theta^*+t(\widehat\theta_m-\theta^*)\}\,dt.
\]
The estimating equation is exactly $0=m^{-1}\sum_i u(Z_i)+\overline H_m(\widehat\theta_m-\theta^*)$. Bounded derivatives, the parameter rate, and the law of large numbers imply $\overline H_m\to_p J$. Hence~\eqref{eq:parameter-if} follows. There need not exist a single intermediate parameter that works for every entry of a vector mean-value expansion; using the integral avoids that issue. The ordinary or stratified central limit theorem gives the stated covariance.

For ridge, the estimating equation adds $\lambda_mD\widehat\theta_m$. The local localization argument uses $G_m+\lambda_mJ^{-1/2}D\theta^*$; this is still $O_p(m^{-1/2})$. The added term in the first-order equation is $o_p(m^{-1/2})$, so the expansion is unchanged. If intercepts are unpenalized, absent classes can still prevent a finite minimum in small samples; slope ridge alone is not an unconditional existence guarantee. The preceding high-probability local argument suffices here.
\end{proof}

The finite-sample bound is conservative. Its leverage and curvature constants may be large, and it is not a practical assurance of normal approximation for thousands of coefficients. The claim is fixed-dimensional asymptotic regularity. Growing-dimensional rates require additional uniform conditions and do not follow by simply inserting a changing $p$ into these statements. For the text probe $p=3465$ with ten labels and $p=5390$ with fifteen labels when $d=384$.

\subsection{Proof of Theorem~\ref{thm:information}}
\begin{proof}
Let $P_{n,k}$ be the empirical distribution in fold $k$ and $w_k=n_k/n$. Under exact proportional stratification $EP_{n,k}=P$, just as under independent mixture sampling. Put $D_k=\ell_{\widehat\theta^{(-k)}}-\ell_{\theta^*}$. Adding and subtracting its population mean gives the exact decomposition
\begin{equation}\label{eq:risk-decomposition}
 \widehat R-R(\theta^*)=(P_n-P)\ell_{\theta^*}
 +\sum_k w_k(P_{n,k}-P)D_k+\sum_k w_kPD_k.
\end{equation}
On events where all fitted parameters are in a fixed neighborhood, the first-order condition and bounded Hessian imply $|PD_k|\le C\|\widehat\theta^{(-k)}-\theta^*\|^2$. Thus the last term is $o_p(n^{-1/2})$.

Condition on all observations outside fold $k$. The fitted parameter is fixed and the held-out observations remain independent with their designated distributions. In either design
\[
 \operatorname{Var}\{(P_{n,k}-P)D_k\mid\mathcal D_{-k}\}
 \le n_k^{-1}PD_k^2.
\]
Lemma~\ref{lem:geometry} implies $PD_k^2=o_p(1)$. Conditional Chebyshev's inequality proves $(P_{n,k}-P)D_k=o_p(n^{-1/2})$: formally its conditional tail probability is bounded by $\min\{1,C PD_k^2/\varepsilon^2\}$, whose expectation tends to zero. A finite sum over folds is negligible. This argument never conditions simultaneously on all fitted models, which would destroy the required held-out independence.

Negating~\eqref{eq:risk-decomposition} proves the linearization. Under stratification its leading sum can be written
\[
 \frac1K\sum_y\frac1{n_y}\sum_{i:Y_i=y}
 \{s_{\theta^*}(Z_i)-E(s_{\theta^*}\mid Y=y)\},
\]
because the class-conditional means average to $I_{\mathcal V}$. The central limit theorem therefore gives $\mathbb V_D(\psi)$. The maximum parameter error tends to zero; local boundedness gives $n^{-1}\sum_i(s_i-s_{\theta^*}(Z_i))^2=o_p(1)$. The empirical overall or within-class covariance consequently converges to the oracle covariance. Slutsky's theorem proves the interval statement.
\end{proof}

\subsection{Proof of Proposition~\ref{prop:bias}}
\begin{proof}
Let $\Delta_m=\widehat\theta_m-\theta^*$. Taylor's integral formula and $P\nabla\widetilde\ell_{\theta^*}=0$ imply
\[
 \widetilde R(\widehat\theta_m)-\widetilde R(\theta^*)
 =\tfrac12\Delta_m^\top J\Delta_m+r_m.
\]
Continuity of the Hessian and its global bound by $A$ give
$|r_m|\le\omega(\|\Delta_m\|)\|\Delta_m\|^2$ for a bounded function $\omega$ tending to zero at zero. By Lemma~\ref{lem:rate}, $\sqrt m\Delta_m$ converges in distribution to $Z_0\sim N(0,J^{-1}\mathcal K_DJ^{-1})$. Uniform integrability of $m\|\Delta_m\|^2$ permits passage to expectations:
\[
 mE(\Delta_m^\top J\Delta_m)\longrightarrow
 E(Z_0^\top JZ_0)=\operatorname{tr}(J^{-1}\mathcal K_D).
\]
To handle the remainder, split on $m\|\Delta_m\|^2\le A_0$. On this event $m|r_m|\le A_0\omega(\|\Delta_m\|)$, whose expectation tends to zero; its complement is controlled uniformly by uniform integrability. Letting $A_0\to\infty$ proves $mE|r_m|\to0$. Divide by $\ln2$ to obtain~\eqref{eq:bias}.

Each held-out risk has conditional expectation $R(\widehat\theta^{(-k)})$ under the stated design. Taking expectations and summing the fold weights yields the cross-fitted bias formula. No independence across fold fits is required. The total-covariance identity for $u$ proves~\eqref{eq:strat-trace}. The information identity $\mathcal K_{\rm iid}=J$ under correct conditional specification follows by conditioning on $X$; it does not identify the within-class covariance with $J$.
\end{proof}

A distributional limit alone does not establish the expectation expansion: the explicit uniform-integrability assumption is needed. The same condition must be verified or assumed for any ridge or fallback estimator used in the correction. A correction that is consistently estimated and $O_p(n^{-1})$ preserves first-order inference; this does not furnish a higher-order coverage theorem.

\subsection{Proofs of Corollary~\ref{cor:joint} and Proposition~\ref{prop:conditional}}
\begin{proof}
For each probe apply the linearization in Theorem~\ref{thm:information}. A fixed collection has a jointly negligible remainder. Apply the multivariate central limit theorem, using within-class centering in the stratified design, and the multivariate delta method. Since $\psi_a-\psi_b=(\ell_b^*-\ell_a^*)-(R_b^*-R_a^*)$, paired loss differences estimate the contrast covariance. Differentiating $(I_{XU}-I_U)/(\log_2K-I_U)$ gives~\eqref{eq:conditional-if}.

For any conditional predictor $f$, the conditional cross-entropy identity is
\[
 P\{-\log_2 f(Y\mid V)\}=H(Y\mid V)+P\operatorname{KL}_2\{p_0(\cdot\mid V),f(\cdot\mid V)\}.
\]
Taking infima proves~\eqref{eq:projection-gap}. Applying it with $V=U$ and $V=(X,U)$ and subtracting proves~\eqref{eq:conditional-gap}. Nesting implies $R_{XU}^*\le R_U^*$. Equation~\eqref{eq:telescoping} follows by adding $H(Y)-R_U^*$ to $R_U^*-R_{XU}^*$; the empirical identity follows by the identical cancellation of held-out losses. No marginalization closure is needed for this algebraic identity.
\end{proof}

\subsection{Complete proof of Theorem~\ref{thm:functional}}\label{sec:proof-functional}

\begin{proof}
\emph{Step 1: expansion of the weighted scores.}
Write $a_i=a(Z_i)$, $s^*(z)=s_{\theta^*}(z)$, and $\Delta_k=\widehat\theta^{(-k)}-\theta^*$. Equal folds and Lemma~\ref{lem:rate} give $\max_k\|\Delta_k\|=O_p(n^{-1/2})$. Taylor expansion of each score yields
\[
 s_{\theta^*+\Delta_k}(z)=s^*(z)-\nabla\ell_{\theta^*}(z)^\top\Delta_k+r_k(z),
 \qquad |r_k(z)|\le C\|\Delta_k\|^2.
\]
The Hessian bound is uniform in $z$, so
\[
 \left\|\frac1L\sum_kP_{n,k}(a r_k)\right\|
 \le C\max_k\|\Delta_k\|^2P_n\|a\|=O_p(n^{-1}).
\]
For each fold, $P_{n,k}\{a(\nabla\ell_{\theta^*})^\top\}-G_a=O_p(n^{-1/2})$, by independence and finite second moments. Multiplication by $\Delta_k$ and a finite sum over folds contribute $O_p(n^{-1})$, without any independence assumption about these two factors. Hence, with $\widehat M=P_n(a_i s_i)$ and $M=P(a s^*)$,
\begin{equation}\label{eq:weighted-expansion}
 \widehat M-M=(P_n-P)(a s^*)-G_a\overline\Delta+o_p(n^{-1/2}),
 \qquad \overline\Delta=L^{-1}\sum_k\Delta_k.
\end{equation}

\emph{Step 2: account exactly for training-fold reuse.}
Every training set has $m=n(L-1)/L$ observations. Lemma~\ref{lem:rate} gives
\[
 \Delta_k=-J^{-1}\frac1m\sum_{i\notin\mathcal I_k}u(Z_i)+o_p(n^{-1/2}).
\]
Every observation appears in precisely $L-1$ training sets. Therefore
\begin{equation}\label{eq:fold-counting}
 \overline\Delta=-J^{-1}\frac1{Lm}\sum_k\sum_{i\notin\mathcal I_k}u(Z_i)+o_p(n^{-1/2})
 =-J^{-1}\frac1n\sum_i u(Z_i)+o_p(n^{-1/2}).
\end{equation}
The coefficient is exactly $(L-1)/(Lm)=1/n$. This counting argument is why the probe-estimation contribution does not vanish through cross-fitting. Under stratification each training score has zero mean after averaging equally over classes, even if $E(u\mid Y=y)\ne0$.

\emph{Step 3: expand the regression normal equations.}
Since $Q\beta_a=M$,
\[
 \widehat\beta_a-\beta_a
 =\widehat Q^{-1}\{\widehat M-M-(\widehat Q-Q)\beta_a\}.
\]
The law of large numbers gives $\widehat Q\to_p Q$; $P\|a\|^4<\infty$ gives the root-$n$ stochastic order of $\widehat Q-Q$. Insert~\eqref{eq:weighted-expansion}--\eqref{eq:fold-counting} and use $P\{a(s^*-a^\top\beta_a)\}=0$ and $Pu=0$ to obtain
\[
 \widehat\beta_a-\beta_a
 =Q^{-1}\frac1n\sum_i\left[a_i\{s^*(Z_i)-a_i^\top\beta_a\}+G_aJ^{-1}u(Z_i)\right]+o_p(n^{-1/2}).
\]
This proves~\eqref{eq:functional-if}. The sign of the second term is positive because both the loss-to-score derivative and the estimator's score expansion carry a minus sign. $G_a$ uses derivatives in bits while $J$ and $u$ use natural logarithms; the factor $1/\ln2$ is therefore already present in $G_a$.

\emph{Step 4: derive the sampling covariance.}
The vector inside the last empirical average has finite second moments: the oracle score and natural-log score are bounded, and $P\|a\|^4<\infty$. Under independent mixture sampling the multivariate central limit theorem yields $\operatorname{Var}(\varphi_a)$. Under stratification write $\mu_{a,y}=E(\varphi_a\mid Y=y)$. Since $K^{-1}\sum_y\mu_{a,y}=P\varphi_a=0$,
\[
 \frac1n\sum_i\varphi_a(Z_i)
 =\frac1K\sum_y\frac1{n_y}\sum_{i:Y_i=y}\{\varphi_a(Z_i)-\mu_{a,y}\}.
\]
The class-specific central limit theorems and independence across classes yield covariance $K^{-1}\sum_y\operatorname{Var}(\varphi_a\mid Y=y)$. A class-centered empirical covariance is therefore required.

\emph{Step 5: prove consistency of the plug-in covariance.}
Uniform convergence of the fold estimates to $\theta^*$ and bounded derivatives give
\[
 \max_i\|\widehat u_i-u(Z_i)\|=o_p(1),\qquad
 \widehat J\to_p J,\qquad \widehat G_a\to_p G_a.
\]
For the last assertion, the derivative replacement error is at most a constant times $\max_k\|\Delta_k\|P_n\|a\|$, and the oracle empirical average obeys the law of large numbers. Also $\widehat Q^{-1}\to_p Q^{-1}$ and $\widehat\beta_a\to_p\beta_a$. Bounding the regression residual replacement using $P_n\|a\|^4=O_p(1)$ gives
\begin{equation}\label{eq:if-l2}
 \frac1n\sum_i\|\widehat\varphi_{a,i}-\varphi_a(Z_i)\|^2=o_p(1).
\end{equation}
The same statement holds within each of the fixed number of classes. Cauchy--Schwarz,~\eqref{eq:if-l2}, and the law of large numbers for oracle second moments prove convergence of the centered empirical covariance matrices. This proves the variance-estimation statement, including the stratified version.

\emph{Step 6: subgroup specialization and overlapping groups.}
Take the scalar $a=\mathbf1_g$. Then $Q=p_g$, $\beta_a=I_g$, and $G_a=p_g\nabla R_g(\theta^*)^\top$. Substitution in~\eqref{eq:functional-if} gives~\eqref{eq:subgroup-if}. Since $n_g/n\to_p p_g>0$, the sample regression coefficient is exactly $n_g^{-1}\sum_{i\in g}s_i$ with probability tending to one. For multiple groups apply this scalar result jointly and subtract their influence functions. If groups overlap, regression on their indicator vector does \emph{not} generally return their separate means; the joint ratio construction is the appropriate one. Taking $g$ to be the entire population sets $\nabla R_g(\theta^*)=0$ and recovers Theorem~\ref{thm:information}.
\end{proof}

\paragraph{When the conventional regression covariance happens to suffice.}
Let $H_a=a(s^*-a^\top\beta_a)$, $B_a=G_aJ^{-1}$, and define
$\operatorname{Cov}_D$ analogously to~\eqref{eq:design-cov}. The true covariance is
\begin{equation}\label{eq:variance-difference}
 V_{a,D}=Q^{-1}\left[
 \mathbb V_D(H_a)+B_a\mathcal K_DB_a^\top
 +\operatorname{Cov}_D(H_a,u)B_a^\top
 +B_a\operatorname{Cov}_D(u,H_a)\right]Q^{-1}.
\end{equation}
A design-correct sandwich that ignores probe estimation consistently estimates the full covariance matrix if and only if the last three terms sum to the zero matrix. $G_a=0$ is sufficient but not necessary because the covariance terms can cancel. For one selected contrast only the corresponding quadratic form must vanish. The naive covariance can be too large or too small. Under stratification, using uncentered class contributions creates an additional design error even before probe uncertainty is considered.

\paragraph{Unequal folds.}
If $n_k/n\to\pi_k$, the weighted mean parameter error is
\[
 \sum_k(n_k/n)\Delta_k
 =-J^{-1}\frac1n\sum_i c_{k(i),n}u(Z_i)+o_p(n^{-1/2}),
 \qquad c_{h,n}=\sum_{k\ne h}\frac{n_k}{n-n_k}.
\]
Thus the probe term in the influence representation is multiplied by $c_{k(i),n}$. Equal folds give $c_{h,n}=1$. Under proportional stratification the covariance can be estimated by centering within class and evaluation fold, using the corresponding fold-specific influence formula. This extension still presupposes independent reviews and a common target risk; it does not by itself address whole-game distribution shifts.

\subsection{General loss-level conditions}\label{sec:general-loss}
The proof of Theorem~\ref{thm:information} also applies to a predictor family without a finite-dimensional parameterization. Let $f^*$ minimize $P\ell_f$. It suffices that, for every fixed fold,
\[
 \|\ell_{\widehat f^{(-k)}}-\ell_{f^*}\|_{L^2(P)}=o_p(1),\qquad
 P(\ell_{\widehat f^{(-k)}}-\ell_{f^*})=o_p(n^{-1/2}),
\]
and that the oracle loss satisfies the appropriate central limit theorem. A quadratic excess-risk bound in a specified predictor norm, together with $o_p(n^{-1/4})$ convergence in that norm, is one sufficient route. The conditional Chebyshev argument in~\eqref{eq:risk-decomposition} then establishes asymptotic linearity. No Donsker condition is used. This is the same general optimal-predictiveness mechanism emphasized by \citet{supp-williamson2023}; it does not automatically verify the required rates for a neural network or a kernel classifier. In particular, probabilities approaching zero can make log loss unstable even when another prediction-error metric is small.

For a fixed nonvanishing ridge penalty, the limiting parameter minimizes a penalized objective. Its unpenalized risk gradient is generally nonzero, so a held-out unpenalized risk acquires a first-order parameter-estimation term. One must either study the penalized value, derive this term for the changed target, or let the penalty vanish at an adequate rate. If the implementation minimizes a sum rather than a mean of losses, the effective mean-loss penalty changes with training size. The exact software objective and normalization must be recorded.

\subsection{Zero-information limits and capacity comparisons}\label{sec:capacity-null}

\begin{proposition}[Second-order null distribution]\label{prop:null}
Under Assumption~\ref{ass:regular}, equal folds, the first-order parameter expansion of Lemma~\ref{lem:rate}, and the null $I_{\mathcal V}=0$, let $\lambda_1,\ldots,\lambda_p$ be the eigenvalues of $J^{-1/2}\mathcal K_DJ^{-1/2}$. Then
\begin{equation}\label{eq:null-law}
 n\widehat I_{\mathcal V}\rightsquigarrow
 \frac1{2\ln2}\sum_{r=1}^p\lambda_r
 \left\{A_r-\frac{2L-1}{(L-1)^2}B_r\right\},
\end{equation}
where $A_r\sim\chi^2_1$ and $B_r\sim\chi^2_{L-1}$ are mutually independent. Zero eigenvalues contribute zero. The law is generally a \emph{signed} weighted sum of chi-square variables, not a nonnegative chi-square law.
\end{proposition}

\begin{proof}
The constant predictor $f_0=1/K$ attains information zero. Strict convexity and $I_{\mathcal V}=0$ imply $\theta^*=0$, so $\ell_{\theta^*}(z)=\log_2K$ for every observation and the first-order information influence function is identically zero. Define independent fold score sums
\[
 S_k=n^{-1/2}\sum_{i\in\mathcal I_k}u(Z_i),\qquad S=\sum_k S_k.
\]
Under either design, jointly $S_k\rightsquigarrow N(0,\mathcal K_D/L)$, independently over $k$. Exact stratification makes each fold score mean zero. The parameter expansion is
\[
 \Delta_k=-\frac{L}{L-1}\frac1{\sqrt n}J^{-1}(S-S_k)+o_p(n^{-1/2}).
\]
Expand each evaluation loss to second order about zero. The third-order remainder, after multiplying the mean loss by $n$, is $O_p(n\max_k\|\Delta_k\|^3)=o_p(1)$. Replacing fold Hessian means by $J$ costs $o_p(1)$ at this scale. Hence
\begin{align*}
 n\ln2\,\widehat I_{\mathcal V}
 ={}&\frac{L}{L-1}\sum_k S_k^\top J^{-1}(S-S_k)\\
 &-\frac{L}{2(L-1)^2}\sum_k(S-S_k)^\top J^{-1}(S-S_k)+o_p(1).
\end{align*}
Using $\sum_kS_k=S$ and setting
$B_0=\sum_k(S_k-S/L)^\top J^{-1}(S_k-S/L)$ reduces this expression to
\[
 \tfrac12 S^\top J^{-1}S-\frac{L(2L-1)}{2(L-1)^2}B_0+o_p(1).
\]
For independent Gaussian fold limits, the mean component and the $L-1$ orthogonal contrast components are independent. Diagonalizing $J^{-1/2}\mathcal K_DJ^{-1/2}$ shows
$S^\top J^{-1}S\overset d=\sum_r\lambda_rA_r$ and
$LB_0\overset d=\sum_r\lambda_rB_r$, proving~\eqref{eq:null-law}. The expectation of the limiting quadratic form is $-L\overline p_D/\{2(L-1)\ln2\}$, consistent with the bias constant, although convergence of expectations separately requires uniform integrability.
\end{proof}

At this null, consistent estimates of $J$ and $\mathcal K_D$ can be computed from derivatives at the uniform predictor, with the proper design centering. Plug-in eigenvalues and simulated independent chi-square variables give asymptotic critical values when the limiting law is nondegenerate and continuous at the requested quantile. This tests zero information usable by the specified logistic family, which does not imply independence of $X$ and $Y$. The proposition does not describe every possible null of equality between arbitrary nested families.

For a capacity test between two families, let $\Delta=I_2-I_1$. The paired influence function vanishes whenever the optimal predictions agree. A simple way to obtain a nondegenerate first-order test, at the cost of efficiency, is to split the observations into two independent halves, preserving class proportions. Estimate $I_2$ by cross-fitting entirely within the first half and $I_1$ entirely within the second. If each value satisfies Theorem~\ref{thm:information} (or the loss-level conditions above) with variance $v_2$ or $v_1$, then
\[
 \sqrt n(\widehat I_{2,A}-\widehat I_{1,B}-\Delta)
 \rightsquigarrow N\{0,2(v_2+v_1)\}.
\]
This follows by the independent joint central limit theorem; it remains nondegenerate at equality when $v_2+v_1>0$. Estimate its variance by $\widehat v_2/n_A+\widehat v_1/n_B$. Data-dependent tuning must stay inside its own half. This separation of evaluation samples is the null-degeneracy remedy used in the optimal-predictiveness literature \citep{supp-williamson2023}. If both oracle losses are constant, this remedy is also degenerate and a separate second-order analysis is needed. Finite-sample bias differences and the difficulty of estimating a richer optimum remain relevant.

\subsection{Standardized curves and other generated summaries}\label{sec:standardization}
The regression theorem applies with fixed covariate definitions. Suppose a reported standardized mean is $\tau=d^\top\beta_a$, where $d=Pr(Z)$ for a prespecified vector $r$ with finite second moments, and $\widehat\tau=(P_nr)^\top\widehat\beta_a$. Joint expansion gives
\begin{equation}\label{eq:standardized-if}
 \widehat\tau-\tau=\frac1n\sum_i\left[
 d^\top\varphi_a(Z_i)+\{r(Z_i)-d\}^\top\beta_a\right]+o_p(n^{-1/2}).
\end{equation}
Indeed, expand the product and note that the product of its two root-$n$ errors is $O_p(n^{-1})$. Estimate the design covariance of the bracketed expression. For a conditional standardization $d=E(r\mid g)$, replace $r-d$ by $\mathbf1_g(r-d)/p_g$. Differences of standardized curves use differences of these influence functions. If the same sample estimates centering constants for year and log length, one can first fit the uncentered polynomial design and then apply the joint delta method to the centering transformation and the estimated moments. Fixed cutpoints avoid the additional boundary terms created by estimated quantile bins.

For conditional scores $s^{\rm cond}=\ell_{\theta_U}-\ell_{\theta_{XU}}$, apply Theorem~\ref{thm:functional} jointly to the full and metadata scores and subtract. Their probe-estimation terms both enter; using only the variance of the conditional scores again omits these terms in subgroup or regression analyses.

If a balanced probe is instead evaluated on an independent sample from a different corpus distribution $P_e$, the training target $\theta_t^*$ minimizes $P_t\ell_\theta$, not $P_e\ell_\theta$. Even an overall evaluation mean can then have a nonzero sensitivity $G_e=P_e\{a(\nabla\ell_{\theta_t^*})^\top\}$. For training size $m$ and evaluation size $N$, the regression linearization is
\[
 \widehat\beta-\beta
 =Q_e^{-1}\frac1N\sum_{i=1}^N a_i(s_i^*-a_i^\top\beta)
 +Q_e^{-1}G_eJ_t^{-1}\frac1m\sum_{j=1}^m u_t(Z_j)+o_p(N^{-1/2}+m^{-1/2}).
\]
The two terms are independent only when the samples are independent. If the scored corpus contains training reviews, out-of-fold predictions and overlap covariance must be tracked. One should not apply the equal-sample theorem silently to all-corpus summaries of a probe trained on a smaller balanced sample.

\subsection{Independent clusters and unseen-game evaluation}
\label{sec:cluster-proof}
For completeness we state a separate cluster result. It does not replace the growing-independent-unit requirement by a growing number of dependent reviews.

\begin{theorem}[Stratified cluster version]\label{thm:clusters}
For each class $c\in\{1,\ldots,K\}$ observe $M_c$ independent identically distributed clusters $C_{ca}$; clusters are independent across classes. Put $M=\sum_cM_c$ and assume $M_c/M\to\alpha_c>0$. A cluster contains any number of possibly dependent reviews. Let
\[
 L_\theta(C)=\sum_{i\in C}\omega_i(C)\ell_\theta(Z_i),\qquad
 \omega_i(C)\ge0,\quad\sum_{i\in C}\omega_i(C)=1,
\]
with a prespecified measurable weighting rule, and define
$R_C(\theta)=K^{-1}\sum_cE_cL_\theta(C)$ and $I_C=\log_2K-\inf_\theta R_C(\theta)$.
Assume a finite unique optimum $\theta_C^*$, bounded review features, positive definite Hessian $J_C$ of the natural-log cluster risk, and a finite number of cluster folds preserving the same fraction of clusters in every class. Fit using equally weighted class-specific means of training cluster losses. If the fold parameters obey
$\max_k\|\widehat\theta_C^{(-k)}-\theta_C^*\|=o_p(M^{-1/4})$, then the cross-fitted equally weighted class-risk estimator satisfies
\begin{equation}\label{eq:cluster-if}
 \widehat I_C-I_C=-\frac1K\sum_c\frac1{M_c}\sum_a
 \{L_{\theta_C^*}(C_{ca})-E_cL_{\theta_C^*}\}+o_p(M^{-1/2}).
\end{equation}
Its asymptotic variance at rate $\sqrt M$ is
\[
 v_C=\frac1{K^2}\sum_c\frac1{\alpha_c}\operatorname{Var}_c\{L_{\theta_C^*}(C)\}.
\]
A consistent first-order variance estimator is
\[
 K^{-2}\sum_c\widehat{\operatorname{Var}}_c(L_{\widehat\theta^{(-k)}})/M_c.
\]
\end{theorem}

\begin{proof}
Treat each cluster as one observation. Normalized nonnegative review weights preserve the loss Lipschitz bound, bounded derivatives, and a quadratic excess-risk bound. Expand the cross-fitted risk exactly as in~\eqref{eq:risk-decomposition}, now using the class-weighted cluster empirical measures. Conditional on training clusters, the evaluation clusters are independent. Since $M_c\asymp M$, the conditional variance of a loss-increment average is at most $C M^{-1}\max_c E_c(D_k^2)=o_p(M^{-1})$. The quadratic risk term is $o_p(M^{-1/2})$. Independent class-specific cluster central limit theorems prove~\eqref{eq:cluster-if} and its variance. Uniform local loss convergence and the within-class cluster laws of large numbers prove variance consistency. No step requires reviews within a cluster to be independent.
\end{proof}

An analogous generated-score correction follows under root-$M$ asymptotic linearity of the weighted cluster empirical minimizer. Specifically, set
\[
 H(C)=\sum_{i\in C}\omega_i a_i(s_i^*-a_i^\top\beta),\qquad
 U(C)=\sum_{i\in C}\omega_i u_i,
\]
and define $Q,G_a,J$ under the class-weighted cluster distribution. The estimator's leading term is
\[
 \frac1K\sum_c\frac1{M_c}\sum_a
 \left[Q^{-1}\{H(C_{ca})+G_aJ^{-1}U(C_{ca})\}
 -E_cQ^{-1}\{H(C)+G_aJ^{-1}U(C)\}\right].
\]
To verify this expression, replace every review empirical moment in Steps 1--3 of the proof of Theorem~\ref{thm:functional} by its class-weighted cluster mean. Equal proportional cluster folds imply that each cluster's weighted training contribution appears exactly $L-1$ times, reproducing~\eqref{eq:fold-counting}. The same product expansion gives the displayed centered cluster term. Its variance is the sum of within-class cluster covariances weighted by $1/(K^2M_c)$. This requires finite fourth moments of the cluster-weighted covariates and the same local differentiability conditions. A sandwich applied only to regression residuals omits $G_aJ^{-1}U(C)$.

Uniform weights within each game define equal-game performance. The primary review-weighted pool sample can instead give different games unequal total weight; that is a different target, requiring the corresponding weighted cluster formulation and control of those weights. Furthermore, allocating folds after examining all game-year sample counts can make the simple independent-fold argument inapplicable without conditioning or additional assumptions. Theorem~\ref{thm:clusters} presumes fold allocation independent of cluster contents, apart from the declared class stratification. For the fixed 90-game corpus it is best read as an explicit set of conditions for a superpopulation extension, not as a proof of calibration for its particular optimized fold assignment.

\subsection{Unknown priors and finite-corpus inference}
For independent observations with unknown class probabilities $\pi_y>0$, use the empirical entropy $\widehat H(Y)$ and define $\widehat I=\widehat H(Y)-\widehat R$. A multinomial delta-method expansion gives
\[
 \widehat H-H=\frac1n\sum_i\{-\log_2\pi_{Y_i}-H\}+o_p(n^{-1/2}).
\]
Combining this with the risk expansion yields influence function
$-\log_2\pi_Y-\ell_{\theta^*}(Z)-I$. Entropy uncertainty therefore enters both the information and any estimated-entropy normalization. In the balanced design $H(Y)=\log_2K$ is fixed and this term is absent. When the known prior is nonuniform, the estimator using a fixed $H(Y)$ and the estimator averaging pointwise log ratios have different first-order fluctuations; the main text avoids conflating them by using the uniform design.

All independent-review statements are superpopulation statements. Sampling distinct indices without replacement from an independently generated eligible corpus can be analyzed unconditionally in this framework. Conditional inference for that exact finite corpus instead requires finite-population variance calculations and dependence across the disjoint training and test subsets. In particular, a large sampling fraction is not a reason to insert a finite-population correction into the displayed cross-fitting formulas without a separate derivation. Nor do these results establish causal effects of calendar time, review length, or game updates.

\clearpage

\section{Focal-only sensitivity analysis}\label{sec:focal-robustness}\label{sec:robustness}

\subsection{Scope and comparability}\label{sec:focal-robustness-design}

The ten-game analysis provides a sensitivity check on the qualitative patterns in the expanded, fifteen-class study. It uses \rev{1,000,000} English-language reviews, with \rev{100,000} reviews sampled uniformly from each focal game, and five-fold cross-fitted multinomial logistic regression on the same 384-dimensional text representation. Its source corpus contains 4,623,482 reviews across all languages during 2013--2024. The evaluation therefore differs from the main analysis in its calendar window, \rev{eligibility rule}, class set, and reference prior\rev{; the number of reviews per focal game is the same}. \rev{Eligible reviews carry the English-language tag, contain at least one word, and do not match a name of the ten focal games; this removes 170,483 of 2,122,229 English-language reviews (8.0\%) and leaves 1,943,921. The name patterns cover the ten focal games only, not all 100 study games.} The comparison is consequently an analysis of sensitivity across study specifications, rather than a controlled experiment isolating the addition of the genre pools.

The focal-only score is $s_i^{(10)}=\log_2\{10\widehat p^{(-k(i))}(Y_i\mid X_i)\}$, with global reference uncertainty $\log_2 10=3.322$ bits. As in the main study, equal overall allocations across games do not imply equal allocations within calendar years or length groups. Subgroup averages retain this global reference distribution and should not be interpreted as mutual information calculated under a newly balanced subgroup distribution. There is no game-held-out pool component in this analysis, so it cannot reproduce the transfer-performance results for the 90 background games or the focal-to-pool proximity analysis.

\subsection{Review-level scores and recognition of focal games}\label{sec:focal-robustness-recognition}

\begin{figure}[htbp]
\centering
\includegraphics[width=.78\textwidth]{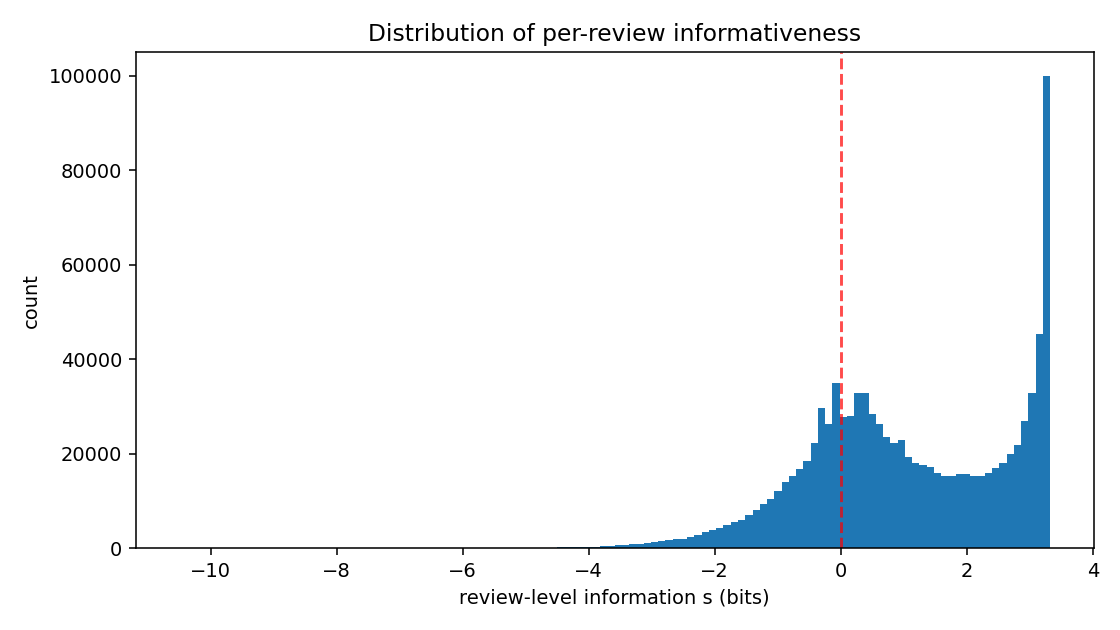}
\caption{Distribution of the ten-class pointwise information scores. The focal-only reference probability is $1/10$ and the mean score is \rev{1.050} bits.}
\label{fig:focal-only-score}
\end{figure}

Figure~\ref{fig:focal-only-score} shows the distribution of the focal-only pointwise scores. The coexistence of positive scores and a substantial negative tail reproduces the main study's conclusion that average information conceals appreciable review-level heterogeneity. The mean is \rev{1.050} bits, compared with 1.121 bits for focal reviews under the main study's fifteen-class reference. These quantities use different priors and fitted classifiers and are not directly interchangeable. The within-focal renormalization of the main classifier provides an additional descriptive comparison: its ten-way information summary is 1.026 bits, with accuracy 0.450, compared with \rev{1.050} bits and \rev{0.457} in the independently fitted focal-only analysis. Renormalizing an existing fifteen-class predictor is itself different from refitting a ten-class predictor.

\begin{figure}[htbp]
\centering
\includegraphics[width=.90\textwidth]{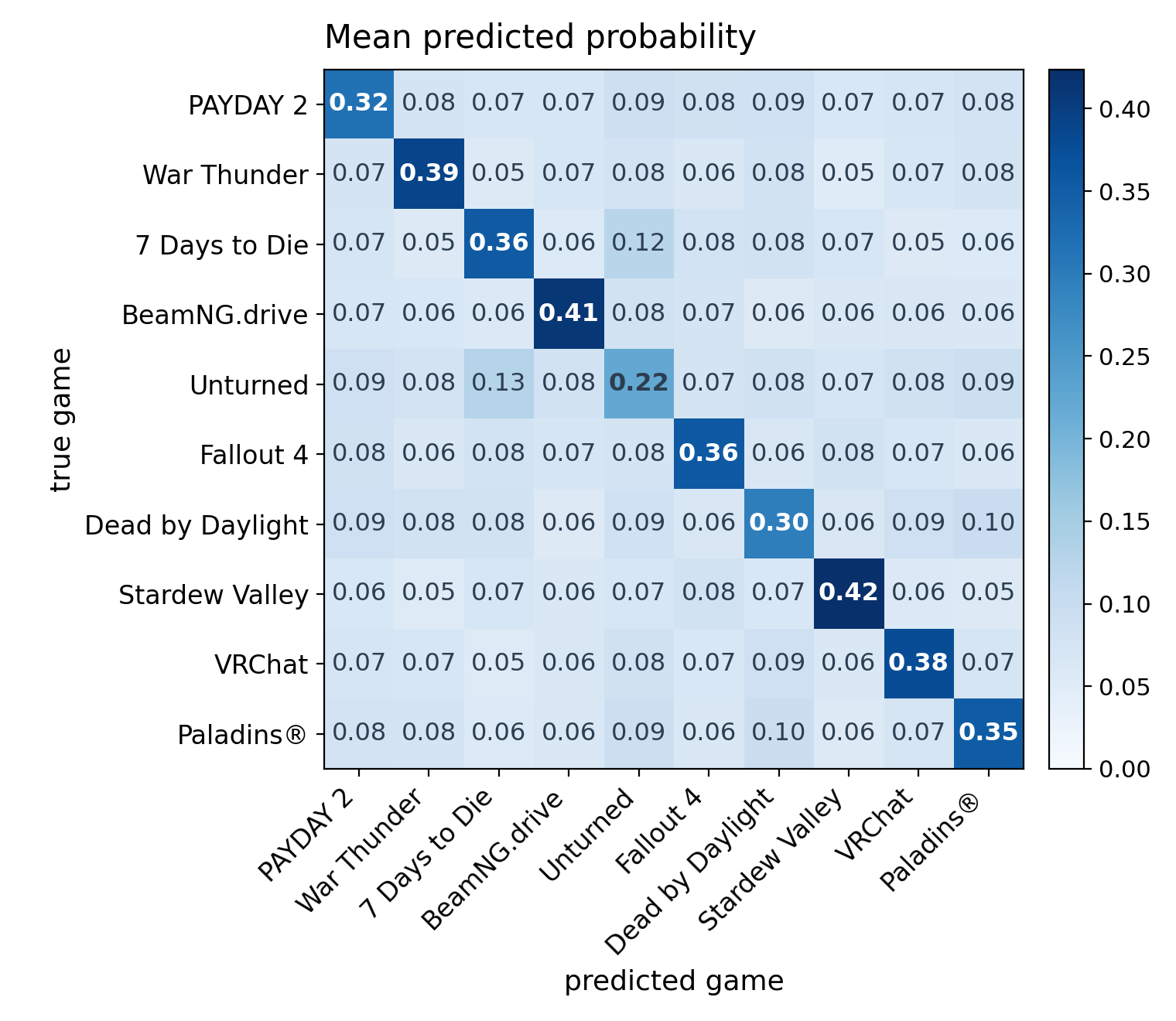}
\caption{Mean focal-only held-out predicted probabilities. Rows are true games and columns are candidate labels.}\label{fig:focal-only-probability}
\end{figure}

\begin{figure}[p]
\centering
\includegraphics[width=.90\textwidth]{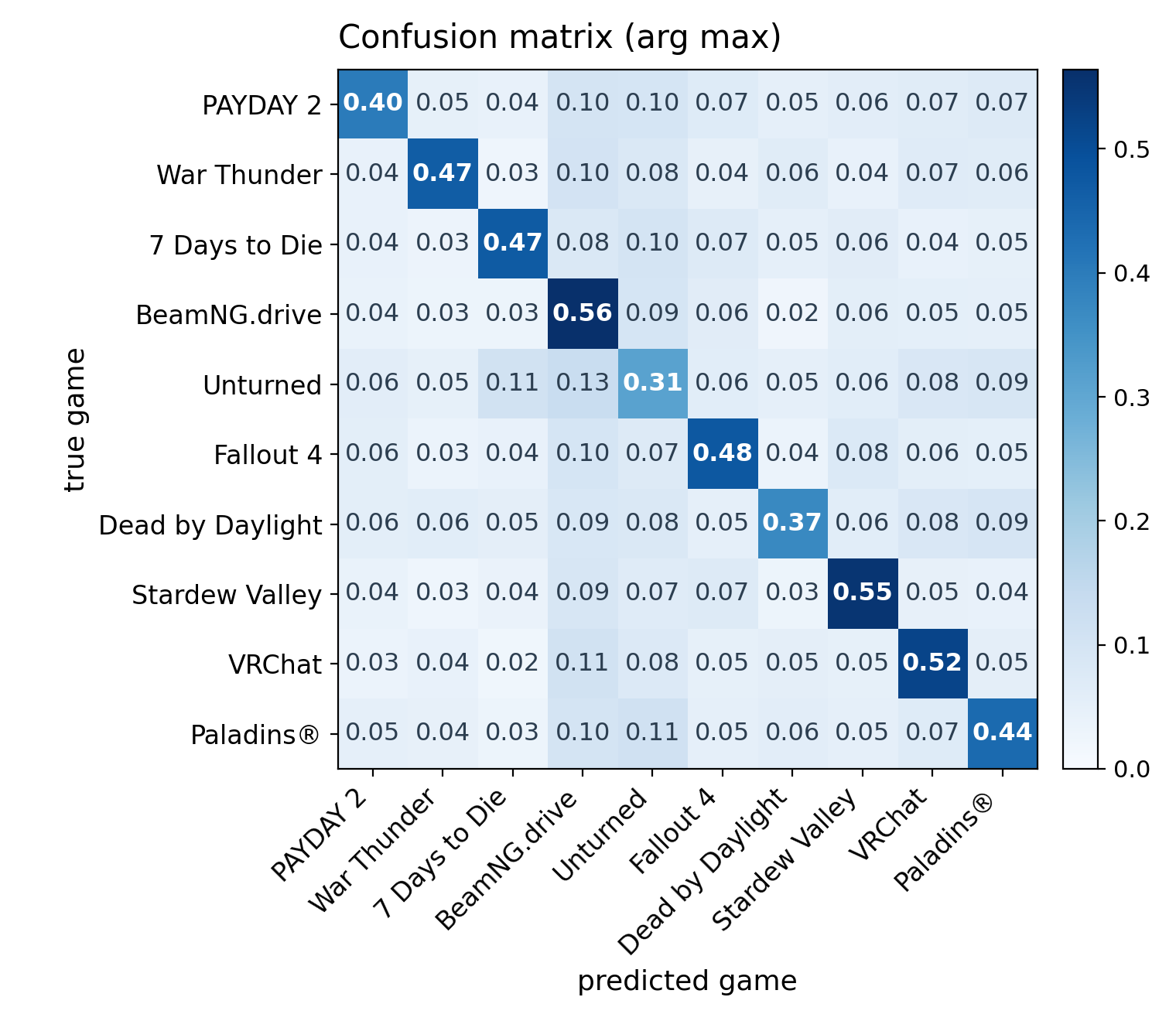}
\caption{Focal-only argmax confusion matrix. Rows are true games and columns are predicted games.}
\label{fig:focal-only-confusion}
\end{figure}

The probability matrix and argmax confusion matrix in Figures~\ref{fig:focal-only-probability} and~\ref{fig:focal-only-confusion} distinguish confidence from classification accuracy. The mean probability assigned to the correct game ranges from approximately \rev{0.22} for Unturned to \rev{0.42 for Stardew Valley}. The corresponding classification accuracies range from \rev{0.31} for Unturned to \rev{0.56 for BeamNG.drive}, exceeding the ten-class chance benchmark of 0.10. Misclassification is spread fairly broadly across the other focal games and is more nearly uniform than the conspicuous pool-to-focal concentrations in the expanded analysis. It is not exactly uniform: displayed off-diagonal entries range from 0.02 to 0.13, and Unturned reviews are assigned to BeamNG.drive and 7 Days to Die with probabilities 0.13 and 0.11, respectively. These modest departures support an interpretation of diffuse errors with residual game-related structure, rather than interchangeable alternative labels.


\begin{figure}[p]
\centering
\includegraphics[width=.95\textwidth,height=.82\textheight,keepaspectratio]{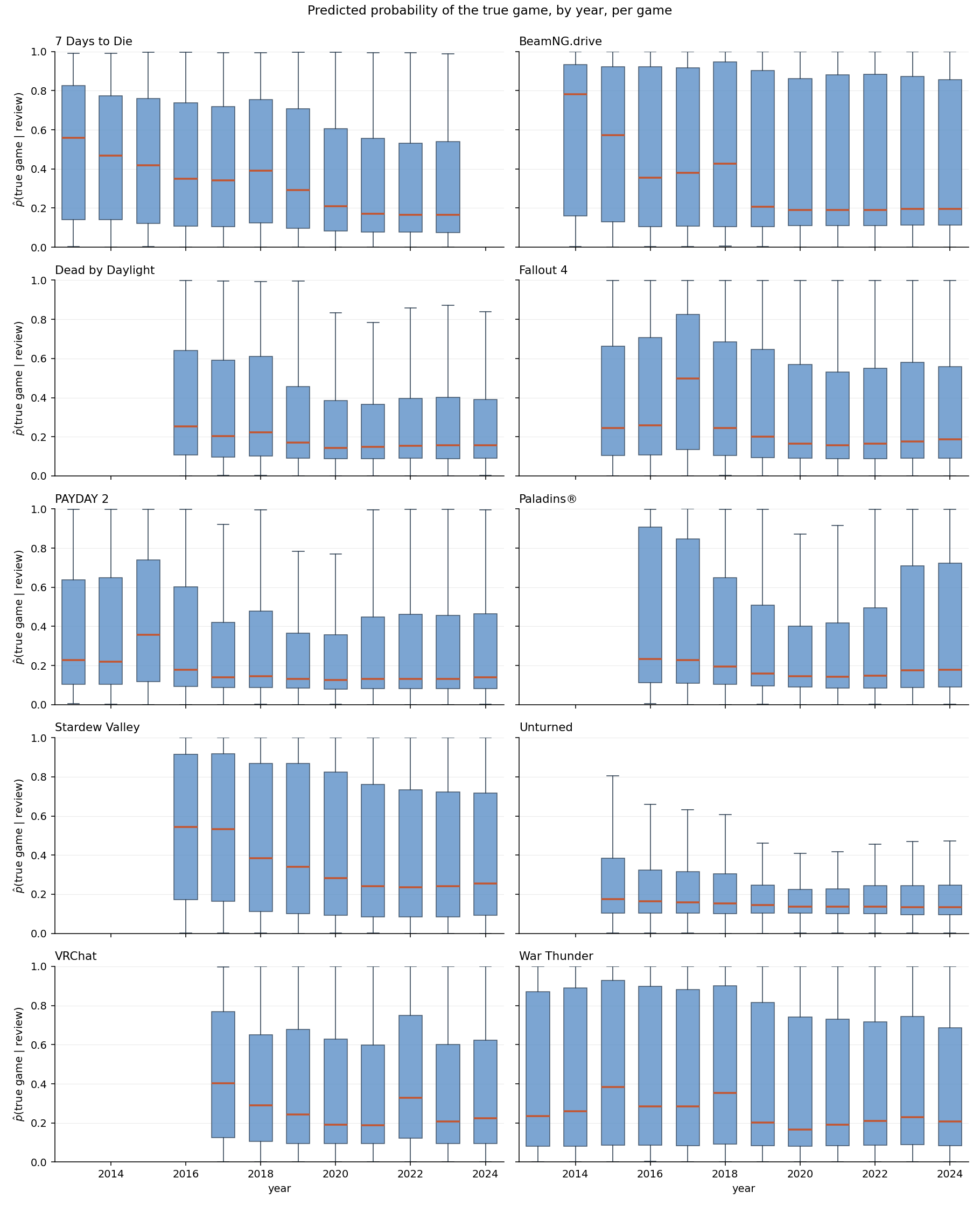}
\caption{Year-specific distributions of the probability assigned to the true focal game in the ten-class analysis. Different launch dates and observed histories imply different year coverage across games.}
\label{fig:focal-only-boxplots}
\end{figure}

The game-specific distributions of true-class probabilities also exhibit temporal variation (Figure~\ref{fig:focal-only-boxplots}). \rev{The median falls from 0.24 in 2015 to 0.19 in 2024 for Fallout~4, from 0.38 in 2015 to 0.21 in 2024 for War Thunder, and from 0.54 in 2016 to 0.25 in 2024 for Stardew Valley.} The upper portion of the distribution generally contracts more than the lower portion. Unturned remains relatively low and stable, while Paladins and VRChat recover near the end of the period. This agrees with the main analysis's broad evidence of declining confidently identified reviews, although the magnitude and game-specific trajectories depend on the specification.

\subsection{Overall information and incremental value beyond metadata}\label{sec:focal-robustness-information}

Table~\ref{tab:focal-only-overall} reports the held-out predictive losses and accuracies of the focal-only models. The text-only predictor improves on the uniform reference by \rev{1.050} bits, corresponding to \rev{31.6\%} of the reference uncertainty. Timestamp and word count alone improve the predictive loss by \rev{0.131} bits. Adding text to this metadata predictor yields a further gain of approximately \rev{0.995} bits, about \rev{5\%} below the text-only gain. Thus, most of the measured text contribution remains after accounting for these two metadata variables. The comparison concerns incremental predictive performance; it does not identify a causal contribution of language independent of review length or date. As explained in Section~\ref{sec:theory}, restricted predictor families need not recover Shannon conditional information.

\begin{table}[htbp]
\centering
\small
\caption{Focal-only held-out performance and predictive-information summaries. Values reproduce the reported rounded estimates; cross-entropy is measured in bits.}
\label{tab:focal-only-overall}
\begin{tabular}{@{}lrr@{}}
\toprule
Predictor & Cross-entropy & Accuracy \\
\midrule
Uniform reference & 3.322 & 0.100 \\
Timestamp and word count & \rev{3.191} & \rev{0.171} \\
Text embedding & \rev{2.272} & \rev{0.457} \\
Text embedding, timestamp, and word count & \rev{2.196} & \rev{0.478} \\
\midrule
Predictive gain & Bits & Normalized gain \\
\midrule
Metadata over uniform reference & \rev{0.131} & \rev{0.039} \\
Text over uniform reference & \rev{1.050} & \rev{0.316} \\
Text plus metadata over metadata & \rev{0.995} & \rev{0.312} \\
\bottomrule
\end{tabular}
\par\medskip
\begin{minipage}{.94\textwidth}\footnotesize
The first two gains are normalized by 3.322 bits; the incremental gain is normalized by the metadata loss of \rev{3.191} bits. Differences of displayed losses can differ from reported gains by 0.001 bits because of rounding.
\end{minipage}
\end{table}

\subsection{Length and calendar-year summaries}\label{sec:focal-robustness-length-time}

\begin{figure}[htbp]
\centering
\includegraphics[width=.72\textwidth]{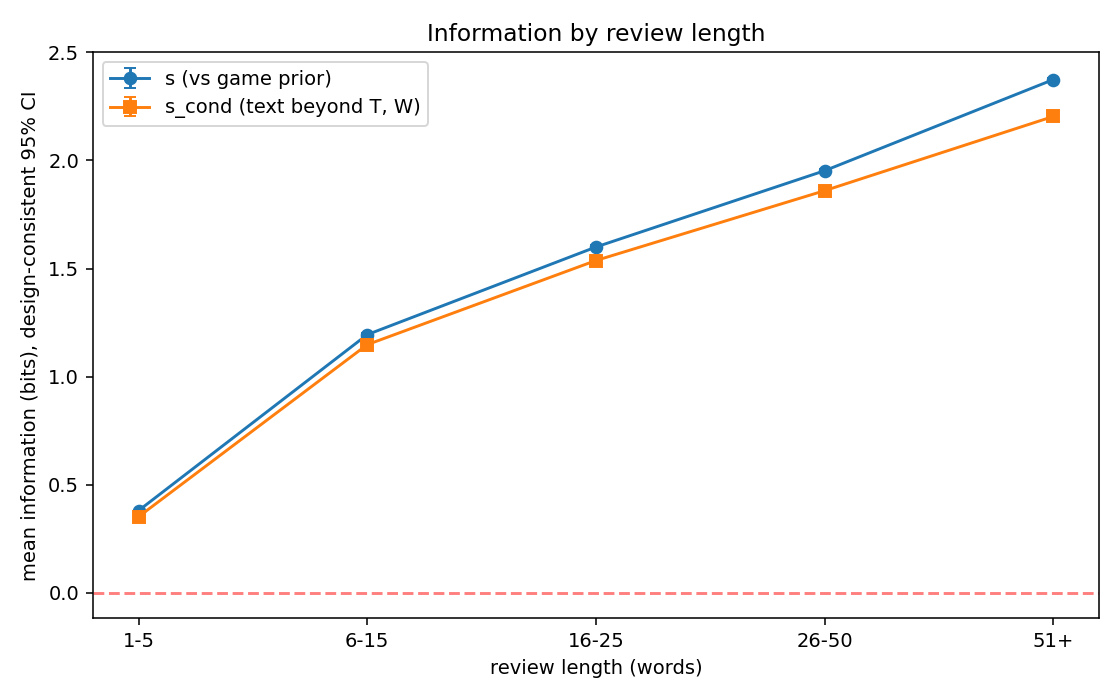}
\par\medskip
\includegraphics[width=\textwidth]{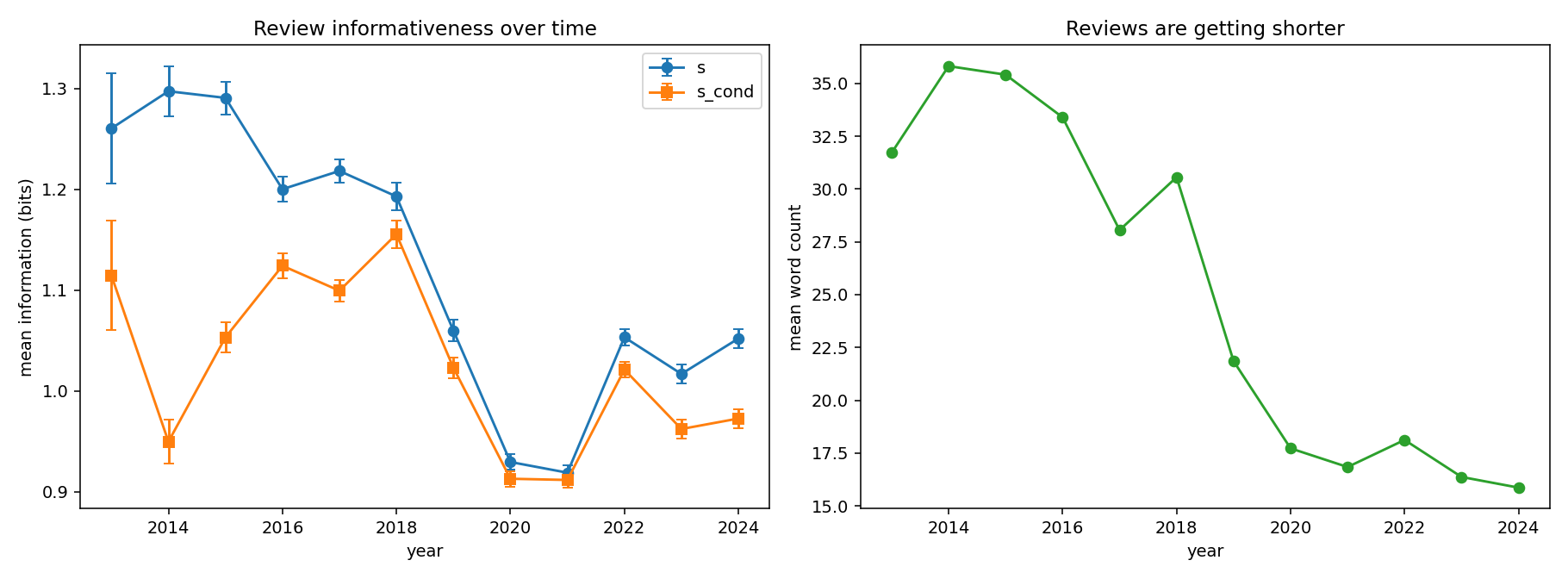}
\caption{Length and temporal summaries in the focal-only analysis. Top: mean information by word-count group. Bottom: yearly information and review length. The displayed intervals are \rev{design-based intervals with the variance pooled within games}; they have not been recomputed using the full generated-score uncertainty corrections in Section~\ref{sec:theory}.}
\label{fig:focal-only-length-year}
\end{figure}

The focal-only length relationship is strongly monotone (Table~\ref{tab:focal-only-length} and Figure~\ref{fig:focal-only-length-year}). Average information increases from \rev{0.380} bits for reviews of one to five words to \rev{2.374} bits for reviews of at least 51 words. The corresponding focal estimates in the main study are 0.48 and 2.51 bits. \rev{The focal-only values are 0.07 to 0.14 bits lower in every group: 1.194, 1.600, and 1.953 bits in the intermediate groups compare with} 1.26, 1.67, and 2.02 bits in the expanded analysis. The metadata-adjusted scores display the same ordering. The positive association between length and product-specific information therefore persists across the two class sets and specifications, even though the background-pool curve has no focal-only counterpart.

\begin{table}[htbp]
\centering
\small
\caption{Focal-only mean scores by review length. The conditional score compares the text-plus-metadata predictor with the metadata predictor.}
\label{tab:focal-only-length}
\begin{tabular}{@{}lrrr@{}}
\toprule
Words & Reviews & Mean $s_i^{(10)}$ & Mean conditional score \\
\midrule
1--5 & \rev{452,908} & \rev{0.380} & \rev{0.351} \\
6--15 & \rev{254,343} & \rev{1.194} & \rev{1.148} \\
16--25 & \rev{102,143} & \rev{1.600} & \rev{1.537} \\
26--50 & \rev{97,614} & \rev{1.953} & \rev{1.860} \\
51 or more & \rev{92,992} & \rev{2.374} & \rev{2.204} \\
\bottomrule
\end{tabular}
\end{table}

The focal-only yearly mean falls from \rev{about 1.3 bits in 2013--2015 to 0.93 bits in 2020 and 0.92 bits in 2021, and recovers to 1.05 bits in 2024}. Mean review length falls from about \rev{35} words in 2015 to \rev{16} in 2024, while median length falls from \rev{13 to six} words. This co-movement is consistent with the main study, although its focal trajectory is shallower, declining from 1.23 bits in 2015 to 1.14 bits in 2024 with a low of 1.00 bits in 2021. The larger \rev{focal-only} trend is not evidence that adding pools attenuates a time effect: the review populations, time coverage, training samples, and prediction tasks differ.

\rev{The focal-only figures display design-based intervals conditional on the ten focal titles: the variance of a subgroup mean is pooled within games, as under balanced stratified sampling. These calculations treat the fitted scores as given and do not incorporate} the first-order classifier-estimation contribution required for subgroup means. Accordingly, the displayed intervals do not by themselves verify the confidence guarantees of Theorem~\ref{thm:functional}.
\subsection{Adjusted trends and length standardization}\label{sec:focal-robustness-standardization}

The focal-only regression uses game fixed effects, centered calendar year and $\log_2 W_i$, and their interaction, matching the form of the main longitudinal model. Its estimated length coefficient is \rev{0.3656} bits per doubling of word count (\rev{standard error 0.023}), \rev{close} to 0.3732 in the expanded focal analysis. The centered year coefficient is \rev{0.0028} (standard error \rev{0.007}; \rev{$p=0.69$}), compared with 0.0124 in the expanded analysis. Neither fit establishes a negative adjusted linear trend at the mean log length. The focal-only interaction estimate is \rev{$-0.0035$} (standard error \rev{0.0027}; \rev{$p=0.20$}), \rev{and} the expanded focal interaction is $-0.0009$ (reported $p=0.785$). Thus, \rev{neither analysis provides evidence of a changing length slope}. These reported standard errors cluster by game and remain subject to the few-cluster and generated-score limitations just described.

\begin{figure}[htbp]
\centering
\includegraphics[width=.85\textwidth]{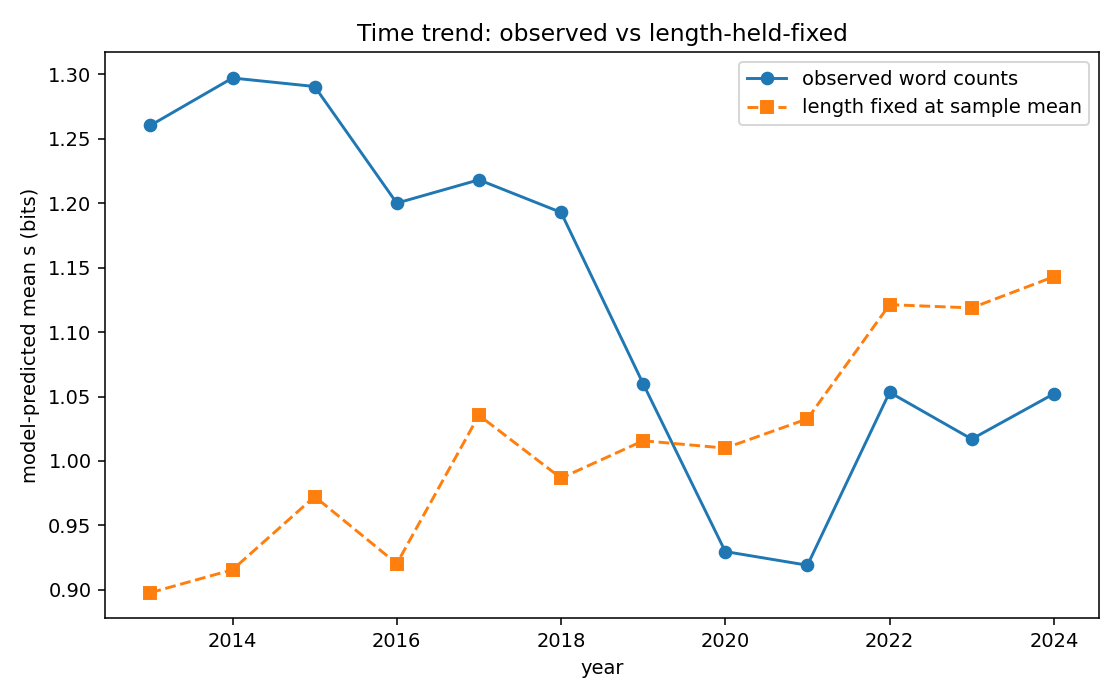}
\caption{Observed-length and fixed-length fitted temporal curves in the focal-only analysis. The reported 2013--2024 endpoint contrasts are \rev{$-0.208$ and $+0.245$} bits, respectively. Standardization is descriptive and uses the fitted year-specific length relationship.}
\label{fig:focal-only-decomposition}
\end{figure}

Figure~\ref{fig:focal-only-decomposition} compares fitted yearly means at observed lengths with means obtained by fixing centered log length at zero. Over 2013--2024, the focal-only fitted change is \rev{$-0.208$} bits at observed lengths and \rev{$+0.245$} bits at fixed length; their difference is \rev{$-0.453$} bits. \rev{Over 2015--2024 the corresponding values are $-0.239$, $+0.171$, and $-0.409$ bits.} The corresponding expanded focal changes over 2015--2024 are $-0.09$, $+0.30$, and $-0.39$ bits. Both analyses therefore associate the observed decline with the changing length distribution and yield a nondecreasing fitted contrast under length standardization. \rev{The standardized increases are of similar magnitude.} This is a descriptive standardization result, not a causal mediation decomposition: replacing observed length by a reference value does not identify how the same review would change if its author had written more words. The remaining negative standardized trend among background games has no analogue in the focal-only study and should be assessed using its game-held-out design.

\clearpage
\section{Additional data descriptions and proximity definitions}\label{sec:data-details}

Table~\ref{tab:eligibility} documents the sequential eligibility restrictions. Table~\ref{tab:focal-descriptions} supplies the substantive descriptions behind the focal labels, and Table~\ref{tab:focal-sampled-years} distinguishes realized focal sample counts from the eligible-corpus counts in Table~\ref{tab:focal-years}.

\begin{table}[htbp]
\centering\small
\caption{Sequential eligibility flow for the 100 study games. Each row applies its restriction to the records remaining in the preceding row.}
\label{tab:eligibility}
\begin{tabular}{lrr}
\toprule
Stage & Records retained & Records removed \\
\midrule
All source records & 20,702,579 & --- \\
Distinct review identifiers & 20,702,578 & 1 \\
English-language tag & 9,397,337 & 11,305,241 \\
At least one word & 9,365,195 & 32,142 \\
Created during 2015--2024 & 9,114,490 & 250,705 \\
No matched study-game name & 8,092,853 & 1,021,637 \\
\bottomrule
\end{tabular}
\end{table}

\begin{table}[htbp]
\centering\small
\caption{Gameplay descriptions of the ten focal games. These summaries describe the study labels and do not imply mutually exclusive genres.}
\label{tab:focal-descriptions}
\begin{tabular}{lp{2.8cm}p{9.0cm}}
\toprule
Class & Game & Description \\
\midrule
$F_1$ & 7 Days to Die & Zombie survival combining scavenging, crafting, exploration, and base defense. \\
$F_2$ & BeamNG.drive & Vehicle-physics sandbox emphasizing driving, damage, and experimentation. \\
$F_3$ & Dead by Daylight & Multiplayer horror in which one killer hunts four survivors who cooperate to escape. \\
$F_4$ & Fallout 4 & Post-apocalyptic exploration with quests, character progression, combat, and settlement construction. \\
$F_5$ & PAYDAY 2 & Team-based heists combining stealth or armed combat with repeatable missions and equipment progression. \\
$F_6$ & Paladins & Team-based multiplayer combat with distinct characters, specialized abilities, and competitive objectives. \\
$F_7$ & Stardew Valley & Farm development and community life combining relationships, crafting, fishing, and exploration. \\
$F_8$ & Unturned & Zombie survival emphasizing scavenging, crafting, construction, and interactions with other players. \\
$F_9$ & VRChat & Social interaction and shared activities in user-created worlds, using customizable avatars. \\
$F_{10}$ & War Thunder & Online battles involving aircraft, armored vehicles, and ships across modes with varying degrees of realism. \\
\bottomrule
\end{tabular}
\end{table}

\begin{table}[htbp]
\centering\scriptsize
\setlength{\tabcolsep}{2.1pt}
\caption{Realized focal sample counts by creation year. Each row sums to 100,000. A dash denotes no available selected review; the 7 Days to Die export ends in 2023.}
\label{tab:focal-sampled-years}
\begin{tabular}{lrrrrrrrrrr}
\toprule
Class & 2015 & 2016 & 2017 & 2018 & 2019 & 2020 & 2021 & 2022 & 2023 & 2024 \\
\midrule
$F_1$ & 2,821 & 3,786 & 5,142 & 5,576 & 13,638 & 23,336 & 21,777 & 18,953 & 4,971 & --- \\
$F_2$ & 800 & 1,342 & 1,555 & 1,425 & 4,766 & 10,934 & 17,323 & 18,173 & 22,118 & 21,564 \\
$F_3$ & --- & 5,786 & 4,922 & 4,951 & 10,070 & 18,161 & 22,645 & 12,863 & 11,190 & 9,412 \\
$F_4$ & 8,743 & 8,473 & 9,707 & 4,412 & 7,191 & 12,960 & 11,378 & 10,000 & 8,977 & 18,159 \\
$F_5$ & 14,726 & 9,165 & 12,434 & 4,763 & 7,292 & 12,394 & 15,318 & 10,927 & 9,270 & 3,711 \\
$F_6$ & --- & 4,173 & 22,063 & 11,043 & 13,197 & 18,909 & 12,817 & 8,586 & 5,426 & 3,786 \\
$F_7$ & --- & 6,735 & 4,251 & 3,862 & 11,272 & 14,374 & 16,603 & 13,746 & 13,353 & 15,804 \\
$F_8$ & 6,346 & 14,472 & 11,700 & 5,222 & 9,393 & 16,934 & 12,999 & 9,687 & 8,230 & 5,017 \\
$F_9$ & --- & --- & 837 & 6,248 & 5,950 & 14,353 & 18,325 & 31,163 & 11,816 & 11,308 \\
$F_{10}$ & 3,314 & 3,160 & 3,002 & 2,911 & 5,632 & 10,832 & 13,452 & 16,971 & 20,030 & 20,696 \\
\bottomrule
\end{tabular}
\end{table}

\subsection{Definitions for focal-to-pool proximity}\label{sec:proximity}

We use two complementary descriptions of the relation between a focal game and the five background families. Descriptor-based proximity summarizes prespecified gameplay features; review-based proximity summarizes the allocation of focal review language by an auxiliary pool classifier. Both yield a nonnegative $10\times5$ matrix whose rows sum to one, but neither is a probability that a focal game has a uniquely correct genre.

Let $\mathcal D_j$ be the binary descriptor set for focal game $F_j$ and $\mathcal B_m$ the descriptor set for pool $G_m$ (Table~\ref{tab:traits}). The entries are researcher-assigned summaries, rather than features measured from reviews or downloaded Steam tags. We calculate Jaccard overlap and normalize it within focal game:
\begin{equation}\label{eq:descriptor-proximity}
J_{jm}=\frac{|\mathcal D_j\cap\mathcal B_m|}{|\mathcal D_j\cup\mathcal B_m|},\qquad
D_{jm}=\frac{J_{jm}}{\sum_{\ell=1}^{5}J_{j\ell}}.
\end{equation}
The denominator is positive for all ten focal games under the stated coding. Normalization describes relative affinity among the available pools and can mask a weak absolute match. For example, VRChat has maximum raw overlap $1/6$, because no pool represents its primary social dimension. Descriptor agreement is therefore a substantive diagnostic of the classifier results rather than an independent validation of the genre assignments.

\begin{table}[htbp]
\centering\small
\caption{Prespecified binary descriptors used to define focal-to-pool proximity.}
\label{tab:traits}
\begin{tabular}{lp{12cm}}
\toprule
Class & Descriptors \\
\midrule
$F_1$ & combat, shooting, survival, crafting, building, exploration \\
$F_2$ & simulation, physics, creativity, exploration \\
$F_3$ & combat, survival \\
$F_4$ & combat, shooting, roleplay, narrative, exploration, crafting, building \\
$F_5$ & combat, shooting \\
$F_6$ & combat, shooting \\
$F_7$ & roleplay, exploration, crafting, building, simulation, management, farming, social \\
$F_8$ & combat, shooting, survival, crafting, building, exploration \\
$F_9$ & social, creativity, exploration \\
$F_{10}$ & combat, shooting, simulation, strategy \\
$G_1$ & combat, shooting \\
$G_2$ & roleplay, narrative, exploration, combat \\
$G_3$ & survival, crafting, building, exploration \\
$G_4$ & simulation, physics, creativity, puzzles \\
$G_5$ & strategy, management \\
\bottomrule
\end{tabular}
\end{table}

For review-based proximity, we fit a separate five-class penalized multinomial logistic regression using background reviews only. Its training and validation samples use the same outer game folds as the primary analysis, with equal total training weight per pool and training-only preprocessing and tuning. No focal reviews enter auxiliary fitting. Denote the fitted probabilities in fold $k$ by
\begin{equation}\label{eq:pool-classifier}
\widehat q_m^{(-k)}(x)=
\frac{\exp\{\widehat\alpha_m^{(-k)}+x^\top\widehat\beta_m^{(-k)}\}}
{\sum_{\ell=1}^{5}\exp\{\widehat\alpha_\ell^{(-k)}+x^\top\widehat\beta_\ell^{(-k)}\}},
\qquad m=1,\ldots,5.
\end{equation}
If $k(i)$ is the assigned outer fold of focal review $i$, its corresponding auxiliary model gives the review-based proximity
\begin{equation}\label{eq:learned-proximity}
\widehat P_{jm}=\frac1{n_j}\sum_{i:Y_i=F_j}
\widehat q_m^{(-k(i))}(X_i).
\end{equation}
The auxiliary model's held-out background-game performance assesses whether its family distinctions transfer beyond its training games. Because focal games are absent from all auxiliary training samples, their entire identities are excluded from auxiliary supervised fitting. The resulting row of $\widehat P$ describes a directional allocation of review language among the five families. It is interpreted together with the auxiliary classifier's transfer accuracy and the descriptor-based comparison.

Overall proximity averages over each focal game's sampled temporal composition. The common annual quotas for the complete background sample do not force identical training-year distributions after whole games are removed. Furthermore, the five background probabilities from the main 15-class classifier do not generally sum to one; their unnormalized averages are not substitutes for~\eqref{eq:learned-proximity}. The auxiliary five-class model avoids competition with the focal labels when describing proximity.

\clearpage
\clearpage
\section{Further details on the Study Design}\label{sec:add.sampling}
Tables~\ref{tab:focal-years}, \ref{tab:pool-years}, and \ref{tab:all-years} report the supplied eligible-review inventory for 2015--2024. Zeros denote no available eligible records in the supplied export; they do not establish that a game had no reviews on Steam. In particular, the 2024 cell for 7 Days to Die is unavailable because its export ends in 2023. Table~\ref{tab:quotas} gives the annual quotas used in the realized pool samples, and Table~\ref{tab:pool-fold-plan} reports the realized outer-fold sizes at the precision available in the evaluation summary.

The per-game \rev{column} in Table~\ref{tab:membership} and the game-year \rev{counts} in Table~\ref{tab:sample-game-years} \rev{are the realized sample counts.} Obsolete planned fold assignments have been removed; the realized fold summary in Table~\ref{tab:pool-fold-plan} supersedes them. The realized annual focal counts appear separately in Table~\ref{tab:focal-sampled-years}.
\begin{table}[htbp]
\centering
\small
\caption{Eligible focal reviews by year (2015--2024).}
\label{tab:focal-years}
\resizebox{\textwidth}{!}{%
\begin{tabular}{l*{10}{r}}
\toprule
Class & 2015 & 2016 & 2017 & 2018 & 2019
      & 2020 & 2021 & 2022 & 2023 & 2024 \\
\midrule
$F_{1}$ & 2,897 & 3,910 & 5,304 & 5,756 & 14,033
         & 24,022 & 22,502 & 19,496 & 5,113 & 0 \\
$F_{2}$ & 1,221 & 1,970 & 2,307 & 2,197 & 7,201
         & 16,590 & 26,122 & 27,510 & 33,535 & 32,889 \\
$F_{3}$ & 0 & 16,169 & 13,791 & 14,022 & 28,684
         & 51,685 & 63,453 & 36,257 & 31,139 & 26,871 \\
$F_{4}$ & 14,772 & 14,579 & 16,490 & 7,473 & 12,272
         & 21,962 & 19,703 & 16,960 & 15,336 & 30,824 \\
$F_{5}$ & 30,654 & 18,846 & 25,707 & 9,891 & 15,132
         & 25,880 & 31,763 & 22,817 & 19,206 & 7,570 \\
$F_{6}$ & 0 & 4,260 & 22,579 & 11,290 & 13,471
         & 19,305 & 13,106 & 8,765 & 5,535 & 3,853 \\
$F_{7}$ & 0 & 23,892 & 15,227 & 13,769 & 39,878
         & 50,851 & 59,166 & 48,634 & 47,820 & 55,742 \\
$F_{8}$ & 9,840 & 22,560 & 18,052 & 8,114 & 14,614
         & 26,392 & 20,169 & 15,114 & 12,824 & 7,921 \\
$F_{9}$ & 0 & 0 & 1,142 & 8,833 & 8,290
         & 20,183 & 25,809 & 43,696 & 16,641 & 15,765 \\
$F_{10}$ & 7,061 & 6,593 & 6,314 & 6,190 & 11,956
         & 23,060 & 28,467 & 35,724 & 42,258 & 43,542 \\
\bottomrule
\end{tabular}%
}
\end{table}

\begin{table}[htbp]
\centering\small
\caption{Eligible background reviews by pool and year, before sampling.}
\label{tab:pool-years}
\begin{tabular}{lrrrrr}
\toprule
Year & $G_1$ & $G_2$ & $G_3$ & $G_4$ & $G_5$ \\
\midrule
2015 & 67,889 & 69,310 & 20,066 & 9,286 & 9,115 \\
2016 & 118,976 & 97,804 & 61,922 & 18,654 & 34,190 \\
2017 & 138,097 & 127,527 & 25,468 & 20,811 & 34,407 \\
2018 & 146,891 & 138,304 & 27,048 & 19,238 & 44,810 \\
2019 & 342,885 & 171,349 & 37,408 & 38,534 & 105,585 \\
2020 & 484,570 & 305,959 & 71,504 & 83,087 & 158,793 \\
2021 & 467,077 & 247,215 & 65,846 & 105,236 & 127,880 \\
2022 & 390,042 & 192,705 & 86,910 & 109,665 & 111,644 \\
2023 & 294,755 & 199,897 & 90,634 & 84,183 & 74,792 \\
2024 & 182,444 & 175,359 & 69,649 & 55,163 & 53,520 \\
\bottomrule
\end{tabular}
\end{table}

\begin{table}[htbp]
\centering\small
\caption{Common annual sampling quotas. Every pool receives the same year distribution; integer water filling makes this distribution as even as availability permits.}
\label{tab:quotas}
\begin{tabular}{lrrr}
\toprule
Year & Common capacity & Quota per pool & All five pools \\
\midrule
2015 & 9,115 & 9,115 & 45,575 \\
2016 & 18,654 & 10,099 & 50,495 \\
2017 & 20,811 & 10,099 & 50,495 \\
2018 & 19,238 & 10,099 & 50,495 \\
2019 & 37,408 & 10,098 & 50,490 \\
2020 & 71,504 & 10,098 & 50,490 \\
2021 & 65,846 & 10,098 & 50,490 \\
2022 & 86,910 & 10,098 & 50,490 \\
2023 & 74,792 & 10,098 & 50,490 \\
2024 & 53,520 & 10,098 & 50,490 \\
Total & 457,798 & 100,000 & 500,000 \\
\bottomrule
\end{tabular}
\end{table}

\clearpage
\begin{table}[htbp]
\centering\small
\caption{Realized whole-game outer folds for the background pools. Each entry gives held-out games / held-out reviews in thousands. Review counts are rounded to the nearest 0.1 thousand and need not sum exactly to 100 thousand. Every selected review of a held-out game is excluded from that fold's training sample.}
\label{tab:pool-fold-plan}
\begin{tabular}{lccccc}
\toprule
Pool & Fold 1 & Fold 2 & Fold 3 & Fold 4 & Fold 5 \\
\midrule
$G_1$ & 8 / 20.0 & 8 / 19.9 & 8 / 20.1 & 8 / 19.8 & 8 / 20.1 \\
$G_2$ & 5 / 20.3 & 5 / 20.4 & 5 / 19.9 & 5 / 19.5 & 5 / 19.9 \\
$G_3$ & 2 / 30.1 & 1 / 19.7 & 1 / 15.6 & 1 / 15.6 & 1 / 19.0 \\
$G_4$ & 2 / 22.6 & 2 / 22.7 & 2 / 21.7 & 1 / 16.1 & 1 / 16.7 \\
$G_5$ & 3 / 20.6 & 2 / 20.5 & 2 / 19.9 & 2 / 18.8 & 2 / 20.3 \\
\bottomrule
\end{tabular}
\medskip
\begin{minipage}{0.95\textwidth}
\footnotesize
Training samples contain 69,902--84,386 reviews per pool class across folds. Whole-game holdout leaves all five pool labels represented in every training sample. \rev{Six pool--fold combinations have no test reviews from 2015 and one ($G_4$, fold 5) has none from 2024}; the other test pool--fold combinations cover all ten years. Focal games are split by review within game-year cells and contribute approximately 20,000 reviews per test fold (within three reviews), as described in the main text.
\end{minipage}
\end{table}
\small\begin{longtable}{lp{8cm}rr}
\caption{Complete class assignment and {realized per-game sample counts}. Eligible counts describe the source corpus. {The last column gives the number of sampled reviews.} }\label{tab:membership}\\\toprule Class & Game & Eligible & \rev{Sampled} \\
\midrule\endfirsthead
\toprule Class & Game & Eligible & \rev{Sampled}\\
\midrule\endhead
F1 & 7 Days to Die & 103,033 & 100,000 \\
F2 & BeamNG.drive & 151,542 & 100,000 \\
F3 & Dead by Daylight & 282,071 & 100,000 \\
F4 & Fallout 4 & 170,371 & 100,000 \\
F5 & PAYDAY 2 & 207,466 & 100,000 \\
F6 & Paladins & 102,164 & 100,000 \\
F7 & Stardew Valley & 354,979 & 100,000 \\
F8 & Unturned & 155,600 & 100,000 \\
F9 & VRChat & 140,359 & 100,000 \\
F10 & War Thunder & 211,165 & 100,000 \\
G1 & Destiny 2 & 326,025 & \rev{1,571} \\
G1 & Risk of Rain 2 & 130,954 & \rev{1,260} \\
G1 & Call of Duty: Black Ops III & 127,602 & \rev{3,512} \\
G1 & Hollow Knight & 124,461 & \rev{2,290} \\
G1 & Deep Rock Galactic & 122,913 & \rev{1,575} \\
G1 & Arma 3 & 102,071 & \rev{3,514} \\
G1 & Hunt: Showdown & 98,405 & \rev{1,886} \\
G1 & Squad & 84,848 & \rev{3,507} \\
G1 & DOOM & 84,668 & \rev{2,861} \\
G1 & Splitgate & 78,444 & \rev{1,260} \\
G1 & SCP: Secret Laboratory & 74,609 & \rev{2,028} \\
G1 & Half-Life 2 & 66,658 & \rev{3,515} \\
G1 & FOR HONOR & 68,832 & \rev{2,291} \\
G1 & MORDHAU & 66,341 & \rev{1,571} \\
G1 & SMITE & 61,696 & 3,512 \\
G1 & Insurgency: Sandstorm & 58,462 & \rev{1,886} \\
G1 & Half-Life & 51,668 & \rev{3,515} \\
G1 & Z1 Battle Royale & 52,970 & \rev{2,791} \\
G1 & Warhammer: Vermintide 2 & 52,938 & \rev{1,886} \\
G1 & Heroes \& Generals & 46,911 & \rev{3,513} \\
G1 & Robocraft & 43,196 & \rev{3,513} \\
G1 & Stick Fight: The Game & 51,340 & \rev{1,973} \\
G1 & Far Cry 5 & 51,186 & \rev{1,886} \\
G1 & Sekiro: Shadows Die Twice - GOTY Edition & 51,160 & 1,260 \\
G1 & Killing Floor 2 & 49,665 & \rev{3,513} \\
G1 & Cuphead & 48,590 & \rev{1,979} \\
G1 & Counter-Strike: Source & 36,918 & \rev{3,515} \\
G1 & BioShock Infinite & 33,638 & \rev{3,514} \\
G1 & World of Warships & 43,994 & 2,284 \\
G1 & Counter-Strike & 41,557 & \rev{3,516} \\
G1 & Insurgency & 34,956 & \rev{3,514} \\
G1 & Dead Cells & 40,764 & 2,284 \\
G1 & Black Mesa & 36,870 & \rev{3,512} \\
G1 & Devil May Cry 5 & 33,061 & 1,571 \\
G1 & Mortal Kombat 11 & 29,179 & 1,571 \\
G1 & Deceit & 29,140 & 2,357 \\
G1 & Muse Dash & 28,663 & 1,571 \\
G1 & Ring of Elysium & 27,506 & 1,774 \\
G1 & Tom Clancy's The Division & 26,423 & \rev{2,861} \\
G1 & World of Tanks Blitz & 14,344 & 2,288 \\
G2 & Red Dead Redemption 2 & 207,067 & \rev{2,495} \\
G2 & The Elder Scrolls V: Skyrim Special Edition & 146,998 & \rev{4,120} \\
G2 & Monster Hunter: World & 134,157 & \rev{2,940} \\
G2 & DARK SOULS III & 126,878 & \rev{4,120} \\
G2 & Undertale & 124,725 & \rev{4,948} \\
G2 & Doki Doki Literature Club! & 111,718 & \rev{3,443} \\
G2 & Path of Exile & 92,801 & 3,445 \\
G2 & Divinity: Original Sin 2 - Definitive Edition & 80,580 & 4,092 \\
G2 & The Elder Scrolls Online & 65,936 & \rev{4,948} \\
G2 & Life is Strange - Episode 1 & 64,752 & \rev{4,948} \\
G2 & Tomb Raider & 46,920 & \rev{4,951} \\
G2 & Grand Theft Auto IV: The Complete Edition & 44,939 & \rev{4,951} \\
G2 & Just Cause 3 & 47,788 & 4,949 \\
G2 & Assassin's Creed Odyssey & 45,251 & \rev{2,939} \\
G2 & NieR:Automata & 42,845 & 2,964 \\
G2 & Metal gear Solid V: Phantom Pain & 42,683 & 4,949 \\
G2 & Kingdom Come: Deliverance & 41,526 & 2,459 \\
G2 & Batman: Arkham Knight & 39,877 & \rev{4,949} \\
G2 & Trove & 39,435 & 4,948 \\
G2 & Middle-earth: Shadow of War & 35,859 & 3,445 \\
G2 & Grim Dawn & 34,440 & \rev{4,949} \\
G2 & Resident Evil 2 & 32,927 & \rev{2,015} \\
G2 & Outlast & 26,208 & \rev{4,949} \\
G2 & Assassin's Creed Origins & 25,995 & \rev{3,445} \\
G2 & Rise of the Tomb Raider & 23,124 & \rev{3,639} \\
G3 & No Man's Sky & 167,865 & \rev{15,616} \\
G3 & DayZ & 123,428 & \rev{19,657} \\
G3 & Project Zomboid & 134,067 & 15,133 \\
G3 & ASTRONEER & 51,249 & \rev{15,614} \\
G3 & Scrap Mechanic & 46,518 & 14,965 \\
G3 & The Long Dark & 33,328 & \rev{19,015} \\
G4 & People Playground & 155,111 & \rev{8,329} \\
G4 & American Truck Simulator & 84,287 & \rev{13,416} \\
G4 & Portal & 65,734 & \rev{16,148} \\
G4 & Kerbal Space Program & 56,430 & \rev{16,735} \\
G4 & Slime Rancher & 61,258 & \rev{13,415} \\
G4 & theHunter: Call of the Wild & 44,202 & 9,223 \\
G4 & Human: Fall Flat & 39,844 & 11,570 \\
G4 & Assetto Corsa & 36,991 & 11,164 \\
G5 & Hearts of Iron IV & 130,720 & \rev{9,941} \\
G5 & RimWorld & 106,465 & \rev{9,942} \\
G5 & Sid Meier's Civilization VI & 102,936 & \rev{9,943} \\
G5 & Factorio & 91,576 & \rev{8,372} \\
G5 & Totally Accurate Battle Simulator & 74,723 & 6,158 \\
G5 & Europa Universalis IV & 55,522 & \rev{13,340} \\
G5 & Slay the Spire & 57,079 & 6,061 \\
G5 & Age of Empires II (2013) & 33,202 & \rev{12,639} \\
G5 & Age of Empires II: Definitive Edition & 36,230 & 4,590 \\
G5 & Company of Heroes 2 & 31,096 & \rev{12,084} \\
G5 & Oxygen Not Included & 35,187 & 6,930 \\

\bottomrule\end{longtable}\normalsize
\clearpage\begin{landscape}\fontsize{7.5}{8.5}\selectfont\setlength{\tabcolsep}{3pt}
\begin{longtable}{lp{5.5cm}rrrrrrrrrr}\caption{Eligible reviews for every game by year, 2015--2024.}\label{tab:all-years}\\\toprule
Class & Game & 2015 & 2016 & 2017 & 2018 & 2019 & 2020 & 2021 & 2022 & 2023 & 2024 \\\midrule
\endfirsthead\toprule
Class & Game & 2015 & 2016 & 2017 & 2018 & 2019 & 2020 & 2021 & 2022 & 2023 & 2024 \\\midrule
\endhead
F1 & 7 Days to Die & 2,897 & 3,910 & 5,304 & 5,756 & 14,033 & 24,022 & 22,502 & 19,496 & 5,113 & 0 \\
F2 & BeamNG.drive & 1,221 & 1,970 & 2,307 & 2,197 & 7,201 & 16,590 & 26,122 & 27,510 & 33,535 & 32,889 \\
F3 & Dead by Daylight & 0 & 16,169 & 13,791 & 14,022 & 28,684 & 51,685 & 63,453 & 36,257 & 31,139 & 26,871 \\
F4 & Fallout 4 & 14,772 & 14,579 & 16,490 & 7,473 & 12,272 & 21,962 & 19,703 & 16,960 & 15,336 & 30,824 \\
F5 & PAYDAY 2 & 30,654 & 18,846 & 25,707 & 9,891 & 15,132 & 25,880 & 31,763 & 22,817 & 19,206 & 7,570 \\
F6 & Paladins & 0 & 4,260 & 22,579 & 11,290 & 13,471 & 19,305 & 13,106 & 8,765 & 5,535 & 3,853 \\
F7 & Stardew Valley & 0 & 23,892 & 15,227 & 13,769 & 39,878 & 50,851 & 59,166 & 48,634 & 47,820 & 55,742 \\
F8 & Unturned & 9,840 & 22,560 & 18,052 & 8,114 & 14,614 & 26,392 & 20,169 & 15,114 & 12,824 & 7,921 \\
F9 & VRChat & 0 & 0 & 1,142 & 8,833 & 8,290 & 20,183 & 25,809 & 43,696 & 16,641 & 15,765 \\
F10 & War Thunder & 7,061 & 6,593 & 6,314 & 6,190 & 11,956 & 23,060 & 28,467 & 35,724 & 42,258 & 43,542 \\
G1 & Destiny 2 & 0 & 0 & 0 & 0 & 68,354 & 75,702 & 63,112 & 49,579 & 42,727 & 26,551 \\
G1 & Risk of Rain 2 & 0 & 0 & 0 & 0 & 15,864 & 46,074 & 27,857 & 32,897 & 8,262 & 0 \\
G1 & Call of Duty: Black Ops III & 6,856 & 9,381 & 3,570 & 1,494 & 5,347 & 18,431 & 17,070 & 25,339 & 24,054 & 16,060 \\
G1 & Hollow Knight & 0 & 0 & 6,392 & 7,142 & 10,013 & 19,419 & 22,970 & 22,962 & 18,809 & 16,754 \\
G1 & Deep Rock Galactic & 0 & 0 & 0 & 3,806 & 9,855 & 26,915 & 28,344 & 36,333 & 17,660 & 0 \\
G1 & Arma 3 & 7,206 & 9,600 & 8,719 & 5,471 & 12,273 & 17,892 & 15,460 & 9,944 & 9,157 & 6,349 \\
G1 & Hunt: Showdown & 0 & 0 & 0 & 10,689 & 10,830 & 11,913 & 17,758 & 15,093 & 14,488 & 17,634 \\
G1 & Squad & 926 & 3,597 & 3,825 & 3,115 & 7,127 & 15,665 & 12,279 & 14,417 & 14,632 & 9,265 \\
G1 & DOOM & 0 & 13,138 & 8,366 & 5,156 & 10,020 & 21,206 & 9,607 & 6,762 & 5,233 & 5,180 \\
G1 & Splitgate & 0 & 0 & 0 & 0 & 4,739 & 2,799 & 58,333 & 11,183 & 1,390 & 0 \\
G1 & SCP: Secret Laboratory & 0 & 0 & 142 & 5,661 & 9,869 & 15,580 & 15,771 & 8,889 & 11,067 & 7,630 \\
G1 & Half-Life 2 & 3,123 & 4,314 & 3,560 & 2,782 & 5,056 & 11,464 & 8,843 & 8,247 & 10,696 & 8,573 \\
G1 & FOR HONOR & 0 & 0 & 9,708 & 9,182 & 6,761 & 9,151 & 9,784 & 9,387 & 8,521 & 6,338 \\
G1 & MORDHAU & 0 & 0 & 0 & 0 & 30,927 & 15,535 & 9,772 & 5,112 & 3,385 & 1,610 \\
G1 & SMITE & 3,084 & 6,490 & 4,301 & 3,031 & 6,946 & 11,702 & 10,045 & 7,255 & 5,441 & 3,401 \\
G1 & Insurgency: Sandstorm & 0 & 0 & 0 & 3,991 & 13,901 & 10,740 & 11,211 & 9,097 & 5,632 & 3,890 \\
G1 & Half-Life & 1,174 & 1,814 & 1,712 & 1,652 & 3,162 & 7,845 & 6,364 & 5,955 & 14,224 & 7,766 \\
G1 & Z1 Battle Royale & 0 & 10,820 & 22,341 & 11,689 & 2,976 & 2,614 & 1,417 & 479 & 387 & 247 \\
G1 & Warhammer: Vermintide 2 & 0 & 0 & 0 & 9,094 & 6,293 & 8,715 & 10,117 & 9,296 & 5,613 & 3,810 \\
G1 & Heroes \& Generals & 9,138 & 9,806 & 6,610 & 4,041 & 4,717 & 5,690 & 3,298 & 1,962 & 1,209 & 440 \\
G1 & Robocraft & 8,819 & 11,959 & 9,413 & 2,980 & 2,423 & 3,019 & 1,792 & 1,044 & 1,050 & 697 \\
G1 & Stick Fight: The Game & 0 & 0 & 2,094 & 2,679 & 7,206 & 13,455 & 13,546 & 10,068 & 2,292 & 0 \\
G1 & Far Cry 5 & 0 & 0 & 0 & 7,835 & 4,715 & 10,685 & 11,338 & 5,521 & 6,054 & 5,038 \\
G1 & Sekiro: Shadows Die Twice - GOTY Edition & 0 & 0 & 0 & 0 & 12,258 & 11,131 & 9,357 & 13,127 & 5,287 & 0 \\
G1 & Killing Floor 2 & 8,373 & 5,429 & 5,676 & 4,580 & 6,715 & 6,830 & 3,714 & 3,062 & 2,602 & 2,684 \\
G1 & Cuphead & 0 & 0 & 11,195 & 4,079 & 4,125 & 7,258 & 6,299 & 13,583 & 2,051 & 0 \\
G1 & Counter-Strike: Source & 3,312 & 3,193 & 2,603 & 1,924 & 4,341 & 5,314 & 4,430 & 3,931 & 4,525 & 3,345 \\
G1 & BioShock Infinite & 4,456 & 5,181 & 3,265 & 2,337 & 2,713 & 4,446 & 4,114 & 3,572 & 2,051 & 1,503 \\
G1 & World of Warships & 0 & 0 & 771 & 1,695 & 4,484 & 11,076 & 7,478 & 5,989 & 8,378 & 4,123 \\
G1 & Counter-Strike & 3,884 & 5,708 & 5,348 & 3,289 & 4,362 & 5,255 & 4,049 & 3,366 & 3,823 & 2,473 \\
G1 & Insurgency & 6,711 & 5,793 & 6,122 & 5,276 & 4,000 & 3,252 & 1,721 & 1,013 & 613 & 455 \\
G1 & Dead Cells & 0 & 0 & 4,215 & 3,733 & 4,197 & 5,865 & 5,457 & 7,010 & 6,185 & 4,102 \\
G1 & Black Mesa & 827 & 830 & 816 & 977 & 2,631 & 9,706 & 6,222 & 5,324 & 5,444 & 4,093 \\
G1 & Devil May Cry 5 & 0 & 0 & 0 & 0 & 6,500 & 4,420 & 3,827 & 7,136 & 6,488 & 4,690 \\
G1 & Mortal Kombat 11 & 0 & 0 & 0 & 0 & 5,879 & 5,662 & 5,538 & 3,830 & 5,930 & 2,340 \\
G1 & Deceit & 0 & 73 & 2,349 & 3,918 & 4,125 & 9,286 & 4,102 & 2,427 & 1,928 & 932 \\
G1 & Muse Dash & 0 & 0 & 0 & 0 & 3,664 & 3,981 & 7,946 & 5,086 & 4,785 & 3,201 \\
G1 & Ring of Elysium & 0 & 0 & 0 & 10,396 & 10,484 & 3,335 & 1,877 & 731 & 484 & 199 \\
G1 & Tom Clancy's The Division & 0 & 11,535 & 4,351 & 2,790 & 1,681 & 1,583 & 1,096 & 1,076 & 1,240 & 1,071 \\
G1 & World of Tanks Blitz & 0 & 315 & 633 & 407 & 1,352 & 3,959 & 3,762 & 2,958 & 958 & 0 \\
G2 & Red Dead Redemption 2 & 0 & 0 & 0 & 0 & 7,238 & 33,946 & 26,926 & 35,689 & 55,535 & 47,733 \\
G2 & The Elder Scrolls V: Skyrim Special Edition & 0 & 7,767 & 6,781 & 4,478 & 12,577 & 26,230 & 27,849 & 22,428 & 22,431 & 16,457 \\
G2 & Monster Hunter: World & 0 & 0 & 0 & 23,027 & 21,472 & 32,907 & 16,071 & 9,530 & 11,673 & 19,477 \\
G2 & DARK SOULS III & 0 & 11,881 & 8,698 & 7,718 & 13,498 & 25,293 & 25,194 & 13,816 & 9,664 & 11,116 \\
G2 & Undertale & 14,215 & 22,821 & 8,143 & 5,107 & 6,534 & 15,462 & 15,519 & 10,520 & 12,984 & 13,420 \\
G2 & Doki Doki Literature Club! & 0 & 0 & 32,506 & 22,499 & 7,447 & 12,711 & 13,246 & 8,002 & 7,580 & 7,727 \\
G2 & Path of Exile & 0 & 0 & 2,740 & 8,961 & 20,007 & 17,826 & 13,804 & 10,579 & 10,612 & 8,272 \\
G2 & Divinity: Original Sin 2 - Definitive Edition & 0 & 647 & 10,611 & 7,803 & 12,190 & 19,784 & 11,311 & 7,664 & 6,875 & 3,695 \\
G2 & The Elder Scrolls Online & 2,024 & 3,739 & 4,296 & 4,801 & 7,540 & 14,210 & 10,754 & 7,677 & 6,209 & 4,686 \\
G2 & Life is Strange - Episode 1 & 14,585 & 16,369 & 9,277 & 5,064 & 3,460 & 5,286 & 3,995 & 2,196 & 2,107 & 2,413 \\
G2 & Tomb Raider & 4,135 & 3,842 & 2,728 & 3,465 & 3,120 & 14,046 & 6,263 & 3,141 & 2,943 & 3,237 \\
G2 & Grand Theft Auto IV: The Complete Edition & 2,778 & 2,772 & 2,184 & 1,611 & 1,745 & 5,444 & 7,223 & 6,063 & 7,954 & 7,165 \\
G2 & Just Cause 3 & 3,782 & 5,778 & 4,067 & 4,225 & 5,193 & 6,564 & 6,868 & 4,639 & 3,802 & 2,870 \\
G2 & Assassin's Creed Odyssey & 0 & 0 & 0 & 4,255 & 7,124 & 12,798 & 6,976 & 5,694 & 4,565 & 3,839 \\
G2 & NieR:Automata & 0 & 0 & 10,838 & 5,352 & 4,124 & 7,632 & 8,438 & 4,408 & 2,053 & 0 \\
G2 & Metal gear Solid V: Phantom Pain & 7,738 & 4,456 & 2,519 & 2,226 & 3,338 & 5,284 & 4,977 & 4,414 & 3,708 & 4,023 \\
G2 & Kingdom Come: Deliverance & 0 & 0 & 0 & 12,908 & 7,111 & 7,394 & 6,464 & 5,483 & 2,166 & 0 \\
G2 & Batman: Arkham Knight & 7,481 & 2,369 & 1,362 & 1,149 & 1,775 & 3,418 & 3,938 & 6,009 & 5,400 & 6,976 \\
G2 & Trove & 9,310 & 5,784 & 4,046 & 2,364 & 3,260 & 5,363 & 3,619 & 2,604 & 1,971 & 1,114 \\
G2 & Middle-earth: Shadow of War & 0 & 0 & 4,786 & 2,539 & 3,505 & 6,359 & 5,984 & 4,571 & 4,408 & 3,707 \\
G2 & Grim Dawn & 1,032 & 3,437 & 2,539 & 1,939 & 5,305 & 6,596 & 4,339 & 3,248 & 3,787 & 2,218 \\
G2 & Resident Evil 2 & 0 & 0 & 0 & 0 & 7,433 & 9,128 & 6,438 & 5,898 & 4,030 & 0 \\
G2 & Outlast & 2,230 & 1,976 & 3,235 & 1,530 & 1,625 & 2,935 & 3,506 & 3,205 & 3,258 & 2,708 \\
G2 & Assassin's Creed Origins & 0 & 0 & 3,695 & 2,924 & 1,763 & 4,630 & 3,599 & 3,363 & 3,515 & 2,506 \\
G2 & Rise of the Tomb Raider & 0 & 4,166 & 2,476 & 2,359 & 2,965 & 4,713 & 3,914 & 1,864 & 667 & 0 \\
G3 & No Man's Sky & 0 & 41,538 & 5,993 & 11,677 & 11,229 & 23,784 & 22,114 & 18,436 & 15,118 & 17,976 \\
G3 & DayZ & 14,991 & 9,922 & 8,302 & 6,932 & 8,474 & 14,709 & 14,219 & 15,581 & 16,492 & 13,806 \\
G3 & Project Zomboid & 1,675 & 1,307 & 1,060 & 993 & 2,217 & 3,325 & 11,291 & 36,500 & 46,745 & 28,954 \\
G3 & ASTRONEER & 0 & 2,643 & 4,541 & 2,638 & 8,658 & 9,216 & 6,510 & 7,143 & 5,543 & 4,357 \\
G3 & Scrap Mechanic & 0 & 2,984 & 1,714 & 1,395 & 3,147 & 16,316 & 8,008 & 6,159 & 4,040 & 2,755 \\
G3 & The Long Dark & 3,400 & 3,528 & 3,858 & 3,413 & 3,683 & 4,154 & 3,704 & 3,091 & 2,696 & 1,801 \\
G4 & People Playground & 0 & 0 & 0 & 0 & 1,788 & 11,180 & 33,602 & 44,029 & 38,760 & 25,752 \\
G4 & American Truck Simulator & 0 & 4,567 & 2,251 & 2,477 & 6,906 & 13,616 & 14,788 & 12,465 & 14,643 & 12,574 \\
G4 & Portal & 2,726 & 3,402 & 3,388 & 2,647 & 4,264 & 9,867 & 9,159 & 10,079 & 10,814 & 9,388 \\
G4 & Kerbal Space Program & 5,504 & 5,077 & 3,966 & 4,124 & 6,450 & 11,726 & 8,735 & 8,064 & 2,784 & 0 \\
G4 & Slime Rancher & 0 & 4,195 & 4,608 & 2,896 & 5,981 & 10,811 & 11,779 & 10,274 & 5,771 & 4,943 \\
G4 & theHunter: Call of the Wild & 0 & 0 & 2,795 & 1,821 & 4,241 & 11,250 & 11,615 & 9,709 & 2,771 & 0 \\
G4 & Human: Fall Flat & 0 & 328 & 2,383 & 3,980 & 6,038 & 9,047 & 6,706 & 4,714 & 4,142 & 2,506 \\
G4 & Assetto Corsa & 1,056 & 1,085 & 1,420 & 1,293 & 2,866 & 5,590 & 8,852 & 10,331 & 4,498 & 0 \\
G5 & Hearts of Iron IV & 0 & 3,005 & 4,830 & 6,674 & 16,155 & 20,314 & 21,910 & 21,959 & 18,532 & 17,341 \\
G5 & RimWorld & 0 & 4,899 & 5,676 & 7,707 & 12,105 & 19,424 & 16,747 & 16,210 & 12,427 & 11,270 \\
G5 & Sid Meier's Civilization VI & 0 & 4,672 & 3,366 & 4,095 & 10,596 & 21,078 & 17,271 & 16,653 & 14,099 & 11,106 \\
G5 & Factorio & 0 & 10,041 & 6,717 & 7,222 & 11,549 & 23,385 & 15,618 & 12,787 & 4,257 & 0 \\
G5 & Totally Accurate Battle Simulator & 0 & 0 & 0 & 0 & 10,247 & 17,662 & 15,598 & 12,684 & 10,191 & 8,341 \\
G5 & Europa Universalis IV & 3,397 & 4,712 & 5,422 & 3,894 & 8,349 & 9,310 & 7,272 & 5,630 & 4,330 & 3,206 \\
G5 & Slay the Spire & 0 & 0 & 349 & 7,524 & 14,939 & 14,598 & 8,743 & 8,330 & 2,596 & 0 \\
G5 & Age of Empires II (2013) & 3,395 & 4,664 & 3,897 & 3,015 & 6,045 & 5,778 & 2,623 & 1,699 & 1,217 & 869 \\
G5 & Age of Empires II: Definitive Edition & 0 & 0 & 0 & 0 & 2,608 & 13,649 & 9,974 & 7,120 & 2,879 & 0 \\
G5 & Company of Heroes 2 & 2,323 & 2,197 & 1,923 & 1,989 & 4,725 & 5,795 & 5,209 & 3,261 & 2,287 & 1,387 \\
G5 & Oxygen Not Included & 0 & 0 & 2,227 & 2,690 & 8,267 & 7,800 & 6,915 & 5,311 & 1,977 & 0 \\
\bottomrule\end{longtable}
\end{landscape}\normalsize
\clearpage\begin{landscape}\fontsize{7.5}{8.5}\selectfont\setlength{\tabcolsep}{3pt}
\begin{longtable}{lp{5.5cm}rrrrrrrrrr}\caption{\rev{Realized background sample counts by game and year. Zeros reflect game-years without eligible reviews.}}\label{tab:sample-game-years}\\\toprule
Class & Game & 2015 & 2016 & 2017 & 2018 & 2019 & 2020 & 2021 & 2022 & 2023 & 2024 \\\midrule
\endfirsthead\toprule
Class & Game & 2015 & 2016 & 2017 & 2018 & 2019 & 2020 & 2021 & 2022 & 2023 & 2024 \\\midrule
\endhead
G1 & Destiny 2 & 0 & 0 & 0 & 0 & \rev{252} & \rev{252} & \rev{252} & \rev{252} & \rev{252} & \rev{311} \\
G1 & Risk of Rain 2 & 0 & 0 & 0 & 0 & \rev{252} & \rev{252} & \rev{252} & \rev{252} & \rev{252} & 0 \\
G1 & Call of Duty: Black Ops III & \rev{651} & \rev{571} & \rev{398} & 316 & 253 & 253 & 253 & 253 & 253 & \rev{311} \\
G1 & Hollow Knight & 0 & 0 & \rev{398} & 316 & 253 & 253 & 253 & 253 & 253 & \rev{311} \\
G1 & Deep Rock Galactic & 0 & 0 & 0 & \rev{315} & \rev{252} & \rev{252} & \rev{252} & \rev{252} & \rev{252} & 0 \\
G1 & Arma 3 & 651 & \rev{571} & 399 & 316 & 253 & 253 & 253 & 253 & 253 & 312 \\
G1 & Hunt: Showdown & 0 & 0 & 0 & \rev{315} & \rev{252} & \rev{252} & \rev{252} & \rev{252} & \rev{252} & \rev{311} \\
G1 & Squad & 651 & \rev{571} & \rev{398} & 316 & \rev{252} & \rev{252} & \rev{252} & \rev{252} & \rev{252} & \rev{311} \\
G1 & DOOM & 0 & \rev{571} & \rev{398} & 316 & 253 & 253 & 253 & 253 & 253 & \rev{311} \\
G1 & Splitgate & 0 & 0 & 0 & 0 & \rev{252} & \rev{252} & \rev{252} & \rev{252} & \rev{252} & 0 \\
G1 & SCP: Secret Laboratory & 0 & 0 & 142 & \rev{315} & \rev{252} & \rev{252} & \rev{252} & \rev{252} & \rev{252} & \rev{311} \\
G1 & Half-Life 2 & 651 & \rev{572} & 399 & 316 & 253 & 253 & 253 & 253 & 253 & 312 \\
G1 & FOR HONOR & 0 & 0 & \rev{398} & 316 & 253 & 253 & 253 & 253 & 253 & 312 \\
G1 & MORDHAU & 0 & 0 & 0 & 0 & \rev{252} & \rev{252} & \rev{252} & \rev{252} & \rev{252} & \rev{311} \\
G1 & SMITE & 651 & 571 & 398 & 316 & 253 & 253 & 253 & 253 & 253 & 311 \\
G1 & Insurgency: Sandstorm & 0 & 0 & 0 & \rev{315} & \rev{252} & \rev{252} & \rev{252} & \rev{252} & \rev{252} & 311 \\
G1 & Half-Life & 651 & \rev{572} & \rev{399} & 316 & 253 & 253 & 253 & 253 & 253 & \rev{312} \\
G1 & Z1 Battle Royale & 0 & 571 & 398 & \rev{315} & \rev{252} & \rev{252} & \rev{252} & \rev{252} & \rev{252} & 247 \\
G1 & Warhammer: Vermintide 2 & 0 & 0 & 0 & \rev{315} & 252 & 252 & 252 & 252 & 252 & 311 \\
G1 & Heroes \& Generals & 651 & 571 & 398 & 316 & \rev{253} & \rev{253} & \rev{253} & \rev{253} & \rev{253} & \rev{312} \\
G1 & Robocraft & 651 & 571 & 398 & 316 & \rev{253} & \rev{253} & \rev{253} & \rev{253} & \rev{253} & \rev{312} \\
G1 & Stick Fight: The Game & 0 & 0 & 398 & \rev{315} & 252 & 252 & 252 & 252 & 252 & 0 \\
G1 & Far Cry 5 & 0 & 0 & 0 & \rev{315} & 252 & 252 & 252 & 252 & 252 & 311 \\
G1 & Sekiro: Shadows Die Twice - GOTY Edition & 0 & 0 & 0 & 0 & 252 & 252 & 252 & 252 & 252 & 0 \\
G1 & Killing Floor 2 & 651 & 571 & 398 & \rev{316} & \rev{253} & \rev{253} & \rev{253} & \rev{253} & \rev{253} & \rev{312} \\
G1 & Cuphead & 0 & 0 & 398 & \rev{316} & \rev{253} & \rev{253} & \rev{253} & \rev{253} & \rev{253} & 0 \\
G1 & Counter-Strike: Source & 651 & \rev{572} & \rev{399} & \rev{316} & \rev{253} & \rev{253} & \rev{253} & \rev{253} & \rev{253} & \rev{312} \\
G1 & BioShock Infinite & 651 & 571 & \rev{399} & \rev{316} & \rev{253} & \rev{253} & \rev{253} & \rev{253} & \rev{253} & \rev{312} \\
G1 & World of Warships & 0 & 0 & 398 & 315 & 252 & 252 & 252 & 252 & 252 & 311 \\
G1 & Counter-Strike & \rev{652} & \rev{572} & \rev{399} & \rev{316} & \rev{253} & \rev{253} & \rev{253} & \rev{253} & \rev{253} & \rev{312} \\
G1 & Insurgency & 651 & 571 & \rev{399} & \rev{316} & \rev{253} & \rev{253} & \rev{253} & \rev{253} & \rev{253} & \rev{312} \\
G1 & Dead Cells & 0 & 0 & 398 & 315 & 252 & 252 & 252 & 252 & 252 & 311 \\
G1 & Black Mesa & 651 & 571 & 398 & \rev{316} & \rev{253} & \rev{253} & \rev{253} & \rev{253} & \rev{253} & 311 \\
G1 & Devil May Cry 5 & 0 & 0 & 0 & 0 & 252 & 252 & 252 & 252 & 252 & 311 \\
G1 & Mortal Kombat 11 & 0 & 0 & 0 & 0 & 252 & 252 & 252 & 252 & 252 & 311 \\
G1 & Deceit & 0 & 73 & 398 & 315 & 252 & 252 & 252 & 252 & 252 & 311 \\
G1 & Muse Dash & 0 & 0 & 0 & 0 & 252 & 252 & 252 & 252 & 252 & 311 \\
G1 & Ring of Elysium & 0 & 0 & 0 & 315 & 252 & 252 & 252 & 252 & 252 & 199 \\
G1 & Tom Clancy's The Division & 0 & 571 & 398 & \rev{316} & \rev{253} & \rev{253} & \rev{253} & \rev{253} & \rev{253} & 311 \\
G1 & World of Tanks Blitz & 0 & 315 & 398 & 315 & 252 & 252 & 252 & 252 & 252 & 0 \\
G2 & Red Dead Redemption 2 & 0 & 0 & 0 & 0 & \rev{403} & \rev{403} & \rev{403} & \rev{403} & \rev{403} & \rev{480} \\
G2 & The Elder Scrolls V: Skyrim Special Edition & 0 & \rev{675} & 505 & \rev{439} & 404 & 404 & 404 & 404 & 404 & 481 \\
G2 & Monster Hunter: World & 0 & 0 & 0 & \rev{439} & 404 & 404 & 404 & 404 & 404 & 481 \\
G2 & DARK SOULS III & 0 & \rev{675} & 505 & 439 & 404 & 404 & 404 & 404 & 404 & 481 \\
G2 & Undertale & \rev{828} & 675 & 505 & 439 & 404 & 404 & 404 & 404 & 404 & 481 \\
G2 & Doki Doki Literature Club! & 0 & 0 & \rev{504} & 439 & 404 & 404 & 404 & 404 & 404 & \rev{480} \\
G2 & Path of Exile & 0 & 0 & 505 & 439 & 404 & 404 & 404 & 404 & 404 & 481 \\
G2 & Divinity: Original Sin 2 - Definitive Edition & 0 & 647 & 505 & 439 & 404 & 404 & 404 & 404 & 404 & 481 \\
G2 & The Elder Scrolls Online & \rev{828} & 675 & 505 & 439 & 404 & 404 & 404 & 404 & 404 & 481 \\
G2 & Life is Strange - Episode 1 & \rev{828} & 675 & 505 & 439 & 404 & 404 & 404 & 404 & 404 & 481 \\
G2 & Tomb Raider & 829 & \rev{676} & 505 & \rev{440} & 404 & 404 & 404 & 404 & 404 & 481 \\
G2 & Grand Theft Auto IV: The Complete Edition & 829 & \rev{676} & 505 & \rev{440} & 404 & 404 & 404 & 404 & 404 & 481 \\
G2 & Just Cause 3 & 829 & 675 & 505 & 439 & 404 & 404 & 404 & 404 & 404 & 481 \\
G2 & Assassin's Creed Odyssey & 0 & 0 & 0 & 439 & 404 & 404 & 404 & 404 & 404 & \rev{480} \\
G2 & NieR:Automata & 0 & 0 & 505 & 439 & 404 & 404 & 404 & 404 & 404 & 0 \\
G2 & Metal gear Solid V: Phantom Pain & 829 & 675 & 505 & 439 & 404 & 404 & 404 & 404 & 404 & 481 \\
G2 & Kingdom Come: Deliverance & 0 & 0 & 0 & 439 & 404 & 404 & 404 & 404 & 404 & 0 \\
G2 & Batman: Arkham Knight & \rev{829} & 675 & 505 & 439 & 404 & 404 & 404 & 404 & 404 & 481 \\
G2 & Trove & 828 & 675 & 505 & 439 & 404 & 404 & 404 & 404 & 404 & 481 \\
G2 & Middle-earth: Shadow of War & 0 & 0 & 505 & 439 & 404 & 404 & 404 & 404 & 404 & 481 \\
G2 & Grim Dawn & \rev{829} & 675 & 505 & 439 & 404 & 404 & 404 & 404 & 404 & \rev{481} \\
G2 & Resident Evil 2 & 0 & 0 & 0 & 0 & \rev{403} & \rev{403} & \rev{403} & \rev{403} & \rev{403} & 0 \\
G2 & Outlast & \rev{829} & 675 & 505 & 439 & 404 & 404 & 404 & 404 & 404 & \rev{481} \\
G2 & Assassin's Creed Origins & 0 & 0 & 505 & 439 & \rev{404} & \rev{404} & \rev{404} & \rev{404} & \rev{404} & \rev{481} \\
G2 & Rise of the Tomb Raider & 0 & 675 & \rev{505} & 439 & \rev{404} & \rev{404} & \rev{404} & \rev{404} & \rev{404} & 0 \\
G3 & No Man's Sky & 0 & 1,759 & \rev{1,831} & 1,928 & 1,683 & 1,683 & 1,683 & 1,683 & 1,683 & 1,683 \\
G3 & DayZ & 4,040 & 1,759 & \rev{1,832} & 1,928 & 1,683 & 1,683 & 1,683 & 1,683 & 1,683 & 1,683 \\
G3 & Project Zomboid & 1,675 & 1,307 & 1,060 & 993 & 1,683 & 1,683 & 1,683 & 1,683 & 1,683 & 1,683 \\
G3 & ASTRONEER & 0 & 1,758 & 1,831 & \rev{1,927} & 1,683 & 1,683 & 1,683 & 1,683 & 1,683 & 1,683 \\
G3 & Scrap Mechanic & 0 & 1,758 & 1,714 & 1,395 & 1,683 & 1,683 & 1,683 & 1,683 & 1,683 & 1,683 \\
G3 & The Long Dark & 3,400 & 1,758 & 1,831 & \rev{1,928} & 1,683 & 1,683 & 1,683 & 1,683 & 1,683 & 1,683 \\
G4 & People Playground & 0 & 0 & 0 & 0 & \rev{1,262} & \rev{1,262} & \rev{1,262} & \rev{1,262} & \rev{1,262} & \rev{2,019} \\
G4 & American Truck Simulator & 0 & \rev{2,171} & 1,447 & 1,468 & \rev{1,262} & \rev{1,262} & \rev{1,262} & \rev{1,262} & \rev{1,262} & 2,020 \\
G4 & Portal & 2,726 & 2,172 & 1,447 & 1,468 & \rev{1,263} & \rev{1,263} & \rev{1,263} & \rev{1,263} & \rev{1,263} & 2,020 \\
G4 & Kerbal Space Program & 5,333 & \rev{2,172} & 1,447 & 1,468 & \rev{1,263} & \rev{1,263} & \rev{1,263} & \rev{1,263} & \rev{1,263} & 0 \\
G4 & Slime Rancher & 0 & 2,171 & 1,446 & 1,468 & 1,262 & 1,262 & 1,262 & 1,262 & 1,262 & \rev{2,020} \\
G4 & theHunter: Call of the Wild & 0 & 0 & 1,446 & 1,467 & 1,262 & 1,262 & 1,262 & 1,262 & 1,262 & 0 \\
G4 & Human: Fall Flat & 0 & 328 & 1,446 & 1,467 & 1,262 & 1,262 & 1,262 & 1,262 & 1,262 & 2,019 \\
G4 & Assetto Corsa & 1,056 & 1,085 & 1,420 & 1,293 & 1,262 & 1,262 & 1,262 & 1,262 & 1,262 & 0 \\
G5 & Hearts of Iron IV & 0 & \rev{1,442} & 1,219 & \rev{1,122} & 918 & 918 & 918 & 918 & 918 & \rev{1,568} \\
G5 & RimWorld & 0 & 1,443 & 1,219 & 1,122 & 918 & 918 & 918 & 918 & 918 & \rev{1,568} \\
G5 & Sid Meier's Civilization VI & 0 & 1,443 & 1,219 & 1,122 & 918 & 918 & 918 & 918 & 918 & \rev{1,569} \\
G5 & Factorio & 0 & \rev{1,442} & \rev{1,218} & 1,122 & 918 & 918 & 918 & 918 & 918 & 0 \\
G5 & Totally Accurate Battle Simulator & 0 & 0 & 0 & 0 & 918 & 918 & 918 & 918 & 918 & 1,568 \\
G5 & Europa Universalis IV & 3,397 & 1,443 & 1,219 & 1,122 & 918 & 918 & 918 & 918 & 918 & \rev{1,569} \\
G5 & Slay the Spire & 0 & 0 & 349 & 1,122 & 918 & 918 & 918 & 918 & 918 & 0 \\
G5 & Age of Empires II (2013) & 3,395 & \rev{1,443} & 1,219 & \rev{1,123} & 918 & 918 & 918 & 918 & 918 & 869 \\
G5 & Age of Empires II: Definitive Edition & 0 & 0 & 0 & 0 & 918 & 918 & 918 & 918 & 918 & 0 \\
G5 & Company of Heroes 2 & 2,323 & \rev{1,443} & \rev{1,219} & 1,122 & 918 & 918 & 918 & 918 & 918 & 1,387 \\
G5 & Oxygen Not Included & 0 & 0 & 1,218 & 1,122 & 918 & 918 & 918 & 918 & 918 & 0 \\

\bottomrule\end{longtable}\end{landscape}\normalsize

\clearpage
\renewcommand{\refname}{Supplementary References}

\end{document}